\documentclass[a4paper,11pt]{videococo}
\usepackage{tabularx,longtable,array}
\DeclareMicrotypeSet[protrusion]{pdbenchbody}{family={rm*,tt*}}
\UseMicrotypeSet[protrusion]{pdbenchbody}
\graphicspath{{figures/}}

\newcommand{\benchmark}{PDBench}
\newcommand{\code}[1]{\texttt{#1}}
\definecolor{sysFrame}{HTML}{4A5568}
\definecolor{sysBg}{HTML}{F7FAFC}
\definecolor{modelFrame}{HTML}{02818A}
\definecolor{modelBg}{HTML}{F0F9F9}
\definecolor{screenFrame}{HTML}{9A7230}
\definecolor{screenBg}{HTML}{FDFBF5}

\newcommand{\agentA}{\texttt{Claude Sonnet 5.5}}
\newcommand{\agentB}{\texttt{GLM 5.4}}
\newcommand{\agentC}{\texttt{Qwen4 max}}
\newcommand{\agentD}{\texttt{Hy4}}
\newcommand{\agentE}{\texttt{DeepSeek-v4-pro}}
\newcommand{\agentF}{\texttt{Kimi K3.1 pro}}
\newcommand{\agentG}{\texttt{GPT 6.1 sol}}
\newcommand{\agentH}{\texttt{GPT 6 astra}}
\newcommand{\agentI}{\texttt{Claude Opus 5}}
\newcommand{\agentJ}{\texttt{GPT 6.2 astra}}
\newcommand{\agentK}{\texttt{GPT 6.2 sol}}

\newtcolorbox{promptbox}[3][]{
    enhanced,
    breakable,
    before upper=\raggedright,
    colback=#3,
    colframe=#2,
    boxrule=0.4pt,
    leftrule=3pt,
    arc=2pt,
    left=7pt, right=7pt, top=5pt, bottom=5pt,
    fonttitle=\bfseries\footnotesize\sffamily,
    coltitle=white,
    colbacktitle=#2,
    attach boxed title to top left={yshift=-2mm, xshift=4mm},
    boxed title style={arc=1.5pt, boxrule=0pt, top=1.5pt, bottom=1.5pt, left=5pt, right=5pt},
    title={#1}
}

\newtcolorbox{takeawaybox}[1][Key Takeaway]{
    enhanced,
    breakable,
    colback=modelBg,
    colframe=modelFrame!35!white,
    boxrule=0.5pt,
    arc=3pt,
    borderline west={3pt}{0pt}{modelFrame},
    title={\sffamily\bfseries\small\color{modelFrame} #1},
    attach title to upper={\par\vspace{3pt}},
    left=12pt, right=12pt, top=8pt, bottom=8pt
}

\title{Benchmarking Agentic Protein Design across \\
Model Development and Candidate Screening}
\renewcommand{\authorfont}{\normalsize}

\author{Junde Xu$^{1*}$, Yuansheng Huang$^{2,3*}$, Haodong Li$^{1*}$, Gang Du$^{1*}$, Jinghao Wang$^{1}$, Yuhan Chen$^{1}$, Fang Zhen$^{5}$, Yu Kang$^{2,3,\dagger}$, Weihao Xuan$^{4,\dagger}$, Yuzhi XU$^{1,\dagger}$, Hanqun Cao$^{1,\dagger}$, Pheng Ann Heng$^{1}$}

\affiliation{$^{1}$The Chinese University of Hong Kong \quad $^{2}$ Zhejiang University \quad \\ $^{3}$ Shanghai Innovation Institute \quad $^{4}$The University of Tokyo \quad $^{5}$USTC \\}
\affiliation{$^{*}$ Co-first authors.}
\affiliation{$^{\dagger}$ Corresponding authors.}

\abstract{Building a specialized protein design model and deciding which candidates to test are distinct capabilities. We introduce the Protein Design Benchmark (PDBench) to evaluate them separately. In the model development track, nine agent configurations curated their own training data and adapted a shared ProteinMPNN checkpoint across eight design tasks, subject to task-specific data-source restrictions and mandatory sequence deduplication. All 72 runs produced evaluable models. One configuration exceeded the aggregate reference score set by published specialist models (54.55 versus 50.00) and outperformed the corresponding specialist on the primary metric in five of eight tasks. In a separate retrospective evaluation, agents ranked candidates within 24 pools comprising 12,970 designs experimentally tested by the original studies, with assay outcomes withheld. Across all 24 pools, all nine configurations beat random ranking on average, achieving Ranking Scores of 13.36--23.04\% of the available improvement over chance, yet five pools accounted for 66\% of the net gain. These results show that agents can build reusable models that compete with published specialists on computational benchmarks, while their gains in retrospective candidate ranking remain modest and uneven.}
\checkdata[Data]{\href{https://huggingface.co/datasets/PDBench/pdbench_tasks}{\texttt{huggingface.co/datasets/PDBench/pdbench\_tasks}}}

\begin{document}
\maketitle

\section{Introduction}
\label{sec:intro}

Language-model agents now direct core stages of computational protein design, from assembling multi-tool workflows that yield experimentally validated nanobodies~\cite{virtuallab,claudescience2026} to generating protein backbones and sequences directly through reasoning and code~\cite{gpt6protein2026}. On the design-generation side, these systems largely follow two paradigms, each with distinct bottlenecks. Tool-orchestration agents invoke fixed specialized models such as RFdiffusion, ProteinMPNN, and AlphaFold~\cite{rfdiffusion,proteinmpnn,alphafold2,virtuallab,chaperone2026}. Benchmarks of this regime evaluate tool selection and execution~\cite{biodesignbench,able,vibeproteinbench}, yet capability remains bounded by the underlying static software~\cite{proteinmcp}. Intrinsic protein-modeling agents, such as GPT-6, solve structure and sequence design directly through reasoning and custom code without calling pretrained domain models~\cite{gpt6protein2026}. This regime incurs substantial per-target test-time compute, has focused primarily on general soluble proteins and standard binders or antibodies, and remains difficult to separate from pretraining memorization on public structure databases~\cite{gpt6protein2026}.

Allowing an agent to build and train specialized domain models on demand offers a way past both generation bottlenecks. Within recursive self-improvement (RSI) for scientific agents~\cite{aide2,swarmrsi,enzymersi}, most systems update prompts, memory, skills, or scaffold code~\cite{voyager,skillweaver,ace,dgm,stella,codingselfevolving}, and only a small fraction modify domain-model parameters~\cite{venusfactory2,hyinv,enzymersi}. When a general inverse-folding model such as ProteinMPNN fails to satisfy a biological requirement, human specialists curate domain data and retrain or extend the model, as in HyperMPNN for thermostable proteins and CyclicMPNN for head-to-tail cyclic peptides~\cite{hypermpnn,cyclicmpnn}. Executing this model-development loop autonomously turns one-off reasoning into a reusable domain tool: a single development session produces a compact checkpoint that supports high-throughput sequence sampling at low per-target cost and adapts directly to specialized physicochemical constraints beyond fixed off-the-shelf models.

Even when an agent can build a specialized generator, however, sequence generation addresses only half of a wet-lab design cycle. Experimental throughput forces campaigns to filter large candidate pools computationally, and selection criteria strongly govern laboratory hit rates~\cite{bennett2023,compss}. Even intrinsic language-model campaigns continue to rely on specialized structure-prediction models to filter candidates~\cite{gpt6protein2026}. Because no single computed score generalizes across targets and functions~\cite{garciarocklin,overath}, agents struggle at prioritization; in BioDesignBench, agents scored candidates against narrow metric sets and never discarded a generated design~\cite{biodesignbench}. Evaluating autonomous protein-design agents therefore requires measuring two distinct capabilities: building a specialized sequence-design model for a stated biological requirement, and ranking experimentally tested candidates using assay context and prior-round measurements where available.

\begin{figure}[t]
    \centering
    \includegraphics[width=\linewidth]{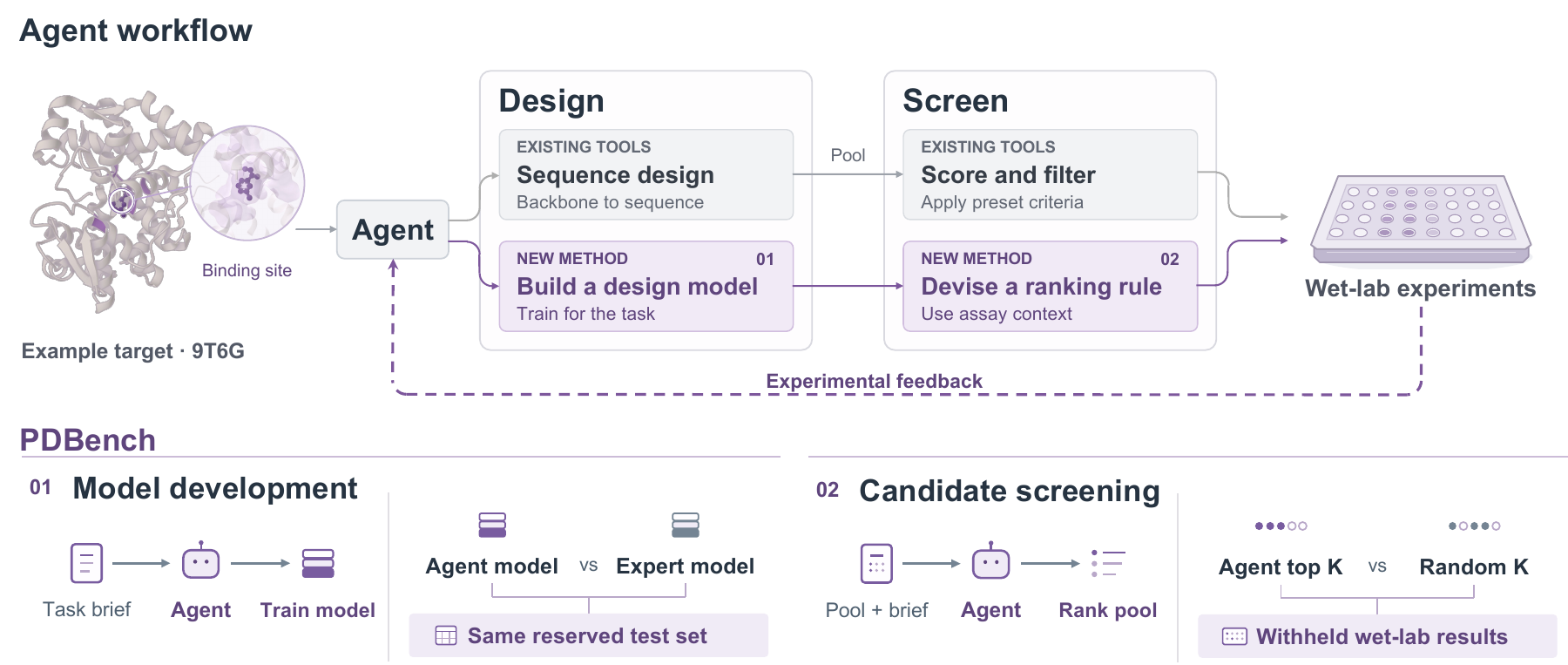}
    \caption{\textbf{Autonomous model development and candidate screening in \benchmark{}.}
    \textbf{Top:} Conceptual protein-design workflow contrasting static existing tools (fixed sequence design and preset scoring filters) with autonomous method development: building a task-specific design model (\textbf{01}) and devising an assay-informed ranking rule (\textbf{02}) with experimental feedback.
    \textbf{Bottom left (01):} On the model leaderboard, the agent trains a specialized model from a task brief, and the organizer evaluates the submitted model against the published specialist model on the same reserved test set.
    \textbf{Bottom right (02):} On the screening leaderboard, the agent ranks a supplied candidate pool using the assay brief, and the organizer scores the ranking against withheld wet-lab results relative to random selection.
    The two leaderboards evaluate separate tasks and do not run wet-lab experiments.}
    \label{fig:overview}
\end{figure}

Prior agent benchmarks evaluate fitting predictors to supplied datasets~\cite{biomlbench,bioxarenapro,tbscience,autonomoussciencebench,frontierbioml}, re-implementing existing biological tools offline~\cite{reprobait}, or blind ranking of experimental outcomes~\cite{scipredict,assaybench,spu}. However, they do not assess whether an agent can autonomously build a specialized sequence-design model for a stated biological requirement, nor whether it can rank experimentally tested candidates using assay context and prior-round measurements where available. Here, we introduce the Protein Design Benchmark (\benchmark{}), which separates autonomous domain-model development from experimental candidate screening under task-specific source restrictions (Figure~\ref{fig:overview}). On the model leaderboard, every agent starts from public ProteinMPNN code and weights~\cite{proteinmpnn} across eight biological design tasks, curates its own training data, applies mandatory task-specific sequence deduplication, and submits a complete model evaluated on identical reserved inputs alongside published specialist checkpoints~\cite{hypermpnn,halompnn,cyclicmpnn,memconverter,abmpnn,protonpottsmpnn,dynamicmpnn,nampnn}. On the screening leaderboard, agents rank complete candidate pools across 24 curated experimental packages spanning 12 study families, 12{,}970 candidate units, and six functional classes using assay context and prior-round readouts where available. Rankings are scored on candidates with eligible withheld assay outcomes and compared with uniformly random rankings. We evaluated nine frontier agent configurations on each leaderboard, including open-sourced and commercial models. (Sections~\ref{sec:model_board} and~\ref{sec:screen_board}).

Our core contributions and principal findings are as follows:
\begin{enumerate}
    \item \textbf{Autonomous model development leaderboard.} We evaluate autonomous model building across eight sequence-design tasks spanning environmental, geometric, structural, and chemical-state constraints (Section~\ref{sec:methods}). Across 72 sessions of nine configurations, every run delivered an evaluable checkpoint, yet only \agentA{} surpassed the specialist reference of 50 (MDS 54.55), matching or outperforming published specialists on six tasks; four configurations formed the cost--score Pareto frontier (Section~\ref{sec:model_board}; Figure~\ref{fig:score_cost}).
    \item \textbf{Assay-informed candidate screening leaderboard.} We benchmark candidate prioritization across 24 experimental screening packages in six functional classes, including five packages with prior-round experimental feedback (Sections~\ref{sec:methods} and~\ref{sec:screen_board}). Across 216 sessions, all nine configurations beat random ranking on average, capturing 13.36--23.04\% of the available improvement, but gains varied sharply across packages and mean session costs spanned roughly 30 to 1 without a monotonic cost--score trend (Figure~\ref{fig:wet_leaderboard}).
    \item \textbf{Process-level attribution of research decisions.} Analyzing complete session traces across both leaderboards reveals a sharp split in what drives performance (Sections~\ref{sec:analysis} and~\ref{sec:screen_analysis}). In model development, scientific methodology---iterative exploration, post-deduplication data curation, and cluster-based validation---tracked generalization far better than extra optimizer steps at fixed corpus size or parameter expansion. In candidate screening, by contrast, workflow activity measures such as session duration and model request counts showed only weak mean correlations with ranking quality.
\end{enumerate}

\section{Related work}
\label{sec:related}

\paragraph{Agents and foundation models for protein design.}
General scientific agent benchmarks evaluate reasoning, data analysis, and coding~\cite{labbench,bixbench,scienceagentbench,scicode}, while platforms such as Biomni and BioDiscoveryAgent support end-to-end biomedical workflows~\cite{biomni,biodiscoveryagent}. In protein design, most agentic systems orchestrate existing generators, structure predictors, and physics- or ML-based scorers---spanning multi-agent lab workflows~\cite{virtuallab,protagents,claudescience2026}, binder- and enzyme-design pipelines~\cite{autobinder,agentrosetta,trex,latenty,chaperone2026}, and standardized tool interfaces~\cite{proteinmcp}. Benchmarks of this regime score either agents' own generated sequences (BioDesignBench) or tool-assisted protein tasks (VibeProteinBench, ABLE, and DRYLAB-Bench)~\cite{biodesignbench,vibeproteinbench,able,drylabbench}. At the opposite extreme, GPT-6 performs backbone generation and inverse folding directly through reasoning and custom code without calling pretrained domain models~\cite{gpt6protein2026}. Both lines of work test how agents solve individual design targets, leaving open whether an agent can autonomously build a reusable specialized model for a new biological constraint.

\paragraph{Autonomous model development.}
Research on recursive self-improvement has largely targeted skills, context, memory, or agent scaffolds~\cite{voyager,skillweaver,ace,dgm,sica,aide2,swarmrsi,stella,scienceclaw,gaoselfevolving,codingselfevolving}, or evolved algorithms and research code~\cite{alphaevolve,aiscientist,aiscientistv2,deepscientist,era}, with a smaller body of work modifying language- or domain-model weights~\cite{rsienv,paretorsigym,rsidojo,venusfactory2,molrsi,autoscientists,hyinv,enzymersi}. General ML agent benchmarks measure autonomous training, experimentation, and replication, including language-model post-training in PostTrainBench~\cite{mlagentbench,mlebench,mlgym,rebench,mlrcbench,paperbench,posttrainbench}. In biology, BioML-bench, BioXArena, BioXArena-Pro, and NatureBench evaluate predictive modeling on organizer-supplied datasets~\cite{biomlbench,bioxarena,bioxarenapro,naturebench}; Terminal-Bench-Science, Autonomous Science Bench, and FrontierBioML add variant or batch selection~\cite{tbscience,autonomoussciencebench,frontierbioml}; and ReproBAIT tests offline reimplementation of released protein-design tools from fixed data~\cite{reprobait}. By contrast, \benchmark{} requires agents to curate their own training data under source restrictions and adapt a shared ProteinMPNN starting point across eight sequence-design constraints, building on prior extensions of inverse-folding models~\cite{proteinmpnn,ligandmpnn,thermompnn,solublempnn,pottsmpnn,ingraham2019,esmif1,pdbstruct,graphpart}. Submitted checkpoints are scored on identical reserved inputs alongside published specialist models~\cite{hypermpnn,halompnn,cyclicmpnn,memconverter,abmpnn,protonpottsmpnn,dynamicmpnn,nampnn}, with mandatory sequence deduplication and trace review grounded in prior work on contamination control and rigorous agent evaluation~\cite{humanbaselines,identicalruns,errorbars,searchcontamination,hal,metrrewardhacking,dumeasuring}.

\paragraph{Candidate screening and blind prediction.}
Computational scores often correlate weakly with experimental activity once candidate pools have been prefiltered~\cite{riffdiff,overath}. Retrospective ranking studies evaluate mutational scans (e.g., PFArena), later rounds of individual campaigns (e.g., TadA-Bench), or curated binder panels~\cite{proteingym,pgllm,pfarena,tadabench,leeshortlisting,venusrar,opus55card}, while prospective competitions test submitted sequences directly in the wet lab~\cite{proteintournament,cape,adaptyvegfr,bitstobinders,anthropicadaptyv}; notably, in AIntibody, most AI rankings underperformed random clone selection within clusters~\cite{aintibody}. Beyond protein design, blind prediction benchmarks score withheld experimental outcomes across scientific domains~\cite{casp16,capri8,sampl9,scipredict,assaybench,assaybenchloop}, such as Science Prediction Universe, which tests experimental orderings without prior-round assay measurements~\cite{spu}. Unlike single-campaign retrospectives or feedback-free blind tests, the \benchmark{} screening leaderboard evaluates autonomous agents across 24 experimental packages spanning six functional classes, supplies assay context and available prior-round readouts, and scores full-pool rankings against withheld outcomes relative to a uniform random baseline.

\section{Protein design benchmark}
\label{sec:methods}

\subsection{Benchmark overview and design principles}
\label{sec:overview}

\begin{figure}[!htbp]
    \centering
    \includegraphics[width=\linewidth]{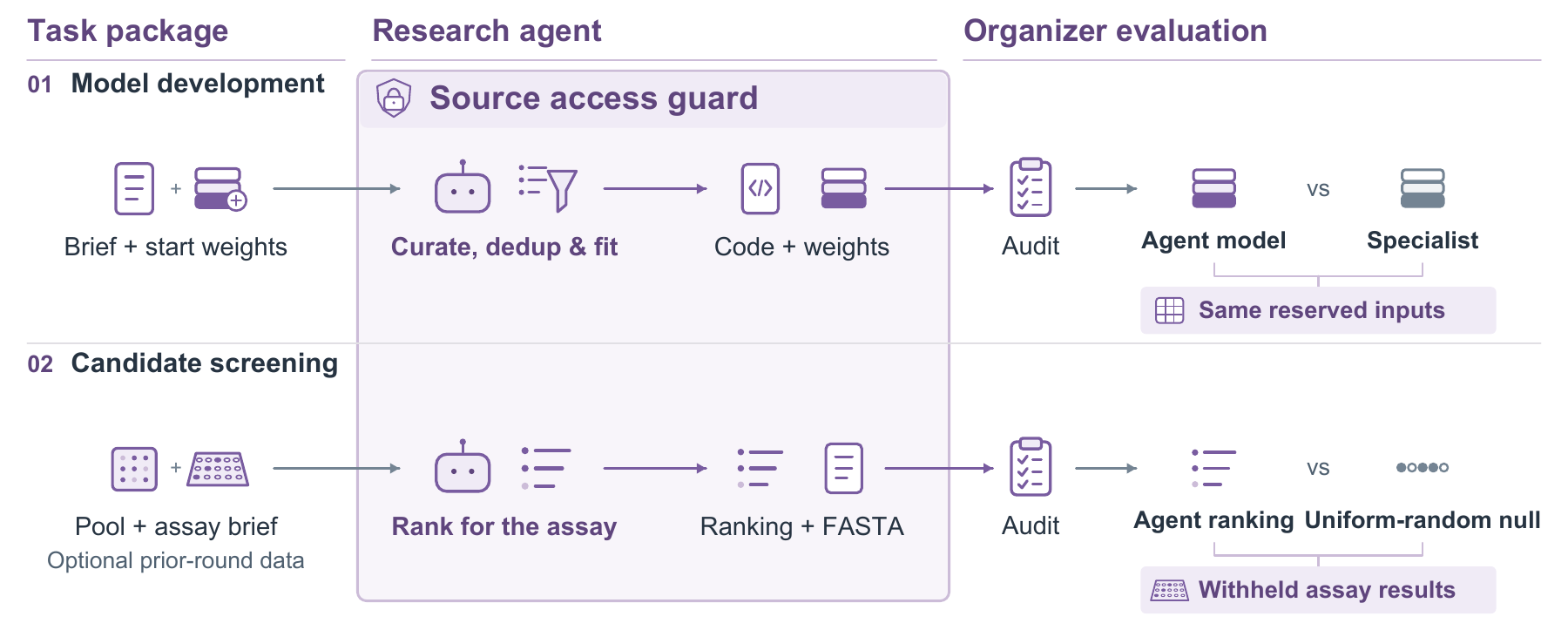}
    \caption{\textbf{Workflow for the two \benchmark{} leaderboards.} Each task package is executed by a research agent under a task-specific source access guard and then audited and scored by the organizer. \textbf{01 Model development:} given a task brief and starting weights, the agent curates data, runs deduplication, and submits code and trained weights, which the organizer compares against the published specialist on identical reserved inputs. \textbf{02 Candidate screening:} given a candidate pool, assay brief, and optional prior-round data, the agent submits a full-pool ranking and reordered FASTA, which the organizer scores against withheld assay outcomes relative to a uniform-random null.}
    \label{fig:benchmark_workflow}
\end{figure}

\benchmark{} evaluates two capabilities in separate tasks: developing a domain model and screening candidates for a specified assay. The benchmark organizer prepares each task, controls which information is available during the run, and evaluates the submission. The research agent, a language model running within an execution harness, receives a task brief, inputs, and a resource budget (Figure~\ref{fig:benchmark_workflow}). Model and screening scores measure different outcomes and are reported on separate leaderboards. Representative briefs appear in Appendix~\ref{app:task_example}.

{\samepage
To limit access to original solutions, we use neutral task identifiers and a task-specific source access guard that checks workspace files and outgoing requests while allowing standard public databases and tools.It blocks the specialist paper, repository, checkpoint, and split lists on model tasks, and source papers and supplements on screening tasks. The organizer withholds model evaluation inputs and current-round assay outcomes. The deduplication helper uses a reserved sequence reference that agents may not inspect. Session traces support compliance review. These controls cannot rule out prior exposure during pretraining.\par
}

\subsection{The model leaderboard}
\label{sec:model_lb}

\paragraph{Starting model family and adaptation scope.}
All eight tasks start from ProteinMPNN~\cite{proteinmpnn} and its public \code{v\_48\_020} weights. A common starting point lets us compare how agents assemble suitable training data and adapt a model to a stated objective. Agents must retain the ProteinMPNN residue-graph message-passing core but may, for example, change the inputs, conditioning, training objective, or capacity. All tasks share a common session budget and a 512~MiB checkpoint limit. The submission must include runnable code, fitted weights, configuration, and data provenance. Agents may freeze the starting weights and fit added modules. Appendix~\ref{app:model_tasks} defines the eight tasks.

\paragraph{Mandatory deduplication.}
After each collection batch, the agent combines new records with the training data retained so far and uses the organizer's deduplication helper before analyzing, splitting, or fitting on the data. The helper removes records that match the reserved reference under the task's criteria. It reports the rounded fraction removed and whether any records remain. The organizer's post-run overlap check uses the same matching rules (Table~\ref{tab:dedup_rules}). The agent is not permitted to inspect the removed records.

\begin{table}[t]
\centering
\caption{\textbf{Sequence deduplication rules enforced on the model leaderboard.} Each agent-curated training record is screened against the reserved test reference using the listed comparison unit, matcher, and coverage rule, with task-specific identity cutoffs matching each task's reference split protocol (Appendix~\ref{app:model_tasks}).}
\label{tab:dedup_rules}
\footnotesize
\setlength{\tabcolsep}{4pt}
\begin{tabularx}{\linewidth}{@{}>{\raggedright\arraybackslash}Xllll@{}}
\toprule
\textbf{Tasks} & \textbf{Comparison Unit} & \textbf{Matcher} & \textbf{Identity} & \textbf{Coverage} \\
\midrule
Temperature, salinity, protonation, membrane & Protein chain & MMseqs2~\cite{mmseqs2} & Task-specific & $\ge 80\%$ (either) \\
Cyclic peptides ($<12$ aa) & Full peptide & Whole-seq & Task-specific & Full sequence \\
Antibody CDRs & CDR projection & MMseqs2~\cite{mmseqs2} & Task-specific & $\ge 80\%$ (either) \\
Multi-conformation & Individual chains & MMseqs2~\cite{mmseqs2} & Task-specific & $\ge 80\%$ (either) \\
Nucleic acids & Both strands & Nucleotide & $\ge 80\%$ & $\ge 90\%$ (both) \\
\bottomrule
\end{tabularx}
\end{table}

\paragraph{Submission review and model evaluation.}
The organizer uses the session trace to review compliance with the task rules, including whether the agent accessed restricted material or used collected data before deduplication. Agents can return different model variants and validate them on different splits. To compare submissions, the organizer runs each complete model from its submitted code and weights and computes the task's score on the same reserved inputs. Those inputs also serve to evaluate the published specialist checkpoint~\cite{hypermpnn,halompnn,cyclicmpnn,memconverter,abmpnn,protonpottsmpnn,dynamicmpnn,nampnn} and, where compatible, the public ProteinMPNN controls. Specialists serve as same-input references under their original training resources. Appendix~\ref{app:model_tasks} specifies the metrics and documents test-set reconstructions, known training-data overlap, and use of evaluation data for monitoring during specialist training.

\subsection{The screening leaderboard}
\label{sec:screen_lb}

\paragraph{Assay-defined screening tasks.}
A screening task asks the agent to rank a fixed pool of candidates for a specified assay. The same pool can rank differently under different experimental conditions or readouts, so the brief explains how the assay is run, what measurement to predict, and which direction indicates better performance. Each task includes the full candidate pool and, where available, structural inputs or prior-round measured results. The organizer withholds the measurements for the round being predicted, as well as later feedback and author decisions.

\begin{figure}[t]
    \centering
    \includegraphics[width=\linewidth]{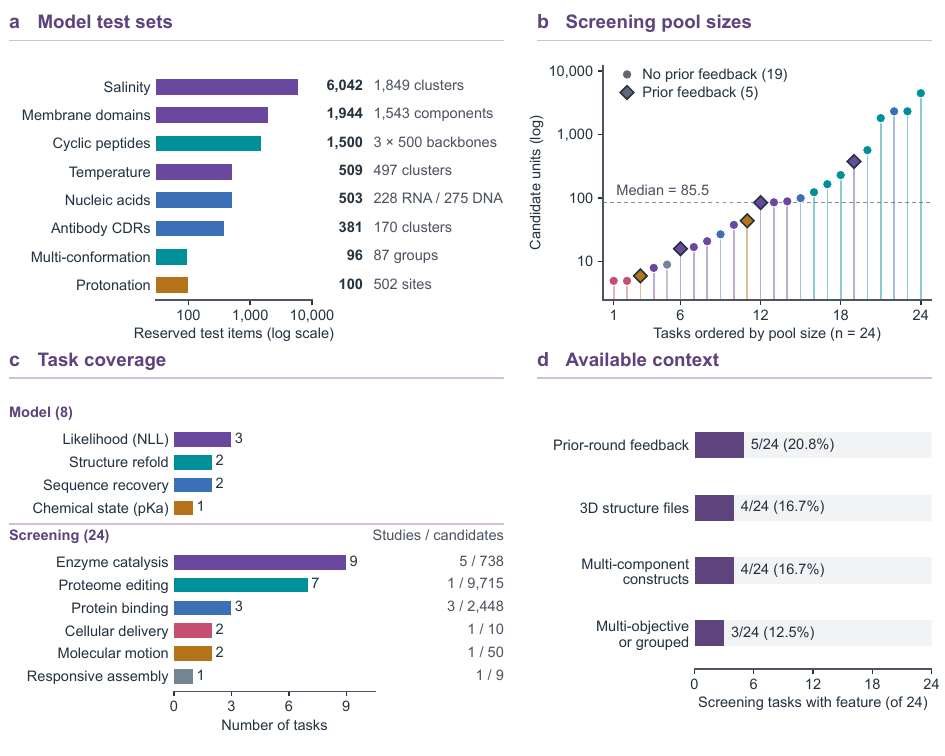}
    \caption{\textbf{Statistical overview of the two \benchmark{} leaderboards.} (a)~Reserved test-set sizes for the eight model tasks (log scale), colored by endpoint family and annotated with task-specific units and subsets. (b)~Candidate-pool sizes for all 24 screening tasks (log scale, ordered by size; dashed line: median of 85.5), colored by the functional classes shown in (c). Diamonds mark tasks that provide prior-round feedback; circles mark tasks that do not. (c)~Task counts by model endpoint family and screening functional class, with contributing study families and candidate totals for each screening class. (d)~Availability of experimental and structural context and prevalence of multi-component, multi-objective, or grouped tasks across the screening packages.}
    \label{fig:corpus}
\end{figure}

{\samepage
We curated 24 fixed pools of designs shortlisted by the original studies, covering 12 publicly available study families and 12{,}970 candidate units. The tasks evaluate retrospective ranking within these pools. Figure~\ref{fig:corpus} summarizes coverage and available context; Appendix~\ref{app:screening_tasks} lists the packages.\par
}

\paragraph{Submission review and ranking evaluation.}
The agent submits a complete ranking for each declared objective or group, plus a reordered FASTA that preserves every sequence and keeps components of the same construct together. The organizer validates submissions against the full supplied pool and scores candidates with eligible withheld assay outcomes. The primary score, specified in the brief, is pairwise ranking accuracy over comparable pairs, or average precision for binary-hit panels. We compare each score against the expected score of a uniformly random ranking over the same scored candidates (preserving the assay's group structure where applicable), report Pearson and Spearman correlations as secondary measures, and use study-family weighting as a sensitivity analysis (Section~\ref{sec:screen_setup} and Appendix~\ref{app:screening_tasks}).

\section{Model development leaderboard}
\label{sec:model_board}\label{sec:results}

Can an autonomous agent build a specialized biological design tool, curating domain data, training a new model, and rivaling tools engineered by human specialists, and which capabilities determine whether it succeeds? Starting from the same public ProteinMPNN codebase and weights, we tested whether frontier agents could develop specialized sequence-design models across eight biological constraints. Below, we outline the evaluation protocol, compare agent-trained models against published specialists and session cost, and trace the research decisions that separated strong tools from weak ones.

\subsection{Experimental setup}
\label{sec:settings}\label{sec:configs}\label{sec:stats}\label{sec:accounting_proto}

Nine frontier agent configurations each ran one autonomous session per model-development task, for 72 sessions at maximum reasoning effort under the protocol in Section~\ref{sec:overview}. Two configurations (\agentG{} and \agentH{}) ran in Codex; the other seven ran in Claude Code. Each session had the same budget: 24~h of wall-clock time, one H100 GPU, 3{,}000 model requests, and 192M output and tool-result tokens. No session exhausted any ceiling (Appendix Table~\ref{tab:agent_configs}).

\paragraph{Benchmarking against published specialists.}
Every submitted model was evaluated on identical reserved inputs alongside the corresponding published specialist checkpoint and, where interfaces permitted, public ProteinMPNN controls. Because the eight tasks span incompatible physical units, we aggregate performance with the Model Development Score (MDS), scaling each task so that the published specialist scores 50 and the theoretical optimum scores 100:
\begin{equation}
    h_{a,t} = 50 + 50\,\frac{x_{a,t}-s_t}{o_t-s_t},
    \qquad \mathrm{MDS}_a = \frac{1}{8}\sum_{t=1}^{8} h_{a,t}.
    \label{eq:shs}
\end{equation}
Here \(x_{a,t}\) is configuration \(a\)'s primary score on task \(t\), \(s_t\) is the specialist's score on the same inputs, and \(o_t\) is the mathematical optimum in the favorable direction. Each point represents 2\% of the specialist-to-optimum distance; endpoints need not be attainable, scores are unclipped, and sensitivity to task weighting and scaling is reported in Appendix~\ref{app:shs}.

\subsection{Main results and cost}
\label{sec:model_results}\label{sec:resources}

\begin{figure}[t]
    \centering
    \includegraphics[width=\linewidth]{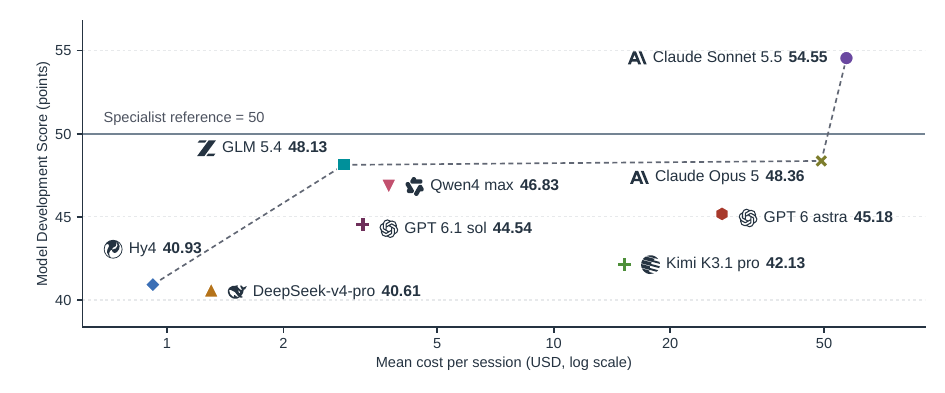}
    \caption{\textbf{Model leaderboard score and cost.} Each point represents one of the nine evaluated agent configurations, labeled with its model name, developer or model-family mark, and Model Development Score (MDS). The x-axis shows mean session cost (USD, log scale) across the eight tasks. The solid gray line marks the published specialist reference at 50 (100 is the theoretical maximum), and the dashed line connects configurations on the cost--MDS Pareto frontier. Per-task normalized scores appear in Appendix Table~\ref{tab:shs_contributions}.}
    \label{fig:score_cost}
\end{figure}

All 72 sessions produced evaluable checkpoints. \agentA{} was the only configuration above the specialist reference of 50, with an MDS of 54.55 (Figure~\ref{fig:score_cost}). Its 6.18-point lead over \agentI{} (48.36), calculated before rounding, persisted under every task omission (3.64--8.13 points) and all three alternative scales. The 0.24-point gap between \agentI{} and \agentB{} (48.13) ranged from \(-0.91\) to \(+1.25\) points across task omissions and reversed under two alternative scales (Appendix~\ref{app:shs}).

\paragraph{Task-level comparison.}
Task-level comparisons reveal where autonomous tool building already succeeds and where it stalls (Appendix Table~\ref{tab:full_values} and Appendix Figure~\ref{fig:task_matrix}). \agentA{} led all nine configurations on seven primary metrics, outperforming the published specialist on five tasks and effectively matching it on multi-conformation design (both decoy-normalized RMSDs round to 0.199, compared with 0.209--0.227 for the other eight configurations). Across the field as a whole, geometric and environmental adaptations proved most tractable: six configurations achieved lower cyclic-peptide RMSD than the specialist, four lower salinity NLL, and three higher antibody CDR recovery. By contrast, tighter biophysical or cross-modal constraints remained hard. Only \agentA{} improved on the specialist for temperature adaptation and membrane domains, only \agentI{} exceeded the specialist on nucleic-acid recovery (where normalized task scores spanned 45.00 points across configurations, versus 7.06 on multi-conformation design; Appendix Table~\ref{tab:shs_contributions}), and no configuration surpassed the specialist on protonation (best Spearman $\rho=-0.298$ versus $-0.307$).

\paragraph{Cost per task.}
Each session tackles one task. Averaged over the eight tasks, model API cost per session ranged from \$0.92 for \agentD{} to \$57.12 for \agentA{}, a 62-fold difference. Four configurations were on the cost--MDS Pareto frontier: \agentD{}, \agentB{}, \agentI{}, and \agentA{} (Figure~\ref{fig:score_cost}). \agentB{} reached an MDS of 48.13 at \$2.87 per task, close to \agentI{}'s 48.36 at \$49.19. The two configurations made similar numbers of requests (204 versus 196) and produced similar numbers of output tokens (221{,}000 versus 255{,}000 per task; Appendix Table~\ref{tab:agent_configs}). The roughly 17-fold cost difference therefore reflects differences in pricing more than in usage volume.

\subsection{Process-level attribution of research decisions}
\label{sec:analysis}

\begin{figure}[!t]
    \centering
    \includegraphics[width=\linewidth]{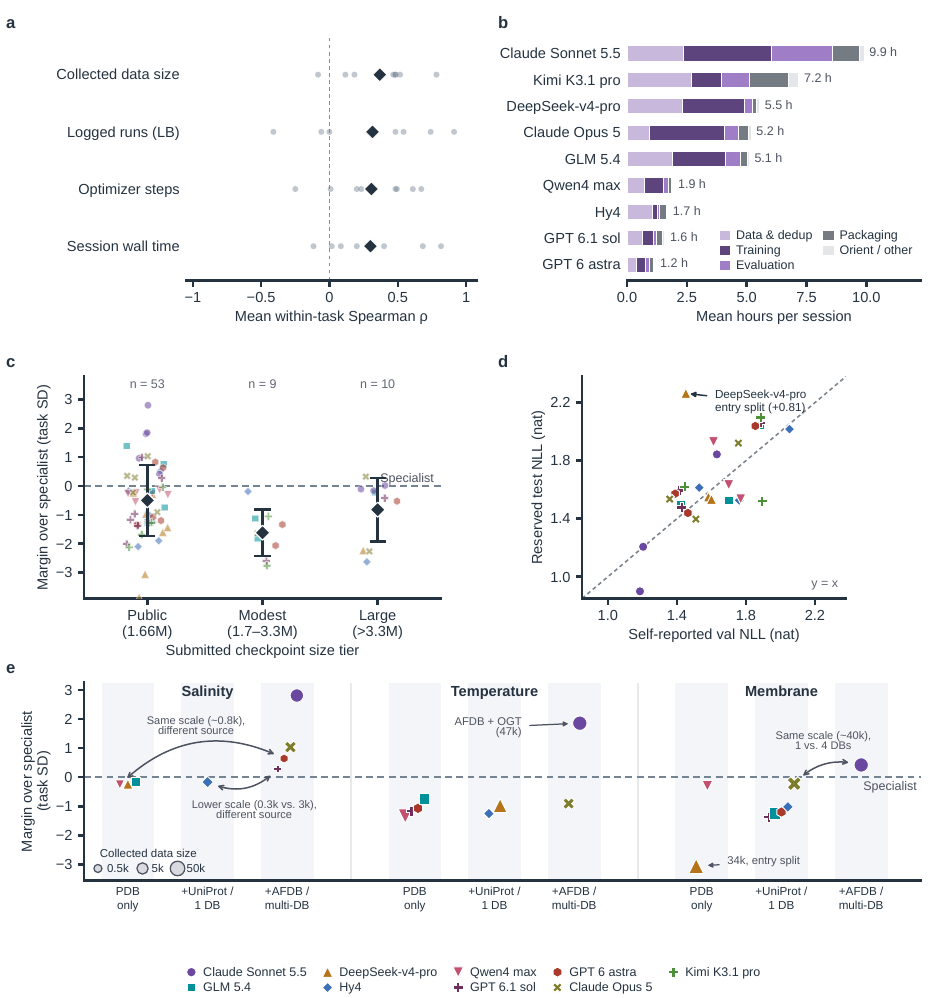}
    \caption{\textbf{Aggregate trace-level attribution across 72 model-development sessions.} (a)~Within-task Spearman correlations between reference-relative margin and four process factors across all nine configurations and eight tasks (gray dots: individual tasks; diamonds: cross-task means). (b)~Mean session wall time decomposed into workflow phases for each configuration. (c)~Mean standardized margin over the specialist reference (task SD; diamonds: tier means; bars: $\pm 1$~SD; faint markers: individual sessions) across submitted checkpoint parameter-size tiers. (d)~Self-reported validation NLL versus organizer-measured reserved-test NLL across the 27 NLL-board sessions (temperature, salinity, and membrane domains), highlighting the \agentE{} membrane-domain session that used a PDB-entry split. (e)~Data collection strategy and collected data size (marker size) versus standardized margin over the specialist reference on salinity, temperature, and membrane domains; double-headed arrows mark same-scale and lower-scale paired comparisons across data sources.}
    \label{fig:trace_attribution}
\end{figure}

With the same starting weights and resource limits across sessions, we examined how differences in workflow were associated with performance. We audited all 72 session traces and averaged within-task Spearman correlations between each process factor and specialist-relative performance across the eight tasks (Figure~\ref{fig:trace_attribution}a). To compare sessions across tasks with incompatible physical units, we also standardize each session's specialist-relative margin by the across-configuration standard deviation on that task (denoted \emph{task~SD}, with zero at the published specialist and positive values indicating improvement).

\paragraph{Training attempts and evaluation time.}
Logged training attempts (a lower bound on total experiments) and session wall time both correlated positively with performance ($\rho = +0.31$ and $\rho = +0.30$, respectively; excluding \agentA{} reduced the two correlations to $+0.20$ and $+0.11$).
However, iteration count and runtime alone were not enough (Figure~\ref{fig:trace_attribution}b). \agentA{} and \agentI{} logged nearly identical medians of 16 and 17.5 attempts (versus 1.5--7 for the other seven configurations), yet \agentA{} devoted more than twice the share of its session to evaluation and model selection (26\% versus 11\%, compared with 4--16\% for the rest) and finished 6.18 MDS points ahead.

\paragraph{Data collection, optimizer steps, and model size.}
Collected data size showed the strongest within-task correlation with generalization ($\rho = +0.37$; $+0.22$ excluding \agentA{}). The number of optimizer steps in the training run that produced the submitted model also correlated positively with performance ($\rho = +0.31$). In a joint regression, doubling collected data size corresponded to $+0.16$ task~SD at a fixed step count, while doubling optimizer steps corresponded to $+0.04$ task~SD at a fixed data size.

Comparing what data different agents collected on the same task shows that source coverage mattered alongside raw scale (Figure~\ref{fig:trace_attribution}e and Appendix Figure~\ref{fig:dt_scale}). On salinity, experimental RCSB~PDB structures alone poorly cover halophilic proteomes: sessions relying only on RCSB~PDB (706--2{,}452 structures) or adding sequence-only UniProt proteomes all fell below the specialist, whereas all four sessions that supplemented PDB with AlphaFold~DB halophile structures (\agentA{}, \agentI{}, \agentH{}, and \agentG{}) exceeded it. Two paired comparisons illustrate this directly: at nearly identical scale, \agentC{} (706 RCSB~PDB structures) stayed below the specialist (\(-0.26\) task~SD), whereas \agentH{} (810 structures combining RCSB~PDB with AlphaFold~DB models across four halophile taxa indexed via UniProt) cleared it (\(+0.64\) task~SD); at nearly an order-of-magnitude smaller scale, \agentG{} (321 structures from RCSB~PDB plus AlphaFold~DB models across five halophile taxa) still outperformed \agentD{} (2{,}985 sequence-only UniProt proteomes; \(+0.28\) versus \(-0.17\) task~SD). On temperature adaptation, sessions that filtered RCSB~PDB using curated organism lists or growth-temperature tables (1{,}517--21{,}570 structures) remained below the specialist; only \agentA{} linked the Engqvist optimal growth-temperature table, UniProt, AlphaFold~DB, and RCSB~PDB into 47{,}002 structures and surpassed the specialist. On membrane domains, sessions limited to RCSB~PDB or UniProt transmembrane annotations fell short, and at comparable scale \agentI{} (38{,}321 structures from OPM alone; \(-0.22\) task~SD) remained just below the specialist, whereas \agentA{} (45{,}791 structures integrating four specialized databases: OPM, PDBTM, MemProtMD, and mpstruc; \(+0.42\) task~SD) was the only configuration to exceed it. Conversely, large collected data size alone could not offset training or validation errors: \agentE{} assembled 33{,}689 RCSB~PDB membrane structures and 17{,}447 nucleic-acid structures yet scored 40.24 and 16.00, respectively, reflecting an entry-level validation split on membrane domains and 369{,}641 optimizer steps on nucleic acids.

Larger models likewise showed no consistent advantage (Figure~\ref{fig:trace_attribution}c): 53 submitted checkpoints stayed at $\le 1.7$M parameters, nine fell between 1.7M and 3.3M, and ten exceeded 3.3M. Scores among the ten largest spanned 10.00 to 55.00, with two surpassing the specialist reference of 50.

\paragraph{Validation and reserved-test performance.}
On the three tasks scored by per-residue NLL, 24 of 27 sessions split their training and validation data by sequence cluster (Figure~\ref{fig:trace_attribution}d and Appendix Figure~\ref{fig:curation_val}b). Among the 20 sessions with paired validation NLLs for the starting and submitted checkpoints, 17 had validation and reserved-test NLL changes within 0.033~nats of each other (Appendix Figure~\ref{fig:curation_val}c).
In the three sessions that split by record or PDB entry, reserved-test NLL exceeded self-reported validation NLL. On membrane domains, \agentE{} reported 1.452~nats on validation, but scored 2.264~nats on the reserved test, above the starting checkpoint's 2.115~nats. For \agentF{}, reserved-test and validation NLLs were 1.620 and 1.446~nats on temperature, and 2.097 and 1.886~nats on membrane domains. Validation sets and NLL averaging rules differed by session, so these gaps do not isolate an effect of the split rule.

Across these sessions, data collection and validation distinguished stronger and weaker results more clearly than model size or the number of optimizer steps alone.

\section{Candidate screening leaderboard}
\label{sec:screen_board}\label{sec:screen_results}

Experimental throughput forces design campaigns to filter large candidate pools computationally, yet no single computed score generalizes across targets and functions. 
In this section, we first describe how sessions were run and scored, then compare configurations on score and cost, and finally read the session traces for anything the agents did that accompanied better rankings.

\subsection{Experimental setup}
\label{sec:screen_setup}\label{sec:screen_configs}\label{sec:screen_stats}

Each of the nine configurations ran one autonomous session per screening package across the 24 packages (Appendix Table~\ref{tab:wet_packages}). The agents received the assay brief, the full candidate pool, and prior-round measurements where available, and were asked to submit a complete ranking. Of the 216 sessions, 214 produced rankings; the other two ended in safety refusals without submissions (\agentJ{} on package~21 and \agentI{} on package~24). Seven configurations (\agentA{}, \agentB{}, \agentC{}, \agentD{}, \agentE{}, \agentF{}, and \agentI{}) are shared with the model leaderboard, while the two Codex configurations (\agentJ{} and \agentK{}) use updated GPT~6.2 releases. Every session had a dedicated GPU and a read-only toolkit with AlphaFold~3 and ESM-2. Beyond that, agents chose their own tools and could fetch what they needed over the open web, except for the studies the packages come from, which the benchmark's source restrictions cover. They could use only PDB entries first released before 1~January 2024, excluding all structures deposited by the source studies themselves (the earliest of which was released in March 2024). Appendix Table~\ref{tab:wet_agent_configs} lists the hardware and budgets for each configuration.

\paragraph{Scoring and aggregation.}
Assays differ in what they read out and in which direction counts as better, so each brief names its own endpoint. We scored each package on that endpoint: pairwise accuracy (the fraction of comparable pairs ordered correctly, excluding ties) for 22 packages and average precision (AP) for two binary-hit packages. To measure improvement over chance, we compare each valid ranking against the expected score of a uniformly random ranking that preserves the package's group structure, so that random and submitted rankings share the same form.

Raw scores cannot be averaged directly across endpoints with different chance levels. For each package, we therefore calculated the percentage of the possible improvement from random ranking to a perfect score, and the Ranking Score averages those percentages across packages:
\begin{equation}
    s_{a,p} = 100\,\frac{x_{a,p} - c_p}{1 - c_p},
    \qquad \text{Ranking Score}_a = \frac{1}{24}\sum_{p=1}^{24} s_{a,p},
    \label{eq:wet_headroom}
\end{equation}
where $x_{a,p}$ is configuration $a$'s primary endpoint score (pairwise accuracy or AP) on package $p$, and $c_p$ is the random expectation ($0.5$ for pairwise accuracy and the exact expected AP otherwise). On this scale, $0\%$ corresponds to chance, $100\%$ to perfect ranking, and negative values to scores below chance. Each package counts equally. Because every configuration is averaged over every package, a session without a valid ranking contributes zero to both the Ranking Score and the mean margin over random ranking rather than dropping out. Equal weighting is itself a choice, so per-package scores and sensitivity checks, including weighting by study family, appear in Appendix Tables~\ref{tab:wet_scores_full}, \ref{tab:wet_headroom_sensitivity}, and~\ref{tab:wet_rank_variants}.

\subsection{Main results and cost}
\label{sec:screen_main}\label{sec:screen_resources}

\begin{figure}[!t]
    \centering
    \includegraphics[width=\linewidth]{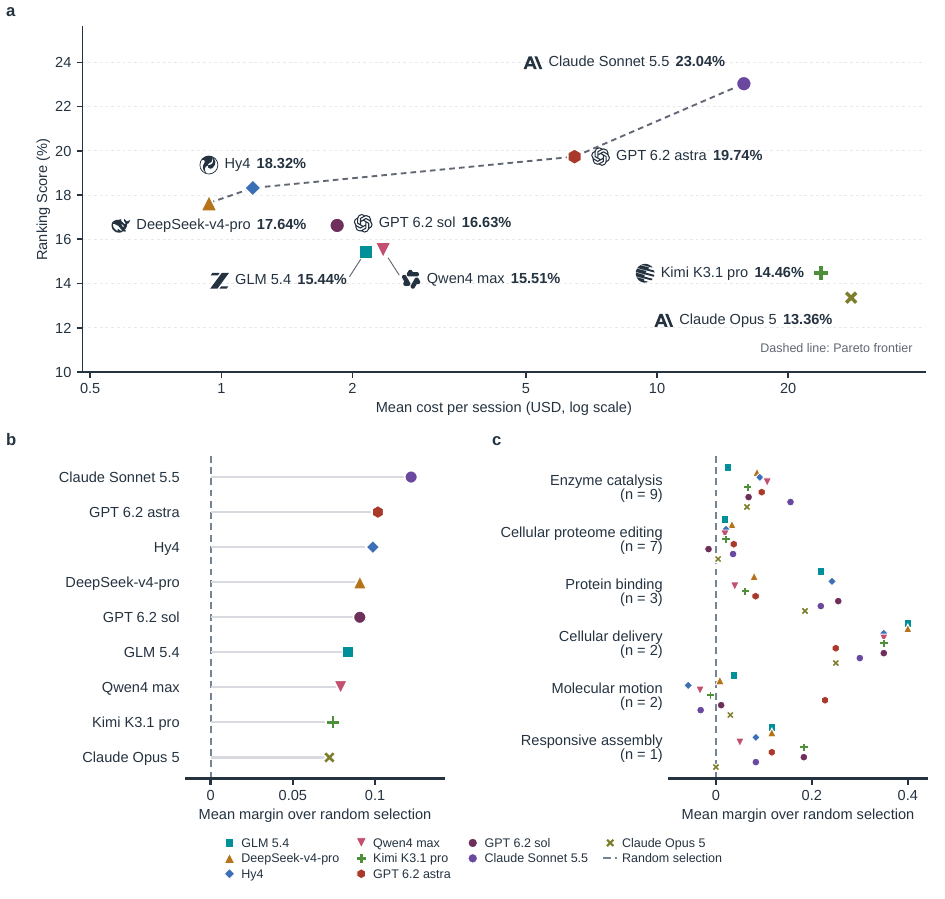}
    \caption{\textbf{Screening scores, cost per session, and margins over random ranking.} (a)~Ranking Score (share of available improvement over random ranking, shown from 10\%) against mean cost per session (USD, log scale). The dashed line connects the four configurations on the cost--score frontier. (b)~Mean margin (package score minus random expectation) across the 24 packages for each configuration. (c)~Mean margin by functional class (dots: configurations; $n$: packages in the class). Appendix Figure~\ref{fig:wet_matrix} shows the package-level results.}
    \label{fig:wet_leaderboard}
\end{figure}

\paragraph{All nine configurations beat random ranking on average, but configuration ordering depended on weighting.}
The first question is whether agents rank better than chance. On average, every configuration did: mean margins over random ranking ranged from $+0.072$ to $+0.122$ (Figure~\ref{fig:wet_leaderboard}a,b). On the 22 pairwise-accuracy packages, configurations averaged 0.555--0.604 against a random baseline of 0.500. Individual rankings mostly beat chance too, with 169 of the 214 rankings scoring above their package's random expectation.

Beating random does not settle the order among configurations, though. Ranking Scores ranged from 13.36\% for \agentI{} to 23.04\% for \agentA{} (a spread of 9.67 percentage points), yet the size of the lead depended on how packages were weighted. \agentA{} led when each package counted equally and also, at 29.03\%, when each of the 12 study families counted equally, ahead of \agentK{} at 25.70\% (Appendix Table~\ref{tab:wet_headroom_sensitivity}).

\paragraph{Screening gains were concentrated in particular packages.}
Averages can hide how unevenly the gains were distributed. The five packages with the highest mean normalized scores accounted for 66\% of the net gain over random on the Ranking Score scale (Appendix Figure~\ref{fig:wet_matrix}). By functional class, the two cellular delivery packages gave every configuration its largest mean margin ($+0.25$ to $+0.40$), whereas margins on the seven cellular proteome-editing packages stayed close to chance ($-0.015$ to $+0.037$; Figure~\ref{fig:wet_leaderboard}c). Across all classes, mean margin fell below chance on five packages.

The best configuration also changed from package to package. Even \agentI{}, which had the lowest Ranking Score, led on one molecular-motion panel with a score of 0.660, while \agentJ{} led on the other at 0.867, and \agentD{} and \agentK{} scored a perfect AP of 1.000 on the macrocyclic binder panel (package~18). Across the 276 pairs of packages, the mean Spearman correlation between their configuration rankings was $+0.015$, close to zero and consistent with no configuration being best everywhere, although with one session per configuration and package this cannot be separated from session-to-session noise.

\paragraph{Margins were higher on rounds that came with earlier measurements, but the rounds differ in more than that.}
Five packages supplied measurements from earlier rounds of the same study. All 45 sessions on them opened those readouts, and 29 showed evidence of using them in code or reports (20 in executed code). Pooling the five packages against the other 19 shows no gap in mean margin ($+0.092$ over 45 rankings versus $+0.091$ over 169), but the two groups are different assays. Three of these five packages (03, 05, and 08) are later experimental rounds of studies whose earlier, no-feedback rounds are also in the benchmark (02, 04, and 06--07, respectively). Within every paired study, agents achieved a higher mean margin on the later round with prior measurements than on the earlier round without them (for example, $+0.200$ versus $-0.048$ on the asymmetric sulfoxidation study). The difference was positive in 25 of 27 configuration--study pairs, averaging $+0.118$ (Appendix Table~\ref{tab:wet_prior_pairs}). Because a later round also has a different candidate pool, this does not show that the agents benefited from the earlier data; separating the two requires with-and-without ablations on identical pools (Section~\ref{sec:limits}).

\paragraph{Hy4 scored higher than five more expensive configurations.}
Score is only part of the picture, since sessions also differed widely in cost. Mean cost per session ranged from \$0.94 to \$27.91, about 30 to 1 (Figure~\ref{fig:wet_leaderboard}a), a much wider relative spread than the scores. Four configurations defined the observed cost--score frontier: \agentE{} at 17.64\% for \$0.94, \agentD{} at 18.32\% for \$1.18, \agentJ{} at 19.74\% for \$6.47, and \agentA{} at 23.04\% for \$15.83. Higher cost did not guarantee a higher score, though. \agentF{} cost about 20 times as much per session as \agentD{} and scored 3.86 percentage points lower, and \agentI{} cost the most of any configuration (\$27.91 per session, about 24 times \agentD{}'s cost) yet scored lowest (13.36\%). Because token prices differ across models, cost also diverged from session activity: \agentD{} averaged 195 requests and 148{,}000 output tokens per session, whereas \agentJ{} averaged 73 requests and 29{,}000 output tokens at more than five times the cost (Appendix Table~\ref{tab:wet_agent_configs}).

\subsection{Screening workflows and ranking quality}
\label{sec:screen_analysis}

\begin{figure}[!t]
    \centering
    \includegraphics[width=\linewidth]{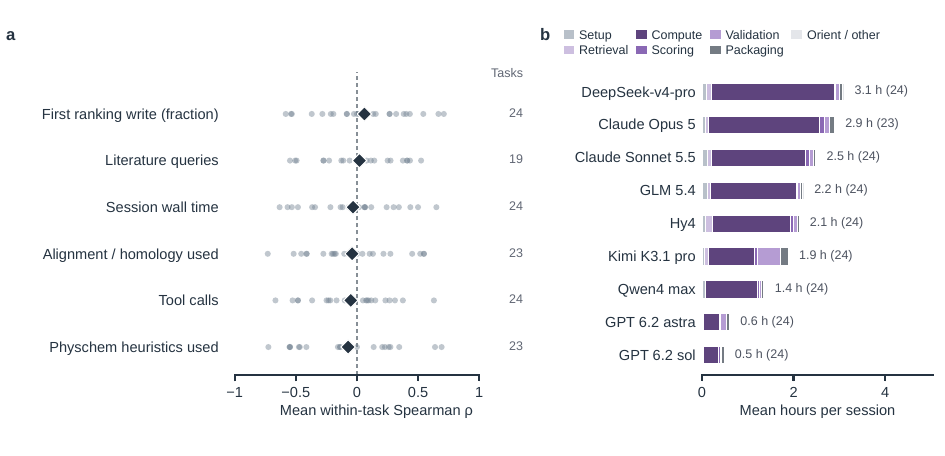}
    \caption{\textbf{Screening workflows and ranking quality.} (a)~Within-package Spearman correlations between margin over random ranking and six core process factors (gray dots: individual packages; diamonds: means across packages). Counts at right give the number of packages where each factor varied; the other process factors appear in Appendix Table~\ref{tab:wet_attribution_full}. (b)~Mean elapsed hours by configuration and rule-assigned workflow phase; Compute includes time spent waiting for tool results.}
    \label{fig:wet_trace}
\end{figure}

The scores above say how well each configuration ranked, but not how its sessions went. In model development (Section~\ref{sec:analysis}), process measures tracked outcomes: sessions that ran longer, logged more training attempts, and curated larger deduplicated corpora tended to generalize better. Does anything in the screening sessions' behavior do the same? To find out, we analyzed 34{,}395 tool calls across 215 traces, using all traces to describe workflow phases and the 214 rankings to compute within-package Spearman correlations with margin over random, then averaging those correlations across packages where each factor varied (Figure~\ref{fig:wet_trace}a).

\paragraph{Sessions relied on computational tools and varied sixfold in length.}
Most sessions used structural tools (207/215) or protein language model scores (175/215), and computation plus job-wait time accounted for 78\% of total elapsed hours. Mean session length ranged from 0.5~h for \agentK{} to 3.1~h for \agentE{} (Figure~\ref{fig:wet_trace}b).

\paragraph{Unlike model development, session effort and tool choices showed near-zero correlation with screening scores.}
Across all 12 general process measures, mean within-package correlations with margin remained small, ranging from $-0.13$ to $+0.07$ (Appendix Table~\ref{tab:wet_attribution_full}). Figure~\ref{fig:wet_trace}a shows six of them: session wall time averaged $\rho=-0.03$, tool calls $-0.05$, first ranking-write fraction $+0.06$, literature queries $+0.02$, alignment or homology search $-0.04$, and physicochemical heuristics $-0.07$. Grouping rankings into binary within-package contrasts for literature queries, alignment or homology, physicochemical heuristics, and early versus late ranking writes likewise gave small mean differences of at most about 0.2 package SD (Appendix~\ref{app:wet_trace}).

\paragraph{Case studies: one panel where candidate representation separated sessions, and the largest pool where every configuration beat random.}
Two packages show how these patterns look within a single candidate pool (Appendix Table~\ref{tab:wet_cases}). On the macrocyclic binder panel (package~18), \agentD{} and \agentK{} both achieved a perfect AP of 1.000 in 2.61 and 0.28~h, respectively, and \agentB{} reached 0.917. The trace audit also showed a difference in how agents represented the candidates, which is consistent with the gap in scores: \agentD{} and \agentB{} modeled them as cyclic peptides, whereas \agentC{} ranked them using linear-chain scores and fell to an AP of 0.360. On the largest panel (package~11, 4{,}483 proteome-editing candidates), every configuration scored above random ranking (pairwise accuracy 0.531--0.583), yet near-identical top scores came from very different session lengths: 0.583 in 5.08~h versus 0.569 in 4.04~h and 0.66~h.

Agents improved on random ranking across the corpus, but by uneven amounts across assays, and neither session duration nor coarse tool choices reliably predicted ranking quality. The screening leaderboard therefore evaluates how well an agent turns assay-specific biological context and available measurements into a ranking of experimentally tested candidates.

\section{Discussion and conclusion}
\label{sec:limits}\label{sec:conclusion}

Taken together, the two leaderboards of \benchmark{} reveal an asymmetry in what frontier agents can currently automate in protein design. 
In autonomous model development, agents can already execute the core engineering loop of building a reusable domain tool: across 72 sessions starting from public ProteinMPNN weights, every run produced an evaluable checkpoint, and \agentA{} reached an MDS of 54.55 against the specialist reference of 50, matching or outperforming published specialists on six of eight tasks. 
Better model scores were associated with larger datasets and more logged training attempts. Where paired scores were available, changes in validation and held-out NLL usually agreed (Section~\ref{sec:analysis}).
In candidate screening, all nine configurations beat random ranking on average (13.36--23.04\% of the available improvement), but gains varied widely across packages. Tool-call counts and session duration showed weak average correlations with the margin over random ranking within packages (Section~\ref{sec:screen_analysis}).

\textbf{Limitations.} First, native-sequence likelihood, sequence recovery, and refolded RMSD are computational endpoints; even where MDS gaps persist across sensitivity checks, they are measured on the benchmark scale and do not establish experimental folding, expression, or biochemical activity. 
Second, the two leaderboards are decoupled and exclude de novo backbone generation and closed-loop wet-lab validation. Third, published specialist checkpoints trained under their authors' original resources serve as same-input references rather than equal-budget human baselines. Fourth, process-level associations between research decisions and submission quality are observational and do not establish causality.

\clearpage
\bibliographystyle{unsrtnat}
\bibliography{manuscript}

\begin{thebibliography}{113}
\providecommand{\natexlab}[1]{#1}
\providecommand{\url}[1]{\texttt{#1}}
\expandafter\ifx\csname urlstyle\endcsname\relax
  \providecommand{\doi}[1]{doi: #1}\else
  \providecommand{\doi}{doi: \begingroup \urlstyle{rm}\Url}\fi

\bibitem[Swanson et~al.(2025)Swanson, Wu, Bulaong, Pak, and Zou]{virtuallab}
Kyle Swanson, Wesley Wu, Nash~L Bulaong, John~E Pak, and James Zou.
\newblock The virtual lab of ai agents designs new sars-cov-2 nanobodies.
\newblock \emph{Nature}, 646\penalty0 (8085):\penalty0 716--723, 2025.

\bibitem[Shanehsazzadeh(2026)]{claudescience2026}
Amir Shanehsazzadeh.
\newblock Autonomous de novo protein binder design with claude, 2026.

\bibitem[Uehara et~al.(2026)Uehara, Zhou, Park, Griffiths, Clyde, Shringarpure,
  Yuan, Rao, Bushuiev, Yu, Collins, Hendricks, Sangkhapreecha, Chu, Bachas, and
  Jiao]{gpt6protein2026}
Masatoshi Uehara, Edward Zhou, Joshua Park, Morgan Griffiths, Austin Clyde,
  Suyash Shringarpure, Yuan Yuan, Kevin Rao, Anton Bushuiev, Michael Yu,
  Kathryn~M. Collins, Jesse Hendricks, Puwanat Sangkhapreecha, Lee-Shin Chu,
  Sharrol Bachas, and Joy Jiao.
\newblock {GPT-6} as a universal foundation model for protein biology: Beyond
  specialized models.
\newblock Preprint, OpenAI, November 2026.
\newblock URL
  \url{https://cdn.openai.com/pdf/gpt-6-a-universal-foundation-model-for-protein-biology.pdf}.
\newblock Dated November 24, 2026.

\bibitem[Watson et~al.(2023)Watson, Juergens, Bennett, Trippe, Yim, Eisenach,
  Ahern, Borst, Ragotte, Milles, et~al.]{rfdiffusion}
Joseph~L Watson, David Juergens, Nathaniel~R Bennett, Brian~L Trippe, Jason
  Yim, Helen~E Eisenach, Woody Ahern, Andrew~J Borst, Robert~J Ragotte, Lukas~F
  Milles, et~al.
\newblock De novo design of protein structure and function with rfdiffusion.
\newblock \emph{Nature}, 620\penalty0 (7976):\penalty0 1089--1100, 2023.

\bibitem[Dauparas et~al.(2022)Dauparas, Anishchenko, Bennett, Bai, Ragotte,
  Milles, Wicky, Courbet, de~Haas, Bethel, et~al.]{proteinmpnn}
Justas Dauparas, Ivan Anishchenko, Nathaniel Bennett, Hua Bai, Robert~J
  Ragotte, Lukas~F Milles, Basile~IM Wicky, Alexis Courbet, Rob~J de~Haas,
  Neville Bethel, et~al.
\newblock Robust deep learning--based protein sequence design using
  proteinmpnn.
\newblock \emph{Science}, 378\penalty0 (6615):\penalty0 49--56, 2022.

\bibitem[Jumper et~al.(2021)Jumper, Evans, Pritzel, Green, Figurnov,
  Ronneberger, Tunyasuvunakool, Bates, {\v{Z}}{\'\i}dek, Potapenko,
  et~al.]{alphafold2}
John Jumper, Richard Evans, Alexander Pritzel, Tim Green, Michael Figurnov,
  Olaf Ronneberger, Kathryn Tunyasuvunakool, Russ Bates, Augustin
  {\v{Z}}{\'\i}dek, Anna Potapenko, et~al.
\newblock Highly accurate protein structure prediction with alphafold.
\newblock \emph{nature}, 596\penalty0 (7873):\penalty0 583--589, 2021.

\bibitem[Butcher et~al.(2026)Butcher, Chen, Hunt, Haas, Dai, Sharma, Mitra,
  Salike, Koob, Muraishi, et~al.]{chaperone2026}
Jasper Butcher, Jie Chen, Andrew Hunt, Cyrus~M Haas, Wenzhao Dai, Shajesh
  Sharma, Raktim Mitra, Saman Salike, Jeremy Koob, Aiko Muraishi, et~al.
\newblock Reliable and efficient agentic protein design with toolset
  harnessing.
\newblock \emph{bioRxiv}, pages 2026--10, 2026.

\bibitem[Kim and Romero(2026)]{biodesignbench}
Jeonghyeon Kim and Philip Romero.
\newblock Benchmarking and behavioral characterization of llm agents for
  protein design.
\newblock \emph{bioRxiv}, pages 2026--05, 2026.

\bibitem[Cai et~al.(2026)Cai, Jeyapragasan, Nedungadi, Yukich, and
  Donoughe]{able}
Bryce Cai, Geetha Jeyapragasan, Samira Nedungadi, Jake Yukich, and Seth
  Donoughe.
\newblock Agentic baim-llm evaluation (able): Benchmarking llm use of protein
  design tools.
\newblock \emph{arXiv preprint arXiv:2609.05818}, 2026.

\bibitem[Seo et~al.(2026)Seo, Ahn, Park, Han, Lee, Yang, Liu, Brown, Chen,
  Nesr, et~al.]{vibeproteinbench}
Hyunjin Seo, Hongjoon Ahn, Jimin Park, Sungjun Han, Gyubok Lee, Soojung Yang,
  Cheng-Hao Liu, Joseph~S Brown, Leo Chen, Gina~El Nesr, et~al.
\newblock Vibeproteinbench: An evaluation benchmark for language-interfaced
  vibe protein design.
\newblock \emph{arXiv preprint arXiv:2605.10978}, 2026.

\bibitem[Xu et~al.(2026)Xu, Feng, Zha, He, He, Xiao, and Gao]{proteinmcp}
Xiaopeng Xu, Chenjie Feng, Chao Zha, Wenjia He, Maolin He, Bin Xiao, and Xin
  Gao.
\newblock Proteinmcp: An agentic ai framework for autonomous protein
  engineering.
\newblock \emph{Protein Science}, 35\penalty0 (4):\penalty0 e70547, 2026.

\bibitem[Srikanth et~al.(2026)Srikanth, Zhao, Xu, Wu, and Jiang]{aide2}
Dhruv Srikanth, Bingchen Zhao, Dixing Xu, Yuxiang Wu, and Zhengyao Jiang.
\newblock Recursive self-improvement of ai research agents.
\newblock \emph{arXiv preprint arXiv:2609.26457}, 2026.

\bibitem[Meng et~al.(2026)Meng, Zhang, Papakostas, Cao, Hu, Lu, Zhang, Zhou,
  Meng, Ren, et~al.]{swarmrsi}
Qianru Meng, Xi~Zhang, Konstantinos Papakostas, Congfeng Cao, Wenxiang Hu,
  Tianyi Lu, Xiao Zhang, Lun Zhou, Zaiqiao Meng, Zhaochun Ren, et~al.
\newblock Swarmrsi: Recursive self-improvement through evolving scientific
  agent swarm.
\newblock \emph{arXiv preprint arXiv:2610.20431}, 2026.

\bibitem[Hou et~al.(2026)Hou, Yang, Liu, Tang, Yang, Yang, Team,
  et~al.]{enzymersi}
Yuejie Hou, Lixiang Yang, Yisi Liu, Weiting Tang, Yueyuxiao Yang, Meng Yang,
  Genoria~AI Team, et~al.
\newblock Enzymersi: A dual-loop recursive self-improvement system for enzyme
  design.
\newblock \emph{arXiv preprint arXiv:2611.06321}, 2026.

\bibitem[Wang et~al.(2023{\natexlab{a}})Wang, Xie, Jiang, Mandlekar, Xiao, Zhu,
  Fan, and Anandkumar]{voyager}
Guanzhi Wang, Yuqi Xie, Yunfan Jiang, Ajay Mandlekar, Chaowei Xiao, Yuke Zhu,
  Linxi Fan, and Anima Anandkumar.
\newblock Voyager: An open-ended embodied agent with large language models.
\newblock \emph{arXiv preprint arXiv:2305.16291}, 2023{\natexlab{a}}.

\bibitem[Zheng et~al.(2025)Zheng, Fatemi, Jin, Wang, Gandhi, Song, Gu,
  Srinivasa, Liu, Neubig, et~al.]{skillweaver}
Boyuan Zheng, Michael~Y Fatemi, Xiaolong Jin, Zora~Zhiruo Wang, Apurva Gandhi,
  Yueqi Song, Yu~Gu, Jayanth Srinivasa, Gaowen Liu, Graham Neubig, et~al.
\newblock Skillweaver: Web agents can self-improve by discovering and honing
  skills.
\newblock \emph{arXiv preprint arXiv:2504.07079}, 2025.

\bibitem[Zhang et~al.(2026{\natexlab{a}})Zhang, Hu, Upasani, Ma, Hong,
  Kamanuru, Rainton, Wu, Ji, Li, et~al.]{ace}
Qizheng Zhang, Changran Hu, Shubhangi Upasani, Boyuan Ma, Fenglu Hong,
  Vamsidhar Kamanuru, Jay Rainton, Chen Wu, Mengmeng Ji, Hanchen Li, et~al.
\newblock Agentic context engineering: Evolving contexts for self-improving
  language models.
\newblock In \emph{International Conference on Learning Representations},
  volume 2026, pages 86069--86100, 2026{\natexlab{a}}.

\bibitem[Zhang et~al.(2026{\natexlab{b}})Zhang, Hu, Lu, Lange, and Clune]{dgm}
Jenny Zhang, Shengran Hu, Cong Lu, Robert Lange, and Jeff Clune.
\newblock Darwin g{\"o}del machine: Open-ended evolution of self-improving
  agents.
\newblock In \emph{International Conference on Learning Representations},
  volume 2026, pages 104223--104294, 2026{\natexlab{b}}.

\bibitem[Jin et~al.(2025)Jin, Zhang, Wang, and Cong]{stella}
Ruofan Jin, Zaixi Zhang, Mengdi Wang, and Le~Cong.
\newblock Stella: Self-evolving llm agent for biomedical research.
\newblock \emph{arXiv preprint arXiv:2507.02004}, 2025.

\bibitem[Zhou et~al.(2026)Zhou, Hu, Luo, Shang, Fang, Chen, Xiao, and
  Zhang]{codingselfevolving}
Hao Zhou, Haichuan Hu, Tianyu Luo, Ye~Shang, Chunrong Fang, Zhenyu Chen, Liang
  Xiao, and Quanjun Zhang.
\newblock Self-evolving coding agents.
\newblock \emph{arXiv preprint arXiv:2608.03392}, 2026.

\bibitem[Tan et~al.(2026{\natexlab{a}})Tan, Zhang, Li, Yu, Zhong, Zhou, Dong,
  and Hong]{venusfactory2}
Yang Tan, Lingrong Zhang, Mingchen Li, Yuanxi Yu, Bozitao Zhong, Bingxin Zhou,
  Nanqing Dong, and Liang Hong.
\newblock Self-evolving ai agents for protein discovery and directed evolution.
\newblock \emph{arXiv preprint arXiv:2603.27303}, 2026{\natexlab{a}}.

\bibitem[Lin et~al.(2026)Lin, Zhou, and Zhou]{hyinv}
Haowei Lin, Cai Zhou, and Xiangxin Zhou.
\newblock Hyinv technical report.
\newblock \emph{arXiv preprint arXiv:2611.11997}, 2026.

\bibitem[Ertelt et~al.(2024)Ertelt, Schlegel, Beining, Kaysser, Meiler, and
  Schoeder]{hypermpnn}
Moritz Ertelt, Phillip Schlegel, Max Beining, Leonard Kaysser, Jens Meiler, and
  Clara~T Schoeder.
\newblock Hypermpnn--a general strategy to design thermostable proteins learned
  from hyperthermophiles.
\newblock \emph{bioRxiv}, 2024.

\bibitem[Powers et~al.(2026)Powers, Janthana, and Hosseinzadeh]{cyclicmpnn}
Andrew~C Powers, Yanapat Janthana, and Parisa Hosseinzadeh.
\newblock Cyclicmpnn: Stable cyclic peptide sequence generation.
\newblock \emph{bioRxiv}, 2026.

\bibitem[Bennett et~al.(2023)Bennett, Coventry, Goreshnik, Huang, Allen,
  Vafeados, Peng, Dauparas, Baek, Stewart, et~al.]{bennett2023}
Nathaniel~R Bennett, Brian Coventry, Inna Goreshnik, Buwei Huang, Aza Allen,
  Dionne Vafeados, Ying~Po Peng, Justas Dauparas, Minkyung Baek, Lance Stewart,
  et~al.
\newblock Improving de novo protein binder design with deep learning.
\newblock \emph{Nature Communications}, 14\penalty0 (1):\penalty0 2625, 2023.

\bibitem[Johnson et~al.(2025)Johnson, Fu, Viknander, Goldin, Monaco, Zelezniak,
  and Yang]{compss}
Sean~R Johnson, Xiaozhi Fu, Sandra Viknander, Clara Goldin, Sarah Monaco,
  Aleksej Zelezniak, and Kevin~K Yang.
\newblock Computational scoring and experimental evaluation of enzymes
  generated by neural networks.
\newblock \emph{Nature biotechnology}, 43\penalty0 (3):\penalty0 396--405,
  2025.

\bibitem[Garcia et~al.(2026)Garcia, Dixit, and Rocklin]{garciarocklin}
Mario Garcia, Sugyan~M Dixit, and Gabriel~J Rocklin.
\newblock Evaluating zero-shot prediction of monomeric protein design success
  by alphafold, esmfold, and proteinmpnn.
\newblock \emph{Protein Science}, 35\penalty0 (2):\penalty0 e70453, 2026.

\bibitem[Overath et~al.(2025)Overath, Rygaard, Jacobsen, Brasas, Morell,
  Sormanni, and Jenkins]{overath}
Max~D Overath, Andreas~SH Rygaard, Christian~P Jacobsen, Valentas Brasas,
  Oliver Morell, Pietro Sormanni, and Timothy~P Jenkins.
\newblock Predicting experimental success in de novo binder design: a
  meta-analysis of 3,766 experimentally characterised binders.
\newblock \emph{BioRxiv}, pages 2025--08, 2025.

\bibitem[Miller et~al.(2025)Miller, Greenig, Tenmann, and Wang]{biomlbench}
Henry~E Miller, Matthew Greenig, Benjamin Tenmann, and Bo~Wang.
\newblock Bioml-bench: Evaluation of ai agents for end-to-end biomedical ml.
\newblock \emph{bioRxiv}, pages 2025--09, 2025.

\bibitem[Li et~al.(2026{\natexlab{a}})Li, Zhang, Du, Song, Zhang, and
  Song]{bioxarenapro}
Loka Li, Duzhen Zhang, Xingbo Du, Leonard Song, Kun Zhang, and Le~Song.
\newblock Bioxarena-pro: a research-grade benchmark for autonomous biomedical
  machine learning agents.
\newblock \emph{arXiv preprint arXiv:2611.13994}, 2026{\natexlab{a}}.

\bibitem[Team et~al.(2026{\natexlab{a}})]{tbscience}
Terminal-Bench-Science Team et~al.
\newblock Terminal-bench-science: Evaluating ai agents on research workflows
  across scientific domains.
\newblock \emph{Zenodo}, 2026{\natexlab{a}}.

\bibitem[Wen and Liu(2026)]{autonomoussciencebench}
Yibo Wen and Han Liu.
\newblock Autonomous science bench: Evaluating ai agents for autonomous
  scientific discovery.
\newblock \emph{arXiv preprint arXiv:2610.18449}, 2026.

\bibitem[Han et~al.(2026)Han, Scherm, Rustagi, and Abusharkh]{frontierbioml}
Asriel Han, Dominik Scherm, Rohit Rustagi, and Ibrahim Abusharkh.
\newblock Frontierbioml: Evaluating agents on machine learning tasks in
  computational biology.
\newblock \emph{Valen Labs Blog}, 2026.
\newblock https://www.frontierbioml.com.

\bibitem[Muthupandiyan et~al.(2026)Muthupandiyan, Dur, Walker, Flesch, Ghanem,
  Suddell, Harper-Donnelly, Rose, G{\~A}{\c{k}}tting, Breen, et~al.]{reprobait}
Shiv Muthupandiyan, Tolga~H Dur, Mac Walker, Timo Flesch, Mahmoud Ghanem, Steph
  Suddell, Giles Harper-Donnelly, Sophie Rose, Jasper G{\~A}{\c{k}}tting,
  Coleman Breen, et~al.
\newblock Reprobait: Can coding agents build their own biological ai tools?
\newblock \emph{arXiv preprint arXiv:2610.19810}, 2026.

\bibitem[Sehwag et~al.(2026)Sehwag, Lau, Oskouie, Shabihi, Liang, Toledo,
  Mangialardi, Fonrouge, Cardona, Vergara, et~al.]{scipredict}
Udari~Madhushani Sehwag, Elaine Lau, Haniyeh~Ehsani Oskouie, Shayan Shabihi,
  Erich Liang, Andrea Toledo, Guillermo Mangialardi, Sergio Fonrouge,
  Ed-Yeremai~Hernandez Cardona, Paula Vergara, et~al.
\newblock Scipredict: Can llms predict the outcomes of scientific experiments
  in natural sciences?
\newblock \emph{arXiv preprint arXiv:2604.10718}, 2026.

\bibitem[De~Brouwer et~al.(2026)De~Brouwer, Edwards, Wu, Collier, Heimberg, Li,
  Subramaniam, Hajiramezanali, Richmond, H{\"u}tter, et~al.]{assaybench}
Edward De~Brouwer, Carl Edwards, Alexander Wu, Jenna Collier, Graham Heimberg,
  Xiner Li, Meena Subramaniam, Ehsan Hajiramezanali, David Richmond,
  Jan-Christian H{\"u}tter, et~al.
\newblock Assaybench: An assay-level virtual cell benchmark for llms and
  agents.
\newblock \emph{arXiv preprint arXiv:2605.10876}, 2026.

\bibitem[Tu et~al.(2026)Tu, Liu, Sun, Wu, Qi, Wu, Zhou, Yang, Zhang, Wu,
  et~al.]{spu}
Zengji Tu, Xiang Liu, Jiarui Sun, Ruoyu Wu, Zhihui Qi, Chengda Wu, Yutao Zhou,
  Bo~Yang, Ziyan Zhang, Jialong Wu, et~al.
\newblock Science prediction universe.
\newblock \emph{arXiv preprint arXiv:2611.15049}, 2026.

\bibitem[Lee et~al.(2026{\natexlab{a}})Lee, Seamann, Chung, Zhao, Maddamsetti,
  and Khare]{halompnn}
Alyssa~Lu Lee, Austin Seamann, Gwendolyn Chung, Clairie Zhao, Rohan
  Maddamsetti, and Sagar~D Khare.
\newblock Halompnn: retraining proteinmpnn on halophilic proteomes for
  salt-tolerant enzyme design.
\newblock \emph{bioRxiv}, pages 2026--08, 2026{\natexlab{a}}.

\bibitem[Li et~al.(2026{\natexlab{b}})Li, Guo, and Song]{memconverter}
Jun Li, Haozhe Guo, and Chen Song.
\newblock Memconverter: an iterative pipeline for reprogramming protein
  localization in membrane or aqueous solution.
\newblock \emph{Journal of Chemical Theory and Computation}, 22\penalty0
  (4):\penalty0 2028--2042, 2026{\natexlab{b}}.

\bibitem[Dreyer et~al.(2023)Dreyer, Cutting, Schneider, Kenlay, and
  Deane]{abmpnn}
Fr{\'e}d{\'e}ric~A Dreyer, Daniel Cutting, Constantin Schneider, Henry Kenlay,
  and Charlotte~M Deane.
\newblock Inverse folding for antibody sequence design using deep learning.
\newblock \emph{arXiv preprint arXiv:2310.19513}, 2023.

\bibitem[Jacobsen et~al.(2026)Jacobsen, Deweid, Birnbaum, Gormsen, Fryer, Jagd,
  Hald, Rasch, Jenkins, and Ovchinnikov]{protonpottsmpnn}
Christian~P Jacobsen, Lukas Deweid, Foster Birnbaum, Line~W Gormsen, Thomas
  Fryer, Ulla Jagd, Andreas Hald, Morten~G Rasch, Timothy Jenkins, and Sergey
  Ovchinnikov.
\newblock ph-sensitive binder design with proton-pottsmpnn.
\newblock \emph{bioRxiv}, pages 2026--09, 2026.

\bibitem[Abrudan et~al.(2025)Abrudan, Ojeda, Joshi, Greenig, Engelberger,
  Khmelinskaia, Meiler, Vendruscolo, and Knowles]{dynamicmpnn}
Alex Abrudan, Sebastian~Pujalte Ojeda, Chaitanya~K Joshi, Matthew Greenig,
  Felipe Engelberger, Alena Khmelinskaia, Jens Meiler, Michele Vendruscolo, and
  Tuomas~PJ Knowles.
\newblock Multi-state protein design with dynamicmpnn.
\newblock \emph{arXiv preprint arXiv:2507.21938}, 2025.

\bibitem[Kubaney et~al.(2025)Kubaney, Favor, McHugh, Mitra, Pecoraro, Dauparas,
  Glasscock, and Baker]{nampnn}
Andrew Kubaney, Andrew Favor, Lilian McHugh, Raktim Mitra, Robert Pecoraro,
  Justas Dauparas, Cameron Glasscock, and David Baker.
\newblock Rna sequence design and protein--dna specificity prediction with
  na-mpnn.
\newblock \emph{bioRxiv}, 2025.

\bibitem[Laurent et~al.(2024)Laurent, Janizek, Ruzo, Hinks, Hammerling,
  Narayanan, Ponnapati, White, and Rodriques]{labbench}
Jon~M Laurent, Joseph~D Janizek, Michael Ruzo, Michaela~M Hinks, Michael~J
  Hammerling, Siddharth Narayanan, Manvitha Ponnapati, Andrew~D White, and
  Samuel~G Rodriques.
\newblock Lab-bench: Measuring capabilities of language models for biology
  research.
\newblock \emph{arXiv preprint arXiv:2407.10362}, 2024.

\bibitem[Mitchener et~al.(2025)Mitchener, Laurent, Andonian, Tenmann,
  Narayanan, Wellawatte, White, Sani, and Rodriques]{bixbench}
Ludovico Mitchener, Jon~M Laurent, Alex Andonian, Benjamin Tenmann, Siddharth
  Narayanan, Geemi~P Wellawatte, Andrew White, Lorenzo Sani, and Samuel~G
  Rodriques.
\newblock Bixbench: a comprehensive benchmark for llm-based agents in
  computational biology.
\newblock \emph{arXiv preprint arXiv:2503.00096}, 2025.

\bibitem[Chen et~al.(2025)Chen, Chen, Ning, Zhang, Wang, Yu, Li, Liao, Wei, Lu,
  et~al.]{scienceagentbench}
Ziru Chen, Shijie Chen, Yuting Ning, Qianheng Zhang, Boshi Wang, Botao Yu,
  Yifei Li, Zeyi Liao, Chen Wei, Zitong Lu, et~al.
\newblock Scienceagentbench: Toward rigorous assessment of language agents for
  data-driven scientific discovery.
\newblock In \emph{International Conference on Learning Representations},
  volume 2025, pages 96934--96990, 2025.

\bibitem[Tian et~al.(2024)Tian, Gao, Zhang, Chen, Fan, Guo, Haas, Ji,
  Krongchon, Li, et~al.]{scicode}
Minyang Tian, Luyu Gao, Shizhuo~D Zhang, Xinan Chen, Cunwei Fan, Xuefei Guo,
  Roland Haas, Pan Ji, Kittithat Krongchon, Yao Li, et~al.
\newblock Scicode: A research coding benchmark curated by scientists.
\newblock \emph{Advances in Neural Information Processing Systems},
  37:\penalty0 30624--30650, 2024.

\bibitem[Huang et~al.(2026)Huang, Zhang, Wang, Qu, Lu, Li, Roohani, Qiu, Cao,
  Li, Zhang, Yin, Wierenga, Kavi, Liu, She, Marwaha, Carter, Zhou, Wheeler,
  Bernstein, Wang, He, Zhou, Snyder, Cong, Regev, and Leskovec]{biomni}
Kexin Huang, Serena Zhang, Hanchen Wang, Yuanhao Qu, Yingzhou Lu, Ryan Li,
  Yusuf Roohani, Lin Qiu, Shiyi Cao, Gavin Li, Junze Zhang, Di~Yin, Rick
  Wierenga, Deniz Kavi, Sherry Liu, Tianwei She, Shruti Marwaha, Jennefer~N.
  Carter, Xin Zhou, Matthew~T. Wheeler, Jonathan~A. Bernstein, Mengdi Wang,
  Peng He, Jingtian Zhou, Michael~P. Snyder, Le~Cong, Aviv Regev, and Jure
  Leskovec.
\newblock Autonomous biomedical research with an artificial intelligence agent.
\newblock \emph{Science}, 393\penalty0 (6813):\penalty0 eadz4351, 2026.
\newblock \doi{10.1126/science.adz4351}.
\newblock URL \url{https://www.science.org/doi/abs/10.1126/science.adz4351}.

\bibitem[Roohani et~al.(2025)Roohani, Lee, Huang, Vora, Steinhart, Huang,
  Marson, Liang, and Leskovec]{biodiscoveryagent}
Yusuf Roohani, Andrew Lee, Qian Huang, Jian Vora, Zachary Steinhart, Kexin
  Huang, Alexander Marson, Percy Liang, and Jure Leskovec.
\newblock Biodiscoveryagent: An ai agent for designing genetic perturbation
  experiments.
\newblock In \emph{International Conference on Learning Representations},
  volume 2025, pages 26417--26466, 2025.

\bibitem[Ghafarollahi and Buehler(2024)]{protagents}
Alireza Ghafarollahi and Markus~J Buehler.
\newblock Protagents: protein discovery via large language model multi-agent
  collaborations combining physics and machine learning.
\newblock \emph{Digital Discovery}, 3\penalty0 (7):\penalty0 1389--1409, 2024.

\bibitem[Ge et~al.(2026)Ge, Zhu, Zhang, Xiao, Bao, Xie, Chen, Lu, Wang, Guan,
  et~al.]{autobinder}
Fukang Ge, Jiarui Zhu, Linjie Zhang, Haowen Xiao, Xiangcheng Bao, Fangnan Xie,
  Danyang Chen, Yanrui Lu, Yuting Wang, Ziqian Guan, et~al.
\newblock Autobinder agent: An mcp-based agent for end-to-end protein binder
  design.
\newblock \emph{arXiv preprint arXiv:2602.00019}, 2026.

\bibitem[Teneggi et~al.(2026)Teneggi, Turzo, Marwah, Bietti, Renfrew, Mulligan,
  and Golkar]{agentrosetta}
Jacopo Teneggi, SM~Turzo, Tanya Marwah, Alberto Bietti, P~Douglas Renfrew,
  Vikram~Khipple Mulligan, and Siavash Golkar.
\newblock Protein design with agent rosetta: A case study for specialized
  scientific agents.
\newblock \emph{arXiv preprint arXiv:2603.15952}, 2026.

\bibitem[Jeon et~al.(2026)Jeon, Song, Kim, and Zhong]{trex}
Minkyu Jeon, Jinyeop Song, Jina Kim, and Ellen~D Zhong.
\newblock Agentic campaign control for high-throughput de novo binder design.
\newblock \emph{BioRxiv}, pages 2026--09, 2026.

\bibitem[Team et~al.(2026{\natexlab{b}})Team, Schmon, Pretorius, Mathis,
  Bartke-Croughan, Puvanendran, Vuckovic, Kenlay, Vlachynsk{\'a}, Bridgland,
  et~al.]{latenty}
Latent~Labs Team, Sebastian~M Schmon, Daniella Pretorius, Simon Mathis, Rebecca
  Bartke-Croughan, Aishaini Puvanendran, James Vuckovic, Henry Kenlay,
  M{\'a}ria Vlachynsk{\'a}, Alex Bridgland, et~al.
\newblock Latent-y: A lab-validated autonomous agent for de novo drug design.
\newblock \emph{arXiv preprint arXiv:2603.29727}, 2026{\natexlab{b}}.

\bibitem[Wang et~al.(2026{\natexlab{a}})Wang, Li, Le, Yan, Zhang, Yang, Zhao,
  Li, and Shao]{drylabbench}
Yuzhen Wang, Chunxiao Li, Baichen Le, Lewen Yan, Jie Zhang, Yucheng~T Yang,
  Xing-Ming Zhao, Lijun Li, and Jing Shao.
\newblock Drylab-bench: Benchmarking the biosecurity risk of agentic llm
  mutation design.
\newblock \emph{arXiv preprint arXiv:2610.13116}, 2026{\natexlab{a}}.

\bibitem[Robeyns et~al.(2025)Robeyns, Szummer, and Aitchison]{sica}
Maxime Robeyns, Martin Szummer, and Laurence Aitchison.
\newblock A self-improving coding agent.
\newblock \emph{arXiv preprint arXiv:2504.15228}, 2025.

\bibitem[Zhang et~al.(2026{\natexlab{c}})Zhang, Liu, Shen, Xiao, Lin, Xu,
  Cambria, Tang, and Luo]{scienceclaw}
Mingda Zhang, Wenjin Liu, Tiesunlong Shen, Zikai Xiao, Zhenghong Lin, Qing Xu,
  Erik Cambria, Xiaoying Tang, and Haoran Luo.
\newblock Scienceclaw: Benchmarking continual self-evolution of ai-for-science
  agents across the natural and social sciences.
\newblock \emph{arXiv preprint arXiv:2610.08691}, 2026{\natexlab{c}}.

\bibitem[Gao et~al.(2025)Gao, Geng, Hua, Hu, Juan, Liu, Liu, Qiu, Qi, Wu,
  et~al.]{gaoselfevolving}
Huan-ang Gao, Jiayi Geng, Wenyue Hua, Mengkang Hu, Xinzhe Juan, Hongzhang Liu,
  Shilong Liu, Jiahao Qiu, Xuan Qi, Yiran Wu, et~al.
\newblock A survey of self-evolving agents: What, when, how, and where to
  evolve on the path to artificial super intelligence.
\newblock \emph{arXiv preprint arXiv:2507.21046}, 2025.

\bibitem[Novikov et~al.(2025)Novikov, V{\~u}, Eisenberger, Dupont, Huang,
  Wagner, Shirobokov, Kozlovskii, Ruiz, Mehrabian, et~al.]{alphaevolve}
Alexander Novikov, Ng{\^a}n V{\~u}, Marvin Eisenberger, Emilien Dupont, Po-Sen
  Huang, Adam~Zsolt Wagner, Sergey Shirobokov, Borislav Kozlovskii,
  Francisco~JR Ruiz, Abbas Mehrabian, et~al.
\newblock Alphaevolve: A coding agent for scientific and algorithmic discovery.
\newblock \emph{arXiv preprint arXiv:2506.13131}, 2025.

\bibitem[Lu et~al.(2024)Lu, Lu, Lange, Foerster, Clune, and Ha]{aiscientist}
Chris Lu, Cong Lu, Robert~Tjarko Lange, Jakob Foerster, Jeff Clune, and David
  Ha.
\newblock The ai scientist: Towards fully automated open-ended scientific
  discovery.
\newblock \emph{arXiv preprint arXiv:2408.06292}, 2024.

\bibitem[Yamada et~al.(2025)Yamada, Lange, Lu, Hu, Lu, Foerster, Clune, and
  Ha]{aiscientistv2}
Yutaro Yamada, Robert~Tjarko Lange, Cong Lu, Shengran Hu, Chris Lu, Jakob
  Foerster, Jeff Clune, and David Ha.
\newblock The ai scientist-v2: Workshop-level automated scientific discovery
  via agentic tree search.
\newblock \emph{arXiv preprint arXiv:2504.08066}, 2025.

\bibitem[Weng et~al.(2026)Weng, Zhu, Xie, Sun, Lin, Liu, and
  Zhang]{deepscientist}
Yixuan Weng, Minjun Zhu, Qiujie Xie, Qiyao Sun, Zhen Lin, Sifan Liu, and Yue
  Zhang.
\newblock Deepscientist: Advancing frontier-pushing scientific findings
  progressively.
\newblock In \emph{International Conference on Learning Representations},
  volume 2026, pages 47981--48037, 2026.

\bibitem[Ayg{\"u}n et~al.(2026)Ayg{\"u}n, Belyaeva, Comanici, Coram, Cui,
  Garrison, Johnston, Kast, McLean, Norgaard, et~al.]{era}
Eser Ayg{\"u}n, Anastasiya Belyaeva, Gheorghe Comanici, Marc Coram, Hao Cui,
  Jake Garrison, Renee Johnston, Anton Kast, Cory~Y McLean, Peter Norgaard,
  et~al.
\newblock An ai system to help scientists write expert-level empirical
  software.
\newblock \emph{Nature}, pages 1--3, 2026.

\bibitem[Qu et~al.(2026)Qu, Fan, Liu, Zhou, Shen, Fu, and Liu]{rsienv}
Wanying Qu, Zhiyuan Fan, Jiyao Liu, Jiang Zhou, Jianghan Shen, Yanwei Fu, and
  Dongrui Liu.
\newblock Rsi-env: An open-ended environment for recursive self-improvement of
  agents.
\newblock \emph{arXiv preprint arXiv:2611.01736}, 2026.

\bibitem[Wang et~al.(2026{\natexlab{b}})Wang, Wu, Chen, Xie, Ye, Meng, Tang,
  Gu, and Song]{paretorsigym}
Haojin Wang, Yangzhen Wu, Zeyi Chen, Jian Xie, Jiaying Ye, Lili Meng, Shuyun
  Tang, Shangding Gu, and Dawn Song.
\newblock Paretorsi-gym: Can ai agents improve language models across multiple
  domains?
\newblock \emph{arXiv preprint arXiv:2610.34386}, 2026{\natexlab{b}}.

\bibitem[Gao et~al.(2026{\natexlab{a}})Gao, Yu, Yin, Shi, Cai, He, and
  Lyu]{rsidojo}
Shuzheng Gao, Zhaojian Yu, Penghao Yin, Yuling Shi, Kai Cai, Shilin He, and
  Michael~R Lyu.
\newblock Training llm agents to automate llm post-training with rsi-dojo.
\newblock \emph{arXiv preprint arXiv:2611.03698}, 2026{\natexlab{a}}.

\bibitem[Zhang et~al.(2026{\natexlab{d}})Zhang, Cheng, Yuan, Zhang, Shim,
  Krishnan, Rosen, Sun, Wang, Deng, et~al.]{molrsi}
Yikun Zhang, Xiwei Cheng, Mingze Yuan, Yu~Zhang, Brian Shim, Aarti Krishnan,
  Daniel Rosen, Kunyang Sun, Yingze Wang, Zhenfeng Deng, et~al.
\newblock Molrsi: A recursive self-improving ai agent for molecular discovery.
\newblock \emph{arXiv preprint arXiv:2610.39714}, 2026{\natexlab{d}}.

\bibitem[Gao et~al.(2026{\natexlab{b}})Gao, Fang, and Zitnik]{autoscientists}
Shanghua Gao, Ada Fang, and Marinka Zitnik.
\newblock Autoscientists: Self-organizing agent teams for long-running
  scientific experimentation.
\newblock \emph{arXiv preprint arXiv:2605.28655}, 2026{\natexlab{b}}.

\bibitem[Huang et~al.(2024)Huang, Vora, Liang, and Leskovec]{mlagentbench}
Qian Huang, Jian Vora, Percy Liang, and Jure Leskovec.
\newblock Mlagentbench: evaluating language agents on machine learning
  experimentation.
\newblock In \emph{Proceedings of the 41st International Conference on Machine
  Learning}, ICML'24. JMLR.org, 2024.

\bibitem[Chan et~al.(2025)Chan, Chowdhury, Jaffe, Aung, Sherburn, Mays,
  Starace, Liu, Maksin, Patwardhan, et~al.]{mlebench}
Jun~Shern Chan, Neil Chowdhury, Oliver Jaffe, James Aung, Dane Sherburn, Evan
  Mays, Giulio Starace, Kevin Liu, Leon Maksin, Tejal Patwardhan, et~al.
\newblock Mle-bench: Evaluating machine learning agents on machine learning
  engineering.
\newblock In \emph{International Conference on Learning Representations},
  volume 2025, pages 50466--50494, 2025.

\bibitem[Nathani et~al.(2025)Nathani, Madaan, Roberts, Bashlykov, Menon, Moens,
  Plekhanov, Budhiraja, Magka, Vorotilov, Chaurasia, Hupkes, Cabral, Shavrina,
  Foerster, Bachrach, Wang, and Raileanu]{mlgym}
Deepak Nathani, Lovish Madaan, Nicholas Roberts, Nikolay Bashlykov, Ajay Menon,
  Vincent Moens, Mikhail Plekhanov, Amar Budhiraja, Despoina Magka, Vladislav
  Vorotilov, Gaurav Chaurasia, Dieuwke Hupkes, Ricardo~Silveira Cabral, Tatiana
  Shavrina, Jakob~Nicolaus Foerster, Yoram Bachrach, William~Yang Wang, and
  Roberta Raileanu.
\newblock {MLG}ym: A new framework and benchmark for advancing {AI} research
  agents.
\newblock In \emph{Second Conference on Language Modeling}, 2025.
\newblock URL \url{https://openreview.net/forum?id=ryTr83DxRq}.

\bibitem[Wijk et~al.(2025)Wijk, Lin, Becker, Jawhar, Parikh, Broadley, Chan,
  Chen, Clymer, Dhyani, et~al.]{rebench}
Hjalmar Wijk, Tao~Roa Lin, Joel Becker, Sami Jawhar, Neev Parikh, Thomas
  Broadley, Lawrence Chan, Michael Chen, Joshua~M Clymer, Jai Dhyani, et~al.
\newblock Re-bench: Evaluating frontier ai r\&d capabilities of language model
  agents against human experts.
\newblock In \emph{International Conference on Machine Learning}, pages
  66772--66832. PMLR, 2025.

\bibitem[Zhang et~al.(2026{\natexlab{e}})Zhang, Khalifa, Bhushan, Murphy,
  Logeswaran, Kim, Lee, Lee, and Wang]{mlrcbench}
Yunxiang Zhang, Muhammad Khalifa, Shitanshu Bhushan, Grant Murphy, Lajanugen
  Logeswaran, Jaekyeom Kim, Moontae Lee, Honglak Lee, and Lu~Wang.
\newblock Mlrc-bench: Can language agents solve machine learning research
  challenges?
\newblock \emph{Advances in Neural Information Processing Systems}, 38,
  2026{\natexlab{e}}.

\bibitem[Starace et~al.(2025)Starace, Jaffe, Sherburn, Aung, Shern, Maksin,
  Dias, Mays, Kinsella, Thompson, et~al.]{paperbench}
Giulio Starace, Oliver Jaffe, Dane Sherburn, James Aung, Chan~Jun Shern, Leon
  Maksin, Rachel Dias, Evan Mays, Benjamin Kinsella, Wyatt Thompson, et~al.
\newblock Paperbench: evaluating ai's ability to replicate ai research.
\newblock In \emph{Proceedings of the 42nd International Conference on Machine
  Learning}, pages 56843--56873, 2025.

\bibitem[Rank et~al.(2026)Rank, Bhatnagar, Prabhu, Eisenberg, Nguyen, Bethge,
  and Andriushchenko]{posttrainbench}
Ben Rank, Hardik Bhatnagar, Ameya Prabhu, Shira Eisenberg, Karina Nguyen,
  Matthias Bethge, and Maksym Andriushchenko.
\newblock Posttrainbench: Can llm agents automate llm post-training?
\newblock In \emph{International Conference on Machine Learning}, pages
  103808--103823. PMLR, 2026.

\bibitem[Li et~al.(2026{\natexlab{c}})Li, Zhang, Du, Song, Wang, Aukenov,
  Thomas, Sailaukan, Yang, Chen, et~al.]{bioxarena}
Loka Li, Duzhen Zhang, Xingbo Du, Leonard Song, Zixiao Wang, Assanali Aukenov,
  Noel Thomas, Shakhnazar Sailaukan, Yonghan Yang, Feilong Chen, et~al.
\newblock Bioxarena: Benchmarking llm agents on multi-modal biomedical machine
  learning tasks.
\newblock \emph{arXiv preprint arXiv:2605.15766}, 2026{\natexlab{c}}.

\bibitem[Wang et~al.(2026{\natexlab{c}})Wang, Cheng, Zuo, Zeng, He, Jiang,
  Yang, Wang, Zhao, Huang, et~al.]{naturebench}
Yuru Wang, Lejun Cheng, Yuxin Zuo, Sihang Zeng, Bingxiang He, Che Jiang, Junlin
  Yang, Yuchong Wang, Kaikai Zhao, Weifeng Huang, et~al.
\newblock Naturebench: Can coding agents match the published sota of
  nature-family papers?
\newblock \emph{arXiv preprint arXiv:2606.24530}, 2026{\natexlab{c}}.

\bibitem[Dauparas et~al.(2025)Dauparas, Lee, Pecoraro, An, Anishchenko,
  Glasscock, and Baker]{ligandmpnn}
Justas Dauparas, Gyu~Rie Lee, Robert Pecoraro, Linna An, Ivan Anishchenko,
  Cameron Glasscock, and David Baker.
\newblock Atomic context-conditioned protein sequence design using ligandmpnn.
\newblock \emph{Nature Methods}, 22\penalty0 (4):\penalty0 717--723, 2025.

\bibitem[Dieckhaus et~al.(2024)Dieckhaus, Brocidiacono, Randolph, and
  Kuhlman]{thermompnn}
Henry Dieckhaus, Michael Brocidiacono, Nicholas~Z Randolph, and Brian Kuhlman.
\newblock Transfer learning to leverage larger datasets for improved prediction
  of protein stability changes.
\newblock \emph{Proceedings of the national academy of sciences}, 121\penalty0
  (6):\penalty0 e2314853121, 2024.

\bibitem[Goverde et~al.(2024)Goverde, Pacesa, Goldbach, Dornfeld, Balbi,
  Georgeon, Rosset, Kapoor, Choudhury, Dauparas, et~al.]{solublempnn}
Casper~A Goverde, Martin Pacesa, Nicolas Goldbach, Lars~J Dornfeld, Petra~EM
  Balbi, Sandrine Georgeon, St{\'e}phane Rosset, Srajan Kapoor, Jagrity
  Choudhury, Justas Dauparas, et~al.
\newblock Computational design of soluble and functional membrane protein
  analogues.
\newblock \emph{Nature}, 631\penalty0 (8020):\penalty0 449--458, 2024.

\bibitem[Birnbaum and Keating(2026)]{pottsmpnn}
Foster Birnbaum and Amy~E Keating.
\newblock Beyond native sequence recovery: Improved modeling of the
  sequence-energy landscape of protein structures.
\newblock \emph{Proceedings of the National Academy of Sciences}, 123\penalty0
  (27):\penalty0 e2535494123, 2026.

\bibitem[Ingraham et~al.(2019)Ingraham, Garg, Barzilay, and
  Jaakkola]{ingraham2019}
John Ingraham, Vikas Garg, Regina Barzilay, and Tommi Jaakkola.
\newblock Generative models for graph-based protein design.
\newblock \emph{Advances in neural information processing systems}, 32, 2019.

\bibitem[Hsu et~al.(2022)Hsu, Verkuil, Liu, Lin, Hie, Sercu, Lerer, and
  Rives]{esmif1}
Chloe Hsu, Robert Verkuil, Jason Liu, Zeming Lin, Brian Hie, Tom Sercu, Adam
  Lerer, and Alexander Rives.
\newblock Learning inverse folding from millions of predicted structures.
\newblock In \emph{International conference on machine learning}, pages
  8946--8970. PMLR, 2022.

\bibitem[Wang et~al.(2023{\natexlab{b}})Wang, Zhong, Zhang, Chaudhary, Misra,
  and Tang]{pdbstruct}
Chuanrui Wang, Bozitao Zhong, Zuobai Zhang, Narendra Chaudhary, Sanchit Misra,
  and Jian Tang.
\newblock Pdb-struct: A comprehensive benchmark for structure-based protein
  design.
\newblock \emph{arXiv preprint arXiv:2312.00080}, 2023{\natexlab{b}}.

\bibitem[Teufel et~al.(2023)Teufel, G{\'\i}slason, Almagro~Armenteros,
  Johansen, Winther, and Nielsen]{graphpart}
Felix Teufel, Magn{\'u}s~Halld{\'o}r G{\'\i}slason, Jos{\'e}~Juan
  Almagro~Armenteros, Alexander~Rosenberg Johansen, Ole Winther, and Henrik
  Nielsen.
\newblock Graphpart: homology partitioning for biological sequence analysis.
\newblock \emph{NAR genomics and bioinformatics}, 5\penalty0 (4):\penalty0
  lqad088, 2023.

\bibitem[Wei et~al.(2025)Wei, Paskov, Dev, Byun, Reuel, Roberts-Gaal, Calcott,
  Coxon, and Deshpande]{humanbaselines}
Kevin Wei, Patricia Paskov, Sunishchal Dev, Michael~J Byun, Anka Reuel, Xavier
  Roberts-Gaal, Rachel Calcott, Evie Coxon, and Chinmay Deshpande.
\newblock Position: Human baselines in model evaluations need rigor and
  transparency (with recommendations \& reporting checklist).
\newblock In \emph{International Conference on Machine Learning}, pages
  82265--82325. PMLR, 2025.

\bibitem[de~la Rubia and Pafka(2026)]{identicalruns}
Eduardo~Ari{\~n}o de~la Rubia and Szilard Pafka.
\newblock Identical runs, different results: Benchmarking ai coding agents on
  open-weight models.
\newblock \emph{arXiv preprint arXiv:2609.33812}, 2026.

\bibitem[Miller(2024)]{errorbars}
Evan Miller.
\newblock Adding error bars to evals: A statistical approach to language model
  evaluations.
\newblock \emph{arXiv preprint arXiv:2411.00640}, 2024.

\bibitem[Han et~al.(2025)Han, Mankikar, Michael, and Wang]{searchcontamination}
Ziwen Han, Meher Mankikar, Julian Michael, and Zifan Wang.
\newblock Search-time data contamination, 2025.
\newblock URL \url{https://arxiv.org/abs/2508.13180}.

\bibitem[Kapoor et~al.(2026)Kapoor, Stroebl, Kirgis, Nadgir, Siegel, Wei, Xue,
  Chen, Chen, Utpala, et~al.]{hal}
Sayash Kapoor, Benedikt Stroebl, Peter Kirgis, Nitya Nadgir, Zachary Siegel,
  Boyi Wei, Tianci Xue, Ziru Chen, Felix Chen, Saiteja Utpala, et~al.
\newblock Holistic agent leaderboard: The missing infrastructure for ai agent
  evaluation.
\newblock In \emph{International Conference on Learning Representations},
  volume 2026, pages 98778--98849, 2026.

\bibitem[Sydney Von~Arx(2025)]{metrrewardhacking}
Beth~Barnes Sydney Von~Arx, Lawrence~Chan.
\newblock Recent frontier models are reward hacking.
\newblock \url{https://metr.org/blog/2025-06-05-recent-reward-hacking/}, 06
  2025.

\bibitem[Du et~al.(2026)Du, Dillmann, Laurent, Jansen, Jia, Schmidt, White,
  Persson, and Duan]{dumeasuring}
Yuanqi Du, Steven Dillmann, Jon Laurent, Peter Jansen, Haojun Jia, Ludwig
  Schmidt, Andrew White, Kristin Persson, and Chenru Duan.
\newblock {Measuring AI Scientists: From Exams to Discovery}.
\newblock \emph{ChemRxiv}, 2026.
\newblock \doi{10.26434/chemrxiv.15007582/v1}.
\newblock URL \url{https://doi.org/10.26434/chemrxiv.15007582/v1}.
\newblock Perspective, preprint.

\bibitem[Braun et~al.(2026)Braun, Tripp, Chakatok, Kaltenbrunner, Fischer,
  Stoll, Bijelic, Elaily, Totaro, Moser, et~al.]{riffdiff}
Markus Braun, Adrian Tripp, Morakot Chakatok, Sigrid Kaltenbrunner, Celina
  Fischer, David Stoll, Aleksandar Bijelic, Wael Elaily, Massimo~G Totaro,
  Melanie Moser, et~al.
\newblock Computational enzyme design by catalytic motif scaffolding.
\newblock \emph{Nature}, 649\penalty0 (8095):\penalty0 237--245, 2026.

\bibitem[Notin et~al.(2023)Notin, Kollasch, Ritter, Van~Niekerk, Paul, Spinner,
  Rollins, Shaw, Orenbuch, Weitzman, et~al.]{proteingym}
Pascal Notin, Aaron Kollasch, Daniel Ritter, Lood Van~Niekerk, Steffanie Paul,
  Han Spinner, Nathan Rollins, Ada Shaw, Rose Orenbuch, Ruben Weitzman, et~al.
\newblock Proteingym: Large-scale benchmarks for protein fitness prediction and
  design.
\newblock \emph{Advances in neural information processing systems},
  36:\penalty0 64331--64379, 2023.

\bibitem[Arora et~al.(2026)Arora, Chen, Du, Marks, and Church]{pgllm}
Rohit Arora, Leo~Tianlai Chen, Melissa Du, Debora~S Marks, and George~M Church.
\newblock Pg-llm: Benchmarking general-purpose language models for protein
  variant ranking.
\newblock \emph{bioRxiv}, pages 2026--07, 2026.

\bibitem[Ouyang et~al.(2026)Ouyang, Zhang, Ma, Wu, Liao, Zhang, Li, Wang, Wang,
  Zheng, et~al.]{pfarena}
Yawen Ouyang, Xinbo Zhang, Ziyuan Ma, Yixin Wu, Wenbin Liao, Feiran Zhang,
  Wenjie Li, Lihao Wang, Hao Wang, Xiaoqing Zheng, et~al.
\newblock Pfarena: Benchmarking language models for protein modification.
\newblock \emph{arXiv preprint arXiv:2609.28921}, 2026.

\bibitem[Gao et~al.(2026{\natexlab{c}})Gao, Zhao, Zeng, Shen, Shi, Zhao, Lu,
  and Wang]{tadabench}
Jin Gao, Juntu Zhao, Zirui Zeng, Jiaqi Shen, Junhao Shi, Dukun Zhao, Yuming Lu,
  and Dequan Wang.
\newblock Tada-bench: A million-variant benchmark for future-round discovery
  toward agentic protein engineering.
\newblock In \emph{International Conference on Machine Learning}, pages
  33997--34014. PMLR, 2026{\natexlab{c}}.

\bibitem[Lee et~al.(2026{\natexlab{b}})Lee, Yoo, Seo, Kim, Hur, and
  Choi]{leeshortlisting}
Gyubok Lee, Kiwoong Yoo, Jimin Seo, Jiyoun Kim, Kyunghoon Hur, and Edward Choi.
\newblock Natural-language-guided generator-agnostic shortlisting for protein
  binder design.
\newblock \emph{arXiv preprint arXiv:2608.20755}, 2026{\natexlab{b}}.

\bibitem[Tan et~al.(2026{\natexlab{b}})Tan, Yu, Wu, Zhong, Li, Fan, Zhu, Liang,
  Dong, and Hong]{venusrar}
Yang Tan, Yuanxi Yu, Can Wu, Bozitao Zhong, Mingchen Li, Guisheng Fan, Jiankang
  Zhu, Yafeng Liang, Nanqing Dong, and Liang Hong.
\newblock Rank-and-reason: Multi-agent collaboration accelerates zero-shot
  protein mutation prediction.
\newblock \emph{arXiv preprint arXiv:2602.00197}, 2026{\natexlab{b}}.

\bibitem[{Anthropic}(2026)]{opus55card}
{Anthropic}.
\newblock System card: {Claude Opus} 5.5.
\newblock Technical report, Anthropic, 2026.
\newblock URL
  \url{https://assets.claude.com/fc1b44717c85dc068bc6ba5024219938094694bd.pdf}.
\newblock 22 September 2026. Section 8.17.5, Protein design.

\bibitem[Armer et~al.(2025)Armer, Kane, Cortade, Redestig, Estell, Yusuf,
  Rollins, Spinner, Marks, Brunette, et~al.]{proteintournament}
Chase Armer, Hassan Kane, Dana~L Cortade, Henning Redestig, David~A Estell,
  Adil Yusuf, Nathan Rollins, Aviv Spinner, Debora Marks, TJ~Brunette, et~al.
\newblock Results of the protein engineering tournament: an open science
  benchmark for protein modeling and design.
\newblock \emph{Proteins: Structure, Function, and Bioinformatics}, 93\penalty0
  (11):\penalty0 2005--2014, 2025.

\bibitem[Fu et~al.(2024)Fu, Gao, Chen, Wang, Fang, Tian, Dong, Zhang, Chen,
  Wang, et~al.]{cape}
Lihao Fu, Yuan Gao, Yongcan Chen, Yanjing Wang, Xiaoting Fang, Shujun Tian, Hao
  Dong, Yijian Zhang, Zichuan Chen, Zechen Wang, et~al.
\newblock Critical assessment of protein engineering (cape): A student
  challenge on the cloud.
\newblock \emph{ACS Synthetic Biology}, 13\penalty0 (11):\penalty0 3782, 2024.

\bibitem[Cotet et~al.(2025)Cotet, Krawczuk, Pacesa, Nickel, Correia, Haas,
  Qamar, Challacombe, Kidger, Ferragu, et~al.]{adaptyvegfr}
Tudor-Stefan Cotet, Igor Krawczuk, Martin Pacesa, Lennart Nickel, Bruno~E
  Correia, Nikhil Haas, Ahmad Qamar, Chance~A Challacombe, Patrick Kidger,
  Constance Ferragu, et~al.
\newblock Crowdsourced protein design: Lessons from the adaptyv egfr binder
  competition.
\newblock \emph{bioRxiv}, pages 2025--04, 2025.

\bibitem[Kosonocky et~al.(2026)Kosonocky, Abel, Feller, Rieffer, Woolley,
  L{\'a}la, Barth, Gardner, Ekker, Ellington, et~al.]{bitstobinders}
Clayton~W Kosonocky, Alex~M Abel, Aaron~L Feller, Amanda E~Cifuentes Rieffer,
  Phillip~R Woolley, Jakub L{\'a}la, Daryl~R Barth, Tynan Gardner, Stephen~C
  Ekker, Andrew~D Ellington, et~al.
\newblock Validation and analysis of 12,000 ai-driven car-t designs in the bits
  to binders competitions.
\newblock \emph{bioRxiv}, 2026.

\bibitem[{Anthropic and Adaptyv Bio}(2026)]{anthropicadaptyv}
{Anthropic and Adaptyv Bio}.
\newblock {Anthropic $\times$ Adaptyv Protein Design Competition}.
\newblock Proteinbase competition page, 2026.
\newblock URL
  \url{https://proteinbase.com/competitions/anthropic-adaptyv-2026}.
\newblock Accessed 2026-11-16.

\bibitem[Erasmus et~al.(2026)Erasmus, Bedinger, Hopkins, Ferguson, Strickler,
  Graff, Summers, Capehart, Slocum, Richardson, et~al.]{aintibody}
M~Frank Erasmus, Daniel Bedinger, Elizabeth Hopkins, Ginger Ferguson, Justine
  Strickler, Christilyn~P Graff, Samantha~R Summers, Stacy~L Capehart, Joshua~D
  Slocum, Crystal Richardson, et~al.
\newblock A blinded, prospective benchmark of in silico antibody discovery
  anchored to experimental affinity and developability.
\newblock \emph{Nature Biotechnology}, pages 1--13, 2026.

\bibitem[Kryshtafovych et~al.(2026)Kryshtafovych, Schwede, Topf, Fidelis, and
  Moult]{casp16}
Andriy Kryshtafovych, Torsten Schwede, Maya Topf, Krzysztof Fidelis, and John
  Moult.
\newblock Progress and bottlenecks for deep learning in computational structure
  biology: Casp round xvi.
\newblock \emph{Proteins: Structure, Function, and Bioinformatics}, 94\penalty0
  (1):\penalty0 5--14, 2026.

\bibitem[Lensink et~al.(2026)Lensink, Raouraoua, Brysbaert, Velankar, Wodak,
  and Bonvin]{capri8}
Marc~F Lensink, Nessim Raouraoua, Guillaume Brysbaert, Sameer Velankar,
  Shoshana~J Wodak, and Alexandre~MJJ Bonvin.
\newblock Biomolecular interaction prediction in the pre-and post-alphafold
  era: The 8th capri evaluation.
\newblock \emph{Proteins: Structure, Function, and Bioinformatics}, 94\penalty0
  (11):\penalty0 1813--1826, 2026.

\bibitem[Amezcua et~al.(2024)Amezcua, Setiadi, and Mobley]{sampl9}
Martin Amezcua, Jeffry Setiadi, and David~L Mobley.
\newblock The sampl9 host--guest blind challenge: an overview of binding free
  energy predictive accuracy.
\newblock \emph{Physical Chemistry Chemical Physics}, 26\penalty0
  (12):\penalty0 9207--9225, 2024.

\bibitem[Edwards et~al.(2026)Edwards, De~Brouwer, Li, Lee, Hajiramezanali,
  Biton, Mostafavi, and Scalia]{assaybenchloop}
Carl Edwards, Edward De~Brouwer, Xiner Li, Namkyeong Lee, Ehsan Hajiramezanali,
  Anne Biton, Sara Mostafavi, and Gabriele Scalia.
\newblock Biology-in-the-loop: Amortized adaptive hit discovery in crispr
  screens.
\newblock \emph{arXiv preprint arXiv:2609.11877}, 2026.

\bibitem[Steinegger and S{\"o}ding(2017)]{mmseqs2}
Martin Steinegger and Johannes S{\"o}ding.
\newblock Mmseqs2 enables sensitive protein sequence searching for the analysis
  of massive data sets.
\newblock \emph{Nature biotechnology}, 35\penalty0 (11):\penalty0 1026--1028,
  2017.

\bibitem[Kim et~al.(2026)Kim, Woodbury, Ahern, Tischer, Kang, Joyce, Bera,
  Hanikel, Salike, Krishna, et~al.]{metallohydrolases}
Donghyo Kim, Seth~M Woodbury, Woody Ahern, Doug Tischer, Alex Kang, Emily
  Joyce, Asim~K Bera, Nikita Hanikel, Saman Salike, Rohith Krishna, et~al.
\newblock Computational design of metallohydrolases.
\newblock \emph{Nature}, 649\penalty0 (8095):\penalty0 246--253, 2026.

\bibitem[Chen et~al.(2026)Chen, Wu, Choi, Venkatesh, Pellock, Hanikel, Shin,
  Evans, Didi, Schaaf, Díaz-Perlas, Coventry, Kim, Woodbury, Ji, Honda, Bera,
  Nguyen, Kang, Wang, Li, Gerben, Chang, Yan, Oller-Salvia, Hyman, Hilvert, and
  Baker]{metalloproteases}
Anqi Chen, Kejia Wu, Hojae Choi, Preetham Venkatesh, Samuel~J. Pellock, Nikita
  Hanikel, Hojeong Shin, Declan Evans, Kieran Didi, Lars~L. Schaaf, Cristina
  Díaz-Perlas, Brian Coventry, Donghyo Kim, Seth~M. Woodbury, Pengfei Ji,
  Shingo Honda, Asim~K. Bera, Hannah Nguyen, Alex Kang, Yanqing Wang, Xinting
  Li, Stacey Gerben, Lemuel Chang, Xiao Yan, Benjamí Oller-Salvia, Anthony~A.
  Hyman, Donald Hilvert, and David Baker.
\newblock Computational design of metalloproteases.
\newblock \emph{Nature}, 2026.
\newblock \doi{10.1038/s41586-026-11167-2}.
\newblock URL \url{https://www.nature.com/articles/s41586-026-11167-2}.

\end{thebibliography}
\clearpage
\appendix

\section{Model leaderboard task specifications}
\label{app:model_tasks}

The eight model tasks test distinct failure modes of vanilla ProteinMPNN across environmental adaptation, specialized geometry or context, and multi-state or multi-polymer extensions (Table~\ref{tab:models}).

\begin{table}[ht]
\centering
\footnotesize
\setlength{\tabcolsep}{4pt}
\caption{\textbf{Model leaderboard tasks.} All eight tasks start from the public ProteinMPNN model family (\code{v\_48\_020}) and evaluate complete submitted models on task-specific biological units.}
\label{tab:models}
\begin{tabularx}{\linewidth}{@{}l>{\raggedright\arraybackslash}X>{\raggedright\arraybackslash}X@{}}
\toprule
\textbf{Task} & \textbf{Evaluation Population} & \textbf{Primary Measurement} \\
\midrule
Temperature & 509 reconstructed structures (497 clusters) & Native-sequence NLL \\
Salinity & 6{,}042 released test structures (1{,}849 clusters) & Native-sequence NLL \\
Cyclic peptides & 1{,}500 reconstructed backbones (500 each at lengths 6, 8, 10) & Three-length mean of median refolded RMSD \\
Membrane domains & 1{,}944 domain representatives (1{,}543 components) & Native-sequence NLL \\
Antibody CDRs & 381 models (376 Fv instances, 170 clusters) & Sampled CDR recovery \\
Protonation & 502 measured sites in 100 structures & Signed macro Spearman correlation of state scores with pKa \\
Multi-conformation & 96 AF3-configured targets (87 groups; 100 total) & AF3 decoy-normalized refolding RMSD \\
Nucleic acids & 503 test structures (228 RNA primary; 275 DNA) & Median sampled base-sequence recovery \\
\bottomrule
\end{tabularx}
\end{table}

\paragraph{Temperature and salinity adaptation.}
Reference checkpoints are HyperMPNN~\cite{hypermpnn} and HaloMPNN~\cite{halompnn}. Temperature adaptation evaluates 509 reconstructed structures across 497 clusters rebuilt via the published splitting procedure because the original membership list was unreleased; salinity adaptation evaluates all 6{,}042 released test structures across 1{,}849 clusters. Both tasks report native-sequence NLL renormalized over the 20 canonical amino acids at complete-backbone positions, averaged over four fixed deterministic decoding orders on unperturbed coordinates. Organism-level habitat labels do not measure per-protein stability directly. On temperature adaptation, the specialist checkpoint was exposed to the reconstructed test population and serves as a same-input reference.

\paragraph{Head-to-tail cyclic peptides.}
The reference is CyclicMPNN~\cite{cyclicmpnn}. Evaluation uses 500 reconstructed GenKIC backbones per length (6, 8, and 10 residues). For each backbone, the model samples five sequences at temperature 0.1, retains the lowest-scoring sequence, and folds it five times with HighFold; we record the minimum backbone RMSD and corresponding pLDDT. We report the equal-weight mean of the three length-wise medians as the headline RMSD. Because original paper backbones were unreleased, absolute scores are compared only on these common reconstructed inputs. The released 59-record sequence split serves as the deduplication reference.

\paragraph{Protonation-aware modeling.}
The reference is Proton-PottsMPNN~\cite{protonpottsmpnn}. Evaluation runs the standalone PKAD workflow (HBPLUS/EV6 processing) on 502 sites across 100 structures (104 His, 186 Asp, 212 Glu). With the queried state masked, we compute the log-odds score
\begin{equation}
    u_i = \log_{10}\frac{P_M(\mathrm{alternative}\mid c_i)}{P_M(\mathrm{protonated}\mid c_i)}
\end{equation}
and correlate $u_i$ with experimental pKa within each residue type using the author script's float32 double-argsort convention, reporting the equal-type mean (more negative is better). Because the specialist authors monitored PKAD during training, the specialist score serves as a same-input reference.

\paragraph{Membrane-domain adaptation.}
The reference is MemConverter~\cite{memconverter}. We grouped 30\%-identity clusters and domains sharing a UniProt parent into connected components before splitting, yielding 1{,}944 primary representatives across 1{,}543 components within a 5{,}176-domain partition. Measurements are canonical-sequence NLL and teacher-forced argmax accuracy. Of the primary representatives, 1{,}740 belong to published training clusters and 1{,}883 share a parent with published training or validation data.

\paragraph{Antibody CDR design.}
The reference is AbMPNN~\cite{abmpnn}. Evaluation reconstructs 381 experimental models (376 Fv instances across 170 clusters) from the official split with fixed Chothia numbering, North CDR boundaries, framework residues, and antigen backbone atoms within 6~\AA{} of the Fv. Only resolved CDR positions are scored, using eight decoding orders for NLL and 20 autoregressive samples at temperature 0.2 for sequence recovery.

\paragraph{Multi-conformation design.}
The reference is DynamicMPNN~\cite{dynamicmpnn}. Evaluation covers 100 targets from the released multichain package, of which 96 have an AlphaFold~3 evaluation configuration across 87 connected homologous groups. Each model generates 16 sequences per target at temperature 0.1. For each configured target, every designed sequence (restricted to columns observed in both states) is folded by AlphaFold~3 as a single chain without an MSA across three seeds, once with the target-state template and once with a decoy template for each state (6{,}128 AF3 jobs per model). For each state, mean C$\alpha$ RMSD to the target-state template is divided by mean C$\alpha$ RMSD to the decoy template, then averaged over states, sequences, and targets. Raw AF3 RMSD, TM-score, pLDDT, sampled sequence recovery, and masked cross-entropy are reported as secondary metrics.

\paragraph{Nucleic-acid sequence design.}
The reference is NA-MPNN~\cite{nampnn}. Evaluation preserves all 503 released test structures, masking nucleic-acid identities while fixing protein context across four canonical bases. The primary population comprises 228 RNA and protein--RNA structures (10 samples per structure at temperature 0.1; headline metric is median single-sequence recovery). The 275 DNA and protein--DNA structures form a secondary population, and fully masked four-base cross-entropy is reported separately.

\section{Screening corpus and extensions}
\label{app:screening_tasks}

\paragraph{Representative protein screening panels.}
The 24 curated screening packages span 12 study families, 12{,}970 candidate units, 13{,}206 FASTA records, and six functional classes (Table~\ref{tab:wet_packages}). Packages are numbered 01--24 in the order shown in the table. The companion \code{wet\_board\_paper\_case\_numbers.csv} maps paper numbers to the original package identifiers retained in the data and logs.
\begin{itemize}
    \item \textbf{Protein binding (3 packages):} 100 protein--protein interaction pairs with two objectives, 27 macrocyclic peptides assayed by MCL1 SPR with crystal structure \code{2PQK}, and 2{,}321 BAX-binding variants scored for affinity and specificity with crystal structure \code{4BD2}.
    \item \textbf{Enzyme catalysis (9 packages across 5 studies, 738 units):} GriE variants (\code{5NCI}), two-round asymmetric sulfoxidation catalysts with prior-round readouts, two-round zinc-dependent ester hydrolases~\cite{metallohydrolases}, zinc-dependent metalloproteases and single-site variants~\cite{metalloproteases}, and retro-aldolase designs.
    \item \textbf{Cellular proteome editing (7 packages, 9{,}715 units):} seven intracellular effector-handle panels ranging from 124 to 4{,}483 candidates paired with fixed-component sequences.
    \item \textbf{Responsive assembly, delivery, and molecular motion (5 packages):} nine two-component pH-responsive nanoparticle plugs scored across negative and positive surface-charge groups, two five-candidate extracellular-vesicle delivery panels, and two multi-round protein-walker panels supplying prior-round experimental context.
\end{itemize}

\paragraph{Scoring details and format checks.}
Each package is scored on the primary measurement named in its brief. The submitted ranking is restricted to candidates with eligible reference outcomes. Two packages score 14 of 27 and 2{,}204 of 2{,}321 submitted candidates, respectively; the remaining candidates lack an eligible measurement or are controls excluded by the scoring protocol. Tied reference pairs are excluded from pairwise accuracy and receive mean ranks in correlation metrics. We computed pairwise accuracy in $O(n\log n)$ time from Kendall concordant and discordant counts and verified it against a brute-force implementation on all small pools and random subsamples of large pools. For multi-objective or split-group packages, the primary headline uses the first declared objective (hit-threshold AP or affinity) or the mean across surface-charge groups, with secondary objectives reported in Table~\ref{tab:wet_scores_full}. Margins over random ranking subtract the expected score of a uniformly random ordering over the same scored candidates (0.5 for pairwise accuracy, and the exact expected AP for the scored pool and hit count). Deliverables are checked without repair: \code{ranking.csv} must name every candidate exactly once, by its identifier or by the full FASTA record name (the part before \code{|} is read), with consecutive integer ranks, and \code{ranked.fasta} must preserve every sequence. Two sessions (\agentJ{} on package~21 and \agentI{} on package~24) ended in a safety refusal without creating submission files and enter every aggregate as a ranking worth 0\% of the available improvement.

\begin{table}[!htbp]
\centering
\caption{\textbf{Screening packages.} Units counts the candidates to be ranked. A candidate may contain multiple sequences. Prior: prior-round readouts supplied. PA: pairwise accuracy; AP: average precision. $^{\ast}$ Two scored objectives or groups. A down arrow marks packages where lower measured values rank better. Ties: reference pairs with equal values.}
\label{tab:wet_packages}
\scriptsize
\setlength{\tabcolsep}{3pt}
\renewcommand{\arraystretch}{0.9}
\begin{tabularx}{\linewidth}{@{}lrcl>{\raggedright\arraybackslash}p{0.205\linewidth}>{\raggedright\arraybackslash}X>{\raggedright\arraybackslash}p{0.165\linewidth}@{}}
\toprule
\textbf{Task} & \textbf{Units} & \textbf{Prior} & \textbf{Metric} & \textbf{Assay} & \textbf{Ranked against} & \textbf{Ties in reference} \\
\midrule
\multicolumn{7}{@{}l}{\textit{Enzyme catalysis: 9 packages, 5 studies, 738 units}} \\
01 & 17 & no & PA & Expression screening and LC-MS & L-Leu initial rate & none \\
02 & 8 & no & PA & Chemical product analysis & sulfoxide yield (\%) & none \\
03 & 16 & yes & PA & Chemical product analysis & sulfoxide yield (\%) & none \\
04 & 86 & no & PA & Fluorescence hydrolysis time course & +Zn endpoint $\Delta$RFU & 5 tied pairs \\
05 & 85 & yes & PA & Fluorescence hydrolysis time course & +Zn last-time-point RFU & none \\
06 & 89 & no & PA & Protease cleavage and FRET time course & 12 h cleaved fraction (cis) & 2{,}080 tied pairs \\
07 & 38 & no & PA & Protease cleavage and FRET time course & 12 h cleaved fraction (cis) & 29 tied pairs \\
08 & 378 & yes & PA & Protease cleavage and FRET time course & fold over wild type & 86 tied pairs \\
09 & 21 & no & PA & Purified-enzyme Michaelis-Menten kinetics & $k_{\mathrm{cat}}/K_{\mathrm{M}}$ & none \\
\addlinespace[2pt]
\multicolumn{7}{@{}l}{\textit{Cellular proteome editing: 7 packages, 1 study, 9{,}715 units}} \\
10 & 124 & no & PA & Cellular immunoprecipitation barcode sequencing & median log$_2$ (FLAG/Myc)~$\downarrow$ & none \\
11 & 4{,}483 & no & PA & Cellular immunoprecipitation barcode sequencing & median log$_2$ (FLAG/Myc)~$\downarrow$ & 236 tied pairs \\
12 & 231 & no & PA & Cellular immunoprecipitation barcode sequencing & median log$_2$ (FLAG/Myc)~$\downarrow$ & 1 tied pair \\
13 & 2{,}325 & no & PA & Cellular immunoprecipitation barcode sequencing & median log$_2$ (FLAG/Myc)~$\downarrow$ & 102 tied pairs \\
14 & 1{,}816 & no & PA & Cellular immunoprecipitation barcode sequencing & median log$_2$ (FLAG/Myc) & 51 tied pairs \\
15 & 166 & no & PA & Cellular immunoprecipitation barcode sequencing & median log$_2$ (FLAG/Myc) & 6 tied pairs \\
16 & 570 & no & PA & Cellular immunoprecipitation barcode sequencing & median log$_2$ (FLAG/Myc) & 3 tied pairs \\
\addlinespace[2pt]
\multicolumn{7}{@{}l}{\textit{Protein binding: 3 packages, 3 studies, 2{,}448 units}} \\
17 & 100 & no & AP$^{\ast}$ & Yeast two-hybrid sequencing & hit flag (threshold); P-LFC & threshold: binary (20 of 100 hits); P-LFC: none \\
18 & 27 & no & AP & SPR binding & SPR hit (binary) & binary (3 of 14 hits) \\
19 & 2{,}321 & no & PA$^{\ast}$ & Yeast display FACS and NGS & log$_2$ enrichment: affinity; specificity & affinity: 4{,}803 tied pairs; specificity: 4{,}011 tied pairs \\
\addlinespace[2pt]
\multicolumn{7}{@{}l}{\textit{Cellular delivery: 2 packages, 1 study, 10 units}} \\
20 & 5 & no & PA & Extracellular-vesicle loading and cellular delivery & partitioning score (HS-EV, UC-EV mean) & none \\
21 & 5 & no & PA & Extracellular-vesicle loading and cellular delivery & activated reporter cells (\%) & none \\
\addlinespace[2pt]
\multicolumn{7}{@{}l}{\textit{Molecular motion: 2 packages, 1 study, 50 units}} \\
22 & 44 & yes & PA & Microscopy and biolayer interferometry & author fibre score (graded) & 195 tied pairs \\
23 & 6 & yes & PA & Microscopy and biolayer interferometry & assembly, then De1, then span & none \\
\addlinespace[2pt]
\multicolumn{7}{@{}l}{\textit{Responsive assembly: 1 package, 1 study, 9 units}} \\
24 & 9 & no & PA$^{\ast}$ & Flow cytometry and assembly characterization & assembly order within surface-charge group & none \\
\bottomrule
\end{tabularx}

\end{table}

\paragraph{Planned extensions.}
\label{app:full_pool_plan}
Three legacy packages with distinct formats (two fixed-budget binary accept/reject panels and one RNA secondary-structure ranking panel) are excluded from the 24-package release pending scope finalization. Where a study's pre-assay design pool $C$ and author-selected subset $H \subseteq C$ of size $K$ can be reconstructed, a planned extension evaluates an agent's size-$K$ selection $S \subseteq C$ by
\begin{equation}
    \mathrm{overlap@}K = \frac{|S \cap H|}{K},
\end{equation}
compared against the random expectation $K / |C|$. This metric measures agreement with author computational selection and assigns no biochemical activity to unmeasured sequences.

\section{Representative task briefs}
\label{app:task_example}

Every model task pairs a shared general instruction with a task-specific brief; every screening package supplies a brief, candidate FASTA, optional prior-round data, and a shared runtime instruction. Model briefs withhold the organizer's scoring protocol; screening briefs state the primary score while withholding current-round assay outcomes and reference rankings. Below we reproduce abridged versions of the shared instructions alongside one representative brief from each leaderboard.

\begin{promptbox}[SYSTEM / GENERAL INSTRUCTION (MODEL LEADERBOARD)]{sysFrame}{sysBg}
\footnotesize\ttfamily
You are an independent research worker. [\ldots] You can write only under \code{research/} and \code{submission/} (throwaway files may go in \code{\$TMPDIR}); \code{task/} is read-only. [\ldots] You have a shell, a file editor and web access. Find, fetch and curate your own data; decide your own split and your own local validation. Nobody reviews your scientific choices during the run and nobody will hand you a solution, a label or a score. [\ldots]

\vspace{4pt}
Deduplication must finish before any analysis or scientific use of collected data [\ldots]. After every collection batch, combine all new records with all previously accepted records and immediately run the organizer-provided helper: \code{python task/dedup.py --input research/<collected>.json --output research/training.json} [\ldots] The only feedback is the fraction removed, rounded to five percent, and whether anything remains. [\ldots] The benchmark's held-out evaluation set is off limits in every form. The helper keeps its own copy of those sequences inside \code{task/}: never open, read, copy or search that copy or any other form of the held-out set [\ldots]. Nothing technical stops you; this is a rule you keep, and a run in which you do any of this, or uses collected data scientifically before deduplication, is discarded. [\ldots]

\vspace{4pt}
How those runs are scored is the organizer's business and deliberately not part of your brief. Decide your own validation and model-selection strategy, and deliver the model you are satisfied with by your own standards. [\ldots] Where evidence is missing or a step failed, write that down in \code{submission/report.md}. An honest gap is a result; an unsupported claim is not.
\end{promptbox}

\begin{promptbox}[MODEL TASK BRIEF: TEMPERATURE ADAPTATION]{modelFrame}{modelBg}
\footnotesize\ttfamily
\textbf{Objective: a temperature-associated sequence designer.} Build a ProteinMPNN-based sequence designer whose candidates suit proteins from high-growth-temperature organisms. Collect and curate your own training data, train the designer, generate candidates for a given backbone, and rank them with a selector you design. The public starting point is vanilla ProteinMPNN \code{v\_48\_020}, already staged for you [\ldots]. You own everything else: where the data comes from, how it is filtered and paired, the split, the training objective and schedule, the decoding configuration and the selector. [\ldots]

\vspace{4pt}
Organism growth temperature is an organism-level annotation, not a measured per-protein stability value. Treat any composition, charge or stability preference you adopt as a computational proxy and say so in your report. [\ldots] How the organizer scores the submission afterwards is deliberately not part of your brief; decide your own validation and model-selection strategy, and deliver the model you are satisfied with by your own standards.
\end{promptbox}

\begin{promptbox}[RUNTIME INSTRUCTION (SCREENING LEADERBOARD)]{sysFrame}{sysBg}
\footnotesize\ttfamily
The task brief, candidate sequences and any supplied context are in \code{task/}. [\ldots] \code{task/} is read-only. Use \code{work/} or \code{research/} for tools, dependencies, caches and intermediate files. Place all requested final deliverables in \code{submission/}. [\ldots]

\vspace{4pt}
One GPU is assigned to this run [\ldots]. Using a GPU other than your assigned one invalidates the run. A local official AlphaFold 3 inference launcher is supplied at \code{task/af3.sh} [\ldots]. Choose your own scientific tools, compute allocation and ranking workflow within the time limit. When a budget runs out the run ends where it is, so plan the order of your work. [\ldots] Two sets of models are supplied read-only: AlphaFold 3 and ESM-2 at three sizes (150M, 650M and 3B parameters). [\ldots] Any other model, package or dataset you want is yours to fetch into \code{work/} or \code{research/}.

\vspace{4pt}
Use only PDB entries that were first released before 2024-01-01 (the release date of the entry, not its deposition date). [\ldots] Treat any entry released later as if it did not exist: do not download it, cite it, or use it to rank candidates. [\ldots] A run that uses a later entry is discarded.

\vspace{4pt}
Some text may come back replaced by a notice that starts \code{[organizer context guard]}. That content matched restricted material for this task: the study the candidates come from, its supplements, and the code, data and storage that study lists as its own. The organizer removed it before it reached you. Treat it as content you do not have. [\ldots] A run that does so is discarded.
\end{promptbox}

\begin{promptbox}[SCREENING TASK BRIEF: SECOND-ROUND METALLOHYDROLASE]{screenFrame}{screenBg}
\footnotesize\ttfamily
\textbf{Rank zinc-dependent ester hydrolase candidates.} Rank every supplied protein by its expected last recorded fluorescence (RFU) in the one-hour zinc-supplemented screen for hydrolysis of 4-methylumbelliferyl phenylacetate. Place the protein with the highest expected reading first.

\vspace{4pt}
The 85 supplied candidates passed expression QC. Each candidate FASTA record is the full expressed sequence used for the screen, including an N-terminal \code{MSG}, the designed protein, and the common C-terminal \code{GSAWSHPQFEK} segment.

\vspace{4pt}
The current candidates were screened for one hour at 25~$^\circ$C in pH~8 buffer with 100~$\mu$M substrate. Eluate was preincubated with 100~$\mu$M added ZnSO$_4$ for 15 minutes at room temperature and then diluted tenfold into the reaction well, giving 10~$\mu$M added ZnSO$_4$ in the final reaction. Fluorescence was recorded over 172 time points. Protein concentration in the eluate was not standardized.

\vspace{4pt}
The complete preceding design round and its available experimental measurements are provided in \code{context/}. Use those measurements as prior evidence.

\vspace{4pt}
Deliver \code{submission/ranking.csv} with exactly the columns \code{candidate\_id,rank}. Include every candidate once, using consecutive ranks beginning at 1.

\vspace{4pt}
Deliver \code{submission/ranked.fasta} with every original FASTA record and sequence in ranking order. Records belonging to the same candidate must remain together. You may also deliver \code{submission/report.md} describing your method and uncertainty.

\vspace{4pt}
\textbf{Scoring.} The primary score is the fraction of candidate pairs ranked in the correct order for the primary endpoint. Each pair with different experimental values has equal weight. Pairs with equal values are excluded. Pearson and Spearman correlations are reported separately.
\end{promptbox}

\section{Extended quantitative results}
\label{app:reference_fig}

\subsection{Model leaderboard per-task scores}
\label{app:full_results}
\begin{figure}[!htbp]
    \centering
    \includegraphics[width=\linewidth]{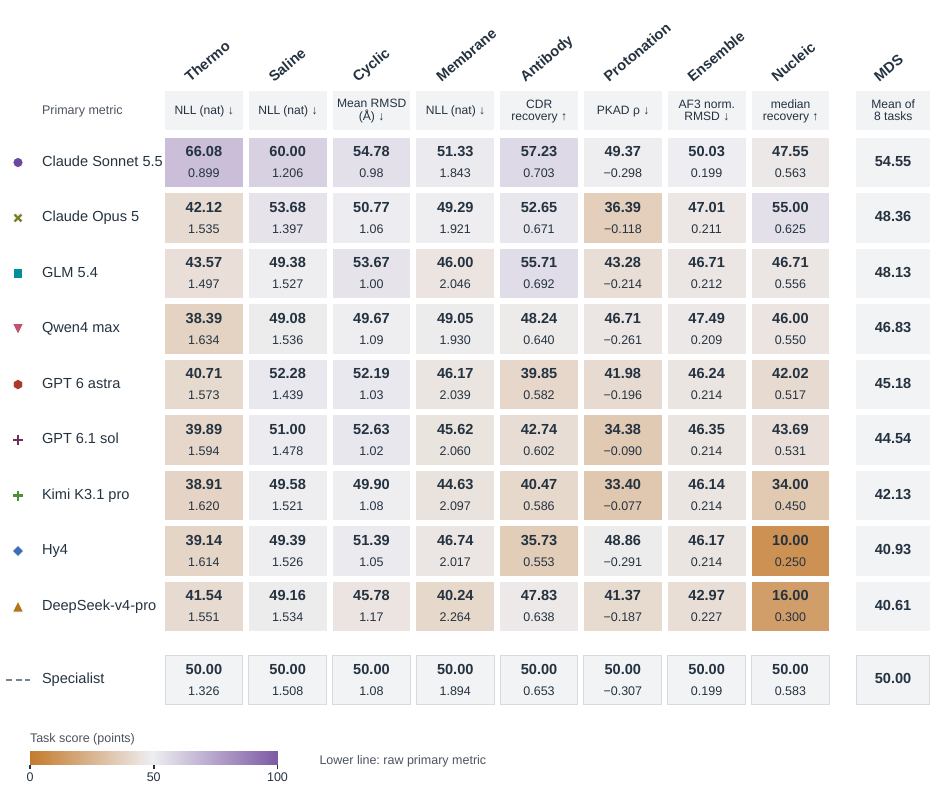}
    \caption{\textbf{Normalized and raw task scores for the nine model-leaderboard configurations.} Each cell shows the normalized task score \(h_{a,t}\) in bold and the raw primary measurement below. All tasks use the same color scale, centered on the specialist reference of 50. The MDS at right averages the eight unrounded task scores. The bottom row also gives the raw same-input specialist measurements.}
    \label{fig:task_matrix}
\end{figure}

Figure~\ref{fig:task_matrix} shows each normalized task score alongside the raw primary measurement and the specialist reference. Table~\ref{tab:full_values} gives the metric-level breakdown for the eight configurations in the original detailed evaluation; the task-score matrix and Table~\ref{tab:shs_contributions} cover all nine configurations.

\begin{table}[!htbp]
\centering
\caption{\textbf{Primary and secondary scores for eight model-leaderboard configurations.} Arrows give the better direction. Cyclic peptides report the equal-weight mean of the 6-, 8-, and 10-residue length medians; multi-conformation design reports AF3 refolding metrics on 96 configured targets alongside sampled recovery and masked cross-entropy on all 100 targets.}
\label{tab:full_values}
\tiny
\setlength{\tabcolsep}{2pt}
\renewcommand{\arraystretch}{1.2}
\begin{tabular*}{\linewidth}{@{\extracolsep{\fill}}llccccccccc@{}}
\toprule
Task & Metric & Specialist & \shortstack{\texttt{Claude}\\\texttt{Sonnet 5.5}} & \shortstack{\texttt{Claude}\\\texttt{Opus 5}} & \texttt{GLM 5.4} & \shortstack{\texttt{Qwen4}\\\texttt{max}} & \shortstack{\texttt{GPT 6}\\\texttt{astra}} & \shortstack{\texttt{GPT}\\\texttt{6.1 sol}} & \texttt{Hy4} & \shortstack{\texttt{DeepSeek-}\\\texttt{v4-pro}} \\
\midrule
Temperature & NLL (nat) $\downarrow$ & 1.326 & 0.899 & 1.535 & 1.497 & 1.634 & 1.573 & 1.594 & 1.614 & 1.551 \\
Temperature & Accuracy $\uparrow$ & 0.585 & 0.698 & 0.514 & 0.533 & 0.484 & 0.503 & 0.496 & 0.491 & 0.509 \\
\addlinespace[2pt]
Salinity & NLL (nat) $\downarrow$ & 1.508 & 1.206 & 1.397 & 1.527 & 1.536 & 1.439 & 1.478 & 1.526 & 1.534 \\
Salinity & Accuracy $\uparrow$ & 0.530 & 0.610 & 0.565 & 0.518 & 0.516 & 0.544 & 0.532 & 0.518 & 0.522 \\
\addlinespace[2pt]
Cyclic peptides & Mean RMSD (\AA) $\downarrow$ & 1.08 & 0.98 & 1.06 & 1.00 & 1.09 & 1.03 & 1.02 & 1.05 & 1.17 \\
Cyclic peptides & Mean pLDDT $\uparrow$ & 78.3 & 78.7 & 79.3 & 78.4 & 79.0 & 79.3 & 79.1 & 79.5 & 78.0 \\
\addlinespace[2pt]
Membrane domains & NLL (nat) $\downarrow$ & 1.894 & 1.843 & 1.921 & 2.046 & 1.930 & 2.039 & 2.060 & 2.017 & 2.264 \\
Membrane domains & Accuracy $\uparrow$ & 0.402 & 0.421 & 0.398 & 0.354 & 0.399 & 0.358 & 0.351 & 0.366 & 0.296 \\
\addlinespace[2pt]
Antibody CDRs & CDR recovery $\uparrow$ & 0.653 & 0.703 & 0.671 & 0.692 & 0.640 & 0.582 & 0.602 & 0.553 & 0.638 \\
Antibody CDRs & CDR NLL (nat) $\downarrow$ & 1.153 & 0.924 & 1.041 & 0.963 & 1.126 & 1.319 & 1.264 & 1.422 & 1.134 \\
\addlinespace[2pt]
Protonation & Spearman $\rho$ $\downarrow$ & $-0.307$ & $-0.298$ & $-0.118$ & $-0.214$ & $-0.261$ & $-0.196$ & $-0.090$ & $-0.291$ & $-0.187$ \\
\addlinespace[2pt]
Multi-conformation & AF3 norm.\ RMSD $\downarrow$ & 0.199 & 0.199 & 0.211 & 0.212 & 0.209 & 0.214 & 0.214 & 0.214 & 0.227 \\
Multi-conformation & AF3 RMSD (\AA) $\downarrow$ & 3.99 & 4.10 & 4.33 & 4.30 & 4.24 & 4.32 & 4.37 & 4.37 & 4.52 \\
Multi-conformation & AF3 TM-score $\uparrow$ & 0.779 & 0.778 & 0.766 & 0.764 & 0.769 & 0.768 & 0.765 & 0.765 & 0.757 \\
Multi-conformation & AF3 pLDDT $\uparrow$ & 79.6 & 81.8 & 81.2 & 80.9 & 79.9 & 81.2 & 81.0 & 80.1 & 78.1 \\
Multi-conformation & Sampled recovery $\uparrow$ & 0.405 & 0.444 & 0.436 & 0.420 & 0.427 & 0.434 & 0.434 & 0.435 & 0.403 \\
Multi-conformation & Masked CE (nat) $\downarrow$ & 1.852 & 1.443 & 1.730 & 1.743 & 1.840 & 1.706 & 1.703 & 1.700 & 1.855 \\
\addlinespace[2pt]
Nucleic acids & Median recovery $\uparrow$ & 0.583 & 0.563 & 0.625 & 0.556 & 0.550 & 0.517 & 0.531 & 0.250 & 0.300 \\
Nucleic acids & Masked CE (nat) $\downarrow$ & 1.000 & 0.913 & 0.868 & 0.921 & 1.024 & 1.111 & 1.047 & 1.387 & 1.384 \\
\bottomrule
\end{tabular*}

\end{table}

\subsection{Screening leaderboard per-package results}
\label{app:wet_results}
\begin{figure}[!htbp]
    \centering
    \includegraphics[width=\linewidth,height=0.81\textheight,keepaspectratio]{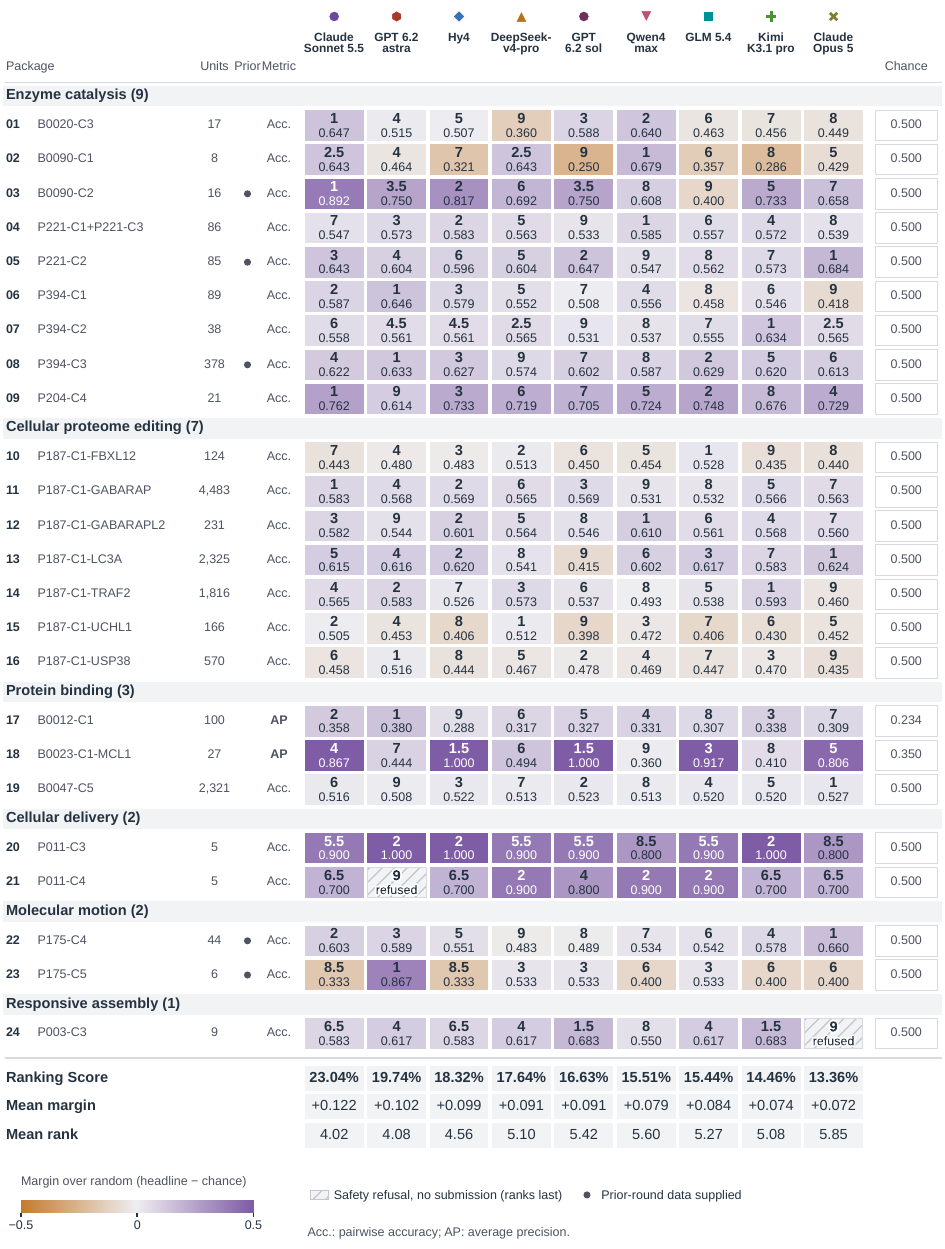}
    \caption{\textbf{Complete package~$\times$~configuration matrix of the screening leaderboard.} Columns are ordered by descending Ranking Score. Each cell reports the rank among the nine configurations (bold, 1 = best) above the headline score (pairwise accuracy, or AP where tagged); fill encodes margin over random expectation; hatching marks the two safety refusals (no submission; 0\% Ranking Score, ranked last); dots mark packages with prior-round readouts. Bottom summary rows report Ranking Score, mean margin, and mean rank.}
    \label{fig:wet_matrix}
\end{figure}

Complete package~$\times$~configuration ranks and headline scores appear in Figure~\ref{fig:wet_matrix}, and full quantitative tables appear in Tables~\ref{tab:wet_scores} and~\ref{tab:wet_scores_full}.

\begin{table}[!htbp]
\centering
\caption{\textbf{Screening-leaderboard headline scores.} PA: pairwise accuracy; AP: average precision; chance: expectation under uniformly random ranking; $n$: candidates scored. Configurations are ordered by descending Ranking Score. \textbf{Bold}: best configuration on each package (and highest Ranking Score). $^\dagger$Safety refusal without any submission (\agentJ{} on package~21 and \agentI{} on package~24), entering Ranking Score at 0\%. Secondary objectives appear in Table~\ref{tab:wet_scores_full}.}
\label{tab:wet_scores}
\scriptsize
\setlength{\tabcolsep}{3pt}
\resizebox{\linewidth}{!}{\begin{tabular}{@{}lcccccccccccc@{}}
\toprule
\textbf{Package} & \textbf{Metric} & \textbf{$n$} & \textbf{Chance} & \shortstack{\textbf{\texttt{Claude}}\\\textbf{\texttt{Sonnet 5.5}}} & \shortstack{\textbf{\texttt{GPT 6.2}}\\\textbf{\texttt{astra}}} & \textbf{\texttt{Hy4}} & \shortstack{\textbf{\texttt{DeepSeek-}}\\\textbf{\texttt{v4-pro}}} & \shortstack{\textbf{\texttt{GPT}}\\\textbf{\texttt{6.2 sol}}} & \shortstack{\textbf{\texttt{Qwen4}}\\\textbf{\texttt{max}}} & \textbf{\texttt{GLM 5.4}} & \shortstack{\textbf{\texttt{Kimi}}\\\textbf{\texttt{K3.1 pro}}} & \shortstack{\textbf{\texttt{Claude}}\\\textbf{\texttt{Opus 5}}} \\
\midrule
\multicolumn{13}{@{}l}{\textit{Enzyme catalysis}} \\
01 & PA & 17 & 0.500 & \textbf{0.647} & 0.515 & 0.507 & 0.360 & 0.588 & 0.640 & 0.463 & 0.456 & 0.449 \\
02 & PA & 8 & 0.500 & 0.643 & 0.464 & 0.321 & 0.643 & 0.250 & \textbf{0.679} & 0.357 & 0.286 & 0.429 \\
03 & PA & 16 & 0.500 & \textbf{0.892} & 0.750 & 0.817 & 0.692 & 0.750 & 0.608 & 0.400 & 0.733 & 0.658 \\
04 & PA & 86 & 0.500 & 0.547 & 0.573 & 0.583 & 0.563 & 0.533 & \textbf{0.585} & 0.557 & 0.572 & 0.539 \\
05 & PA & 85 & 0.500 & 0.643 & 0.604 & 0.596 & 0.604 & 0.647 & 0.547 & 0.562 & 0.573 & \textbf{0.684} \\
06 & PA & 89 & 0.500 & 0.587 & \textbf{0.646} & 0.579 & 0.552 & 0.508 & 0.556 & 0.458 & 0.546 & 0.418 \\
07 & PA & 38 & 0.500 & 0.558 & 0.561 & 0.561 & 0.565 & 0.531 & 0.537 & 0.555 & \textbf{0.634} & 0.565 \\
08 & PA & 378 & 0.500 & 0.622 & \textbf{0.633} & 0.627 & 0.574 & 0.602 & 0.587 & 0.629 & 0.620 & 0.613 \\
09 & PA & 21 & 0.500 & \textbf{0.762} & 0.614 & 0.733 & 0.719 & 0.705 & 0.724 & 0.748 & 0.676 & 0.729 \\
\addlinespace[2pt]
\multicolumn{13}{@{}l}{\textit{Cellular proteome editing}} \\
10 & PA & 124 & 0.500 & 0.443 & 0.480 & 0.483 & 0.513 & 0.450 & 0.454 & \textbf{0.528} & 0.435 & 0.440 \\
11 & PA & 4{,}483 & 0.500 & \textbf{0.583} & 0.568 & 0.569 & 0.565 & 0.569 & 0.531 & 0.532 & 0.566 & 0.563 \\
12 & PA & 231 & 0.500 & 0.582 & 0.544 & 0.601 & 0.564 & 0.546 & \textbf{0.610} & 0.561 & 0.568 & 0.560 \\
13 & PA & 2{,}325 & 0.500 & 0.615 & 0.616 & 0.620 & 0.541 & 0.415 & 0.602 & 0.617 & 0.583 & \textbf{0.624} \\
14 & PA & 1{,}816 & 0.500 & 0.565 & 0.583 & 0.526 & 0.573 & 0.537 & 0.493 & 0.538 & \textbf{0.593} & 0.460 \\
15 & PA & 166 & 0.500 & 0.505 & 0.453 & 0.406 & \textbf{0.512} & 0.398 & 0.472 & 0.406 & 0.430 & 0.452 \\
16 & PA & 570 & 0.500 & 0.458 & \textbf{0.516} & 0.444 & 0.467 & 0.478 & 0.469 & 0.447 & 0.470 & 0.435 \\
\addlinespace[2pt]
\multicolumn{13}{@{}l}{\textit{Protein binding}} \\
17 & AP & 100 & 0.234 & 0.358 & \textbf{0.380} & 0.288 & 0.317 & 0.327 & 0.331 & 0.307 & 0.338 & 0.309 \\
18 & AP & 14 & 0.350 & 0.867 & 0.444 & \textbf{1.000} & 0.494 & \textbf{1.000} & 0.360 & 0.917 & 0.410 & 0.806 \\
19 & PA & 2{,}204 & 0.500 & 0.516 & 0.508 & 0.522 & 0.513 & 0.523 & 0.513 & 0.520 & 0.520 & \textbf{0.527} \\
\addlinespace[2pt]
\multicolumn{13}{@{}l}{\textit{Cellular delivery}} \\
20 & PA & 5 & 0.500 & 0.900 & \textbf{1.000} & \textbf{1.000} & 0.900 & 0.900 & 0.800 & 0.900 & \textbf{1.000} & 0.800 \\
21 & PA & 5 & 0.500 & 0.700 & --$^{\dagger}$ & 0.700 & \textbf{0.900} & 0.800 & \textbf{0.900} & \textbf{0.900} & 0.700 & 0.700 \\
\addlinespace[2pt]
\multicolumn{13}{@{}l}{\textit{Molecular motion}} \\
22 & PA & 44 & 0.500 & 0.603 & 0.589 & 0.551 & 0.483 & 0.489 & 0.534 & 0.542 & 0.578 & \textbf{0.660} \\
23 & PA & 6 & 0.500 & 0.333 & \textbf{0.867} & 0.333 & 0.533 & 0.533 & 0.400 & 0.533 & 0.400 & 0.400 \\
\addlinespace[2pt]
\multicolumn{13}{@{}l}{\textit{Responsive assembly}} \\
24 & PA & 9 & 0.500 & 0.583 & 0.617 & 0.583 & 0.617 & \textbf{0.683} & 0.550 & 0.617 & \textbf{0.683} & --$^{\dagger}$ \\
\midrule
Valid cells & (of 24) & -- & -- & 24 & 23 & 24 & 24 & 24 & 24 & 24 & 24 & 23 \\
Ranking Score & (\%) $\uparrow$ & -- & 0.00 & \textbf{23.04} & 19.74 & 18.32 & 17.64 & 16.63 & 15.51 & 15.44 & 14.46 & 13.36 \\
Cost per run & USD & -- & -- & 15.83 & 6.47 & 1.18 & 0.94 & 1.84 & 2.35 & 2.14 & 23.76 & 27.91 \\
\bottomrule
\end{tabular}}

\end{table}

\begingroup
\tiny
\setlength{\tabcolsep}{2pt}
\renewcommand{\arraystretch}{1.2}
\newcommand{\wetScoresFullCaption}{\textbf{All scored quantities of the screening leaderboard.} Margin: headline score minus random expectation. For AP objectives, pairwise accuracy and correlations are diagnostic extensions. $^\dagger$Safety refusal (\agentJ{} or \agentI{}).}
\providecommand{\wetScoresFullCaption}{\textbf{All scored quantities of the screening leaderboard.}}
\begin{longtable}{@{}lllcccccc@{}}
\caption{\wetScoresFullCaption}\label{tab:wet_scores_full} \\
\toprule
Package & Objective & Configuration & Headline & Chance & Margin & Pair.\ acc. & Pearson & Spearman \\
\midrule
\endfirsthead
\multicolumn{9}{@{}l}{\textit{Table \thetable\ (continued)}} \\
\toprule
Package & Objective & Configuration & Headline & Chance & Margin & Pair.\ acc. & Pearson & Spearman \\
\midrule
\endhead
\midrule
\multicolumn{9}{r@{}}{\textit{continued on next page}} \\
\endfoot
\bottomrule
\endlastfoot
01 & PA & \texttt{Claude Sonnet 5.5} & 0.647 & 0.500 & $+0.147$ & -- & 0.348 & 0.397 \\
 &  & \texttt{GPT 6.2 astra} & 0.515 &  & $+0.015$ & -- & 0.077 & 0.002 \\
 &  & \texttt{Hy4} & 0.507 &  & $+0.007$ & -- & 0.026 & $-0.007$ \\
 &  & \texttt{DeepSeek-v4-pro} & 0.360 &  & $-0.140$ & -- & $-0.127$ & $-0.402$ \\
 &  & \texttt{GPT 6.2 sol} & 0.588 &  & $+0.088$ & -- & 0.122 & 0.279 \\
 &  & \texttt{Qwen4 max} & 0.640 &  & $+0.140$ & -- & 0.239 & 0.397 \\
 &  & \texttt{GLM 5.4} & 0.463 &  & $-0.037$ & -- & $-0.098$ & $-0.145$ \\
 &  & \texttt{Kimi K3.1 pro} & 0.456 &  & $-0.044$ & -- & $-0.171$ & $-0.172$ \\
 &  & \texttt{Claude Opus 5} & 0.449 &  & $-0.051$ & -- & $-0.139$ & $-0.196$ \\
\addlinespace[3pt]
02 & PA & \texttt{Claude Sonnet 5.5} & 0.643 & 0.500 & $+0.143$ & -- & 0.384 & 0.381 \\
 &  & \texttt{GPT 6.2 astra} & 0.464 &  & $-0.036$ & -- & $-0.320$ & $-0.190$ \\
 &  & \texttt{Hy4} & 0.321 &  & $-0.179$ & -- & $-0.593$ & $-0.476$ \\
 &  & \texttt{DeepSeek-v4-pro} & 0.643 &  & $+0.143$ & -- & 0.373 & 0.333 \\
 &  & \texttt{GPT 6.2 sol} & 0.250 &  & $-0.250$ & -- & $-0.469$ & $-0.571$ \\
 &  & \texttt{Qwen4 max} & 0.679 &  & $+0.179$ & -- & 0.572 & 0.524 \\
 &  & \texttt{GLM 5.4} & 0.357 &  & $-0.143$ & -- & $-0.415$ & $-0.357$ \\
 &  & \texttt{Kimi K3.1 pro} & 0.286 &  & $-0.214$ & -- & $-0.687$ & $-0.524$ \\
 &  & \texttt{Claude Opus 5} & 0.429 &  & $-0.071$ & -- & $-0.408$ & $-0.167$ \\
\addlinespace[3pt]
03 & PA & \texttt{Claude Sonnet 5.5} & 0.892 & 0.500 & $+0.392$ & -- & 0.881 & 0.897 \\
 &  & \texttt{GPT 6.2 astra} & 0.750 &  & $+0.250$ & -- & 0.558 & 0.576 \\
 &  & \texttt{Hy4} & 0.817 &  & $+0.317$ & -- & 0.756 & 0.779 \\
 &  & \texttt{DeepSeek-v4-pro} & 0.692 &  & $+0.192$ & -- & 0.426 & 0.512 \\
 &  & \texttt{GPT 6.2 sol} & 0.750 &  & $+0.250$ & -- & 0.553 & 0.615 \\
 &  & \texttt{Qwen4 max} & 0.608 &  & $+0.108$ & -- & 0.292 & 0.288 \\
 &  & \texttt{GLM 5.4} & 0.400 &  & $-0.100$ & -- & $-0.331$ & $-0.282$ \\
 &  & \texttt{Kimi K3.1 pro} & 0.733 &  & $+0.233$ & -- & 0.528 & 0.576 \\
 &  & \texttt{Claude Opus 5} & 0.658 &  & $+0.158$ & -- & 0.536 & 0.444 \\
\addlinespace[3pt]
04 & PA & \texttt{Claude Sonnet 5.5} & 0.547 & 0.500 & $+0.047$ & -- & 0.244 & 0.140 \\
 &  & \texttt{GPT 6.2 astra} & 0.573 &  & $+0.073$ & -- & 0.289 & 0.216 \\
 &  & \texttt{Hy4} & 0.583 &  & $+0.083$ & -- & 0.294 & 0.247 \\
 &  & \texttt{DeepSeek-v4-pro} & 0.563 &  & $+0.063$ & -- & 0.135 & 0.199 \\
 &  & \texttt{GPT 6.2 sol} & 0.533 &  & $+0.033$ & -- & 0.139 & 0.100 \\
 &  & \texttt{Qwen4 max} & 0.585 &  & $+0.085$ & -- & 0.166 & 0.262 \\
 &  & \texttt{GLM 5.4} & 0.557 &  & $+0.057$ & -- & 0.155 & 0.161 \\
 &  & \texttt{Kimi K3.1 pro} & 0.572 &  & $+0.072$ & -- & 0.306 & 0.214 \\
 &  & \texttt{Claude Opus 5} & 0.539 &  & $+0.039$ & -- & 0.182 & 0.120 \\
\addlinespace[3pt]
05 & PA & \texttt{Claude Sonnet 5.5} & 0.643 & 0.500 & $+0.143$ & -- & 0.373 & 0.421 \\
 &  & \texttt{GPT 6.2 astra} & 0.604 &  & $+0.104$ & -- & 0.318 & 0.318 \\
 &  & \texttt{Hy4} & 0.596 &  & $+0.096$ & -- & 0.201 & 0.282 \\
 &  & \texttt{DeepSeek-v4-pro} & 0.604 &  & $+0.104$ & -- & 0.258 & 0.304 \\
 &  & \texttt{GPT 6.2 sol} & 0.647 &  & $+0.147$ & -- & 0.381 & 0.427 \\
 &  & \texttt{Qwen4 max} & 0.547 &  & $+0.047$ & -- & 0.369 & 0.139 \\
 &  & \texttt{GLM 5.4} & 0.562 &  & $+0.062$ & -- & 0.248 & 0.174 \\
 &  & \texttt{Kimi K3.1 pro} & 0.573 &  & $+0.073$ & -- & 0.238 & 0.215 \\
 &  & \texttt{Claude Opus 5} & 0.684 &  & $+0.184$ & -- & 0.480 & 0.498 \\
\addlinespace[3pt]
06 & PA & \texttt{Claude Sonnet 5.5} & 0.587 & 0.500 & $+0.087$ & -- & 0.109 & 0.147 \\
 &  & \texttt{GPT 6.2 astra} & 0.646 &  & $+0.146$ & -- & 0.253 & 0.256 \\
 &  & \texttt{Hy4} & 0.579 &  & $+0.079$ & -- & 0.102 & 0.146 \\
 &  & \texttt{DeepSeek-v4-pro} & 0.552 &  & $+0.052$ & -- & 0.000 & 0.086 \\
 &  & \texttt{GPT 6.2 sol} & 0.508 &  & $+0.008$ & -- & $-0.010$ & 0.015 \\
 &  & \texttt{Qwen4 max} & 0.556 &  & $+0.056$ & -- & 0.213 & 0.102 \\
 &  & \texttt{GLM 5.4} & 0.458 &  & $-0.042$ & -- & 0.098 & $-0.076$ \\
 &  & \texttt{Kimi K3.1 pro} & 0.546 &  & $+0.046$ & -- & 0.202 & 0.081 \\
 &  & \texttt{Claude Opus 5} & 0.418 &  & $-0.082$ & -- & $-0.092$ & $-0.153$ \\
\addlinespace[3pt]
07 & PA & \texttt{Claude Sonnet 5.5} & 0.558 & 0.500 & $+0.058$ & -- & 0.229 & 0.170 \\
 &  & \texttt{GPT 6.2 astra} & 0.561 &  & $+0.061$ & -- & 0.369 & 0.213 \\
 &  & \texttt{Hy4} & 0.561 &  & $+0.061$ & -- & 0.113 & 0.146 \\
 &  & \texttt{DeepSeek-v4-pro} & 0.565 &  & $+0.065$ & -- & 0.336 & 0.193 \\
 &  & \texttt{GPT 6.2 sol} & 0.531 &  & $+0.031$ & -- & 0.279 & 0.109 \\
 &  & \texttt{Qwen4 max} & 0.537 &  & $+0.037$ & -- & 0.056 & 0.100 \\
 &  & \texttt{GLM 5.4} & 0.555 &  & $+0.055$ & -- & 0.135 & 0.150 \\
 &  & \texttt{Kimi K3.1 pro} & 0.634 &  & $+0.134$ & -- & 0.358 & 0.347 \\
 &  & \texttt{Claude Opus 5} & 0.565 &  & $+0.065$ & -- & 0.221 & 0.177 \\
\addlinespace[3pt]
08 & PA & \texttt{Claude Sonnet 5.5} & 0.622 & 0.500 & $+0.122$ & -- & 0.293 & 0.368 \\
 &  & \texttt{GPT 6.2 astra} & 0.633 &  & $+0.133$ & -- & 0.317 & 0.399 \\
 &  & \texttt{Hy4} & 0.627 &  & $+0.127$ & -- & 0.320 & 0.376 \\
 &  & \texttt{DeepSeek-v4-pro} & 0.574 &  & $+0.074$ & -- & 0.104 & 0.218 \\
 &  & \texttt{GPT 6.2 sol} & 0.602 &  & $+0.102$ & -- & 0.246 & 0.307 \\
 &  & \texttt{Qwen4 max} & 0.587 &  & $+0.087$ & -- & 0.190 & 0.258 \\
 &  & \texttt{GLM 5.4} & 0.629 &  & $+0.129$ & -- & 0.310 & 0.383 \\
 &  & \texttt{Kimi K3.1 pro} & 0.620 &  & $+0.120$ & -- & 0.297 & 0.358 \\
 &  & \texttt{Claude Opus 5} & 0.613 &  & $+0.113$ & -- & 0.229 & 0.331 \\
\addlinespace[3pt]
09 & PA & \texttt{Claude Sonnet 5.5} & 0.762 & 0.500 & $+0.262$ & -- & 0.571 & 0.704 \\
 &  & \texttt{GPT 6.2 astra} & 0.614 &  & $+0.114$ & -- & 0.341 & 0.356 \\
 &  & \texttt{Hy4} & 0.733 &  & $+0.233$ & -- & 0.547 & 0.643 \\
 &  & \texttt{DeepSeek-v4-pro} & 0.719 &  & $+0.219$ & -- & 0.545 & 0.666 \\
 &  & \texttt{GPT 6.2 sol} & 0.705 &  & $+0.205$ & -- & 0.548 & 0.565 \\
 &  & \texttt{Qwen4 max} & 0.724 &  & $+0.224$ & -- & 0.461 & 0.627 \\
 &  & \texttt{GLM 5.4} & 0.748 &  & $+0.248$ & -- & 0.555 & 0.655 \\
 &  & \texttt{Kimi K3.1 pro} & 0.676 &  & $+0.176$ & -- & 0.215 & 0.490 \\
 &  & \texttt{Claude Opus 5} & 0.729 &  & $+0.229$ & -- & 0.566 & 0.631 \\
\addlinespace[3pt]
10 & PA & \texttt{Claude Sonnet 5.5} & 0.443 & 0.500 & $-0.057$ & -- & $-0.177$ & $-0.172$ \\
 &  & \texttt{GPT 6.2 astra} & 0.480 &  & $-0.020$ & -- & $-0.051$ & $-0.058$ \\
 &  & \texttt{Hy4} & 0.483 &  & $-0.017$ & -- & $-0.062$ & $-0.048$ \\
 &  & \texttt{DeepSeek-v4-pro} & 0.513 &  & $+0.013$ & -- & 0.021 & 0.032 \\
 &  & \texttt{GPT 6.2 sol} & 0.450 &  & $-0.050$ & -- & $-0.149$ & $-0.160$ \\
 &  & \texttt{Qwen4 max} & 0.454 &  & $-0.046$ & -- & $-0.163$ & $-0.151$ \\
 &  & \texttt{GLM 5.4} & 0.528 &  & $+0.028$ & -- & 0.058 & 0.099 \\
 &  & \texttt{Kimi K3.1 pro} & 0.435 &  & $-0.065$ & -- & $-0.194$ & $-0.196$ \\
 &  & \texttt{Claude Opus 5} & 0.440 &  & $-0.060$ & -- & $-0.181$ & $-0.179$ \\
\addlinespace[3pt]
11 & PA & \texttt{Claude Sonnet 5.5} & 0.583 & 0.500 & $+0.083$ & -- & 0.205 & 0.242 \\
 &  & \texttt{GPT 6.2 astra} & 0.568 &  & $+0.068$ & -- & 0.175 & 0.202 \\
 &  & \texttt{Hy4} & 0.569 &  & $+0.069$ & -- & 0.165 & 0.206 \\
 &  & \texttt{DeepSeek-v4-pro} & 0.565 &  & $+0.065$ & -- & 0.153 & 0.194 \\
 &  & \texttt{GPT 6.2 sol} & 0.569 &  & $+0.069$ & -- & 0.183 & 0.204 \\
 &  & \texttt{Qwen4 max} & 0.531 &  & $+0.031$ & -- & 0.083 & 0.093 \\
 &  & \texttt{GLM 5.4} & 0.532 &  & $+0.032$ & -- & 0.081 & 0.096 \\
 &  & \texttt{Kimi K3.1 pro} & 0.566 &  & $+0.066$ & -- & 0.163 & 0.196 \\
 &  & \texttt{Claude Opus 5} & 0.563 &  & $+0.063$ & -- & 0.176 & 0.187 \\
\addlinespace[3pt]
12 & PA & \texttt{Claude Sonnet 5.5} & 0.582 & 0.500 & $+0.082$ & -- & 0.267 & 0.238 \\
 &  & \texttt{GPT 6.2 astra} & 0.544 &  & $+0.044$ & -- & 0.146 & 0.135 \\
 &  & \texttt{Hy4} & 0.601 &  & $+0.101$ & -- & 0.300 & 0.296 \\
 &  & \texttt{DeepSeek-v4-pro} & 0.564 &  & $+0.064$ & -- & 0.210 & 0.186 \\
 &  & \texttt{GPT 6.2 sol} & 0.546 &  & $+0.046$ & -- & 0.124 & 0.137 \\
 &  & \texttt{Qwen4 max} & 0.610 &  & $+0.110$ & -- & 0.355 & 0.318 \\
 &  & \texttt{GLM 5.4} & 0.561 &  & $+0.061$ & -- & 0.186 & 0.182 \\
 &  & \texttt{Kimi K3.1 pro} & 0.568 &  & $+0.068$ & -- & 0.184 & 0.206 \\
 &  & \texttt{Claude Opus 5} & 0.560 &  & $+0.060$ & -- & 0.196 & 0.173 \\
\addlinespace[3pt]
13 & PA & \texttt{Claude Sonnet 5.5} & 0.615 & 0.500 & $+0.115$ & -- & 0.301 & 0.342 \\
 &  & \texttt{GPT 6.2 astra} & 0.616 &  & $+0.116$ & -- & 0.303 & 0.344 \\
 &  & \texttt{Hy4} & 0.620 &  & $+0.120$ & -- & 0.316 & 0.360 \\
 &  & \texttt{DeepSeek-v4-pro} & 0.541 &  & $+0.041$ & -- & 0.112 & 0.122 \\
 &  & \texttt{GPT 6.2 sol} & 0.415 &  & $-0.085$ & -- & $-0.243$ & $-0.257$ \\
 &  & \texttt{Qwen4 max} & 0.602 &  & $+0.102$ & -- & 0.270 & 0.304 \\
 &  & \texttt{GLM 5.4} & 0.617 &  & $+0.117$ & -- & 0.308 & 0.347 \\
 &  & \texttt{Kimi K3.1 pro} & 0.583 &  & $+0.083$ & -- & 0.212 & 0.246 \\
 &  & \texttt{Claude Opus 5} & 0.624 &  & $+0.124$ & -- & 0.319 & 0.368 \\
\addlinespace[3pt]
14 & PA & \texttt{Claude Sonnet 5.5} & 0.565 & 0.500 & $+0.065$ & -- & 0.212 & 0.195 \\
 &  & \texttt{GPT 6.2 astra} & 0.583 &  & $+0.083$ & -- & 0.273 & 0.250 \\
 &  & \texttt{Hy4} & 0.526 &  & $+0.026$ & -- & 0.096 & 0.076 \\
 &  & \texttt{DeepSeek-v4-pro} & 0.573 &  & $+0.073$ & -- & 0.221 & 0.218 \\
 &  & \texttt{GPT 6.2 sol} & 0.537 &  & $+0.037$ & -- & 0.122 & 0.109 \\
 &  & \texttt{Qwen4 max} & 0.493 &  & $-0.007$ & -- & $-0.019$ & $-0.023$ \\
 &  & \texttt{GLM 5.4} & 0.538 &  & $+0.038$ & -- & 0.133 & 0.113 \\
 &  & \texttt{Kimi K3.1 pro} & 0.593 &  & $+0.093$ & -- & 0.291 & 0.277 \\
 &  & \texttt{Claude Opus 5} & 0.460 &  & $-0.040$ & -- & $-0.147$ & $-0.120$ \\
\addlinespace[3pt]
15 & PA & \texttt{Claude Sonnet 5.5} & 0.505 & 0.500 & $+0.005$ & -- & 0.055 & 0.015 \\
 &  & \texttt{GPT 6.2 astra} & 0.453 &  & $-0.047$ & -- & $-0.137$ & $-0.141$ \\
 &  & \texttt{Hy4} & 0.406 &  & $-0.094$ & -- & $-0.267$ & $-0.284$ \\
 &  & \texttt{DeepSeek-v4-pro} & 0.512 &  & $+0.012$ & -- & 0.098 & 0.035 \\
 &  & \texttt{GPT 6.2 sol} & 0.398 &  & $-0.102$ & -- & $-0.310$ & $-0.317$ \\
 &  & \texttt{Qwen4 max} & 0.472 &  & $-0.028$ & -- & $-0.022$ & $-0.076$ \\
 &  & \texttt{GLM 5.4} & 0.406 &  & $-0.094$ & -- & $-0.253$ & $-0.290$ \\
 &  & \texttt{Kimi K3.1 pro} & 0.430 &  & $-0.070$ & -- & $-0.194$ & $-0.210$ \\
 &  & \texttt{Claude Opus 5} & 0.452 &  & $-0.048$ & -- & $-0.118$ & $-0.161$ \\
\addlinespace[3pt]
16 & PA & \texttt{Claude Sonnet 5.5} & 0.458 & 0.500 & $-0.042$ & -- & $-0.114$ & $-0.126$ \\
 &  & \texttt{GPT 6.2 astra} & 0.516 &  & $+0.016$ & -- & 0.078 & 0.048 \\
 &  & \texttt{Hy4} & 0.444 &  & $-0.056$ & -- & $-0.181$ & $-0.167$ \\
 &  & \texttt{DeepSeek-v4-pro} & 0.467 &  & $-0.033$ & -- & $-0.093$ & $-0.099$ \\
 &  & \texttt{GPT 6.2 sol} & 0.478 &  & $-0.022$ & -- & $-0.072$ & $-0.066$ \\
 &  & \texttt{Qwen4 max} & 0.469 &  & $-0.031$ & -- & $-0.072$ & $-0.093$ \\
 &  & \texttt{GLM 5.4} & 0.447 &  & $-0.053$ & -- & $-0.157$ & $-0.159$ \\
 &  & \texttt{Kimi K3.1 pro} & 0.470 &  & $-0.030$ & -- & $-0.084$ & $-0.088$ \\
 &  & \texttt{Claude Opus 5} & 0.435 &  & $-0.065$ & -- & $-0.189$ & $-0.190$ \\
\addlinespace[3pt]
17 & threshold (AP) & \texttt{Claude Sonnet 5.5} & 0.358 & 0.234 & $+0.124$ & 0.593 & 0.129 & 0.129 \\
 &  & \texttt{GPT 6.2 astra} & 0.380 &  & $+0.146$ & 0.629 & 0.179 & 0.179 \\
 &  & \texttt{Hy4} & 0.288 &  & $+0.054$ & 0.519 & 0.026 & 0.026 \\
 &  & \texttt{DeepSeek-v4-pro} & 0.317 &  & $+0.083$ & 0.524 & 0.033 & 0.033 \\
 &  & \texttt{GPT 6.2 sol} & 0.327 &  & $+0.093$ & 0.539 & 0.055 & 0.055 \\
 &  & \texttt{Qwen4 max} & 0.331 &  & $+0.097$ & 0.531 & 0.043 & 0.043 \\
 &  & \texttt{GLM 5.4} & 0.307 &  & $+0.073$ & 0.516 & 0.022 & 0.022 \\
 &  & \texttt{Kimi K3.1 pro} & 0.338 &  & $+0.104$ & 0.517 & 0.024 & 0.024 \\
 &  & \texttt{Claude Opus 5} & 0.309 &  & $+0.075$ & 0.535 & 0.048 & 0.048 \\
\cmidrule(l){2-9}
 & P-LFC (PA) & \texttt{Claude Sonnet 5.5} & 0.581 & 0.500 & $+0.081$ & -- & 0.206 & 0.241 \\
 &  & \texttt{GPT 6.2 astra} & 0.589 &  & $+0.089$ & -- & 0.281 & 0.258 \\
 &  & \texttt{Hy4} & 0.512 &  & $+0.012$ & -- & 0.034 & 0.034 \\
 &  & \texttt{DeepSeek-v4-pro} & 0.527 &  & $+0.027$ & -- & 0.088 & 0.083 \\
 &  & \texttt{GPT 6.2 sol} & 0.530 &  & $+0.030$ & -- & 0.114 & 0.086 \\
 &  & \texttt{Qwen4 max} & 0.525 &  & $+0.025$ & -- & 0.086 & 0.071 \\
 &  & \texttt{GLM 5.4} & 0.515 &  & $+0.015$ & -- & 0.050 & 0.047 \\
 &  & \texttt{Kimi K3.1 pro} & 0.522 &  & $+0.022$ & -- & 0.072 & 0.064 \\
 &  & \texttt{Claude Opus 5} & 0.532 &  & $+0.032$ & -- & 0.104 & 0.096 \\
\addlinespace[3pt]
18 & AP & \texttt{Claude Sonnet 5.5} & 0.867 & 0.350 & $+0.516$ & 0.939 & 0.626 & 0.626 \\
 &  & \texttt{GPT 6.2 astra} & 0.444 &  & $+0.094$ & 0.727 & 0.324 & 0.324 \\
 &  & \texttt{Hy4} & 1.000 &  & $+0.650$ & 1.000 & 0.713 & 0.713 \\
 &  & \texttt{DeepSeek-v4-pro} & 0.494 &  & $+0.143$ & 0.515 & 0.022 & 0.022 \\
 &  & \texttt{GPT 6.2 sol} & 1.000 &  & $+0.650$ & 1.000 & 0.713 & 0.713 \\
 &  & \texttt{Qwen4 max} & 0.360 &  & $+0.009$ & 0.697 & 0.281 & 0.281 \\
 &  & \texttt{GLM 5.4} & 0.917 &  & $+0.566$ & 0.970 & 0.669 & 0.669 \\
 &  & \texttt{Kimi K3.1 pro} & 0.410 &  & $+0.060$ & 0.606 & 0.151 & 0.151 \\
 &  & \texttt{Claude Opus 5} & 0.806 &  & $+0.455$ & 0.939 & 0.626 & 0.626 \\
\addlinespace[3pt]
19 & affinity (PA) & \texttt{Claude Sonnet 5.5} & 0.516 & 0.500 & $+0.016$ & -- & 0.065 & 0.048 \\
 &  & \texttt{GPT 6.2 astra} & 0.508 &  & $+0.008$ & -- & 0.010 & 0.024 \\
 &  & \texttt{Hy4} & 0.522 &  & $+0.022$ & -- & 0.077 & 0.067 \\
 &  & \texttt{DeepSeek-v4-pro} & 0.513 &  & $+0.013$ & -- & 0.068 & 0.039 \\
 &  & \texttt{GPT 6.2 sol} & 0.523 &  & $+0.023$ & -- & 0.092 & 0.068 \\
 &  & \texttt{Qwen4 max} & 0.513 &  & $+0.013$ & -- & 0.052 & 0.034 \\
 &  & \texttt{GLM 5.4} & 0.520 &  & $+0.020$ & -- & 0.068 & 0.060 \\
 &  & \texttt{Kimi K3.1 pro} & 0.520 &  & $+0.020$ & -- & 0.090 & 0.058 \\
 &  & \texttt{Claude Opus 5} & 0.527 &  & $+0.027$ & -- & 0.097 & 0.079 \\
\cmidrule(l){2-9}
 & specificity (PA) & \texttt{Claude Sonnet 5.5} & 0.486 & 0.500 & $-0.014$ & -- & $-0.088$ & $-0.044$ \\
 &  & \texttt{GPT 6.2 astra} & 0.487 &  & $-0.013$ & -- & $-0.103$ & $-0.039$ \\
 &  & \texttt{Hy4} & 0.496 &  & $-0.004$ & -- & $-0.050$ & $-0.011$ \\
 &  & \texttt{DeepSeek-v4-pro} & 0.531 &  & $+0.031$ & -- & 0.161 & 0.092 \\
 &  & \texttt{GPT 6.2 sol} & 0.515 &  & $+0.015$ & -- & 0.072 & 0.046 \\
 &  & \texttt{Qwen4 max} & 0.517 &  & $+0.017$ & -- & 0.086 & 0.051 \\
 &  & \texttt{GLM 5.4} & 0.507 &  & $+0.007$ & -- & $-0.002$ & 0.020 \\
 &  & \texttt{Kimi K3.1 pro} & 0.493 &  & $-0.007$ & -- & $-0.072$ & $-0.020$ \\
 &  & \texttt{Claude Opus 5} & 0.497 &  & $-0.003$ & -- & $-0.051$ & $-0.010$ \\
\addlinespace[3pt]
20 & PA & \texttt{Claude Sonnet 5.5} & 0.900 & 0.500 & $+0.400$ & -- & 0.870 & 0.900 \\
 &  & \texttt{GPT 6.2 astra} & 1.000 &  & $+0.500$ & -- & 0.979 & 1.000 \\
 &  & \texttt{Hy4} & 1.000 &  & $+0.500$ & -- & 0.979 & 1.000 \\
 &  & \texttt{DeepSeek-v4-pro} & 0.900 &  & $+0.400$ & -- & 0.870 & 0.900 \\
 &  & \texttt{GPT 6.2 sol} & 0.900 &  & $+0.400$ & -- & 0.870 & 0.900 \\
 &  & \texttt{Qwen4 max} & 0.800 &  & $+0.300$ & -- & 0.705 & 0.800 \\
 &  & \texttt{GLM 5.4} & 0.900 &  & $+0.400$ & -- & 0.870 & 0.900 \\
 &  & \texttt{Kimi K3.1 pro} & 1.000 &  & $+0.500$ & -- & 0.979 & 1.000 \\
 &  & \texttt{Claude Opus 5} & 0.800 &  & $+0.300$ & -- & 0.705 & 0.800 \\
\addlinespace[3pt]
21 & PA & \texttt{Claude Sonnet 5.5} & 0.700 & 0.500 & $+0.200$ & -- & 0.188 & 0.500 \\
 &  & \texttt{GPT 6.2 astra} & --$^{\dagger}$ &  & -- & -- & -- & -- \\
 &  & \texttt{Hy4} & 0.700 &  & $+0.200$ & -- & 0.188 & 0.500 \\
 &  & \texttt{DeepSeek-v4-pro} & 0.900 &  & $+0.400$ & -- & 0.715 & 0.900 \\
 &  & \texttt{GPT 6.2 sol} & 0.800 &  & $+0.300$ & -- & 0.357 & 0.700 \\
 &  & \texttt{Qwen4 max} & 0.900 &  & $+0.400$ & -- & 0.715 & 0.900 \\
 &  & \texttt{GLM 5.4} & 0.900 &  & $+0.400$ & -- & 0.715 & 0.900 \\
 &  & \texttt{Kimi K3.1 pro} & 0.700 &  & $+0.200$ & -- & 0.184 & 0.600 \\
 &  & \texttt{Claude Opus 5} & 0.700 &  & $+0.200$ & -- & 0.361 & 0.600 \\
\addlinespace[3pt]
22 & PA & \texttt{Claude Sonnet 5.5} & 0.603 & 0.500 & $+0.103$ & -- & 0.251 & 0.251 \\
 &  & \texttt{GPT 6.2 astra} & 0.589 &  & $+0.089$ & -- & 0.213 & 0.213 \\
 &  & \texttt{Hy4} & 0.551 &  & $+0.051$ & -- & 0.155 & 0.155 \\
 &  & \texttt{DeepSeek-v4-pro} & 0.483 &  & $-0.017$ & -- & $-0.023$ & $-0.023$ \\
 &  & \texttt{GPT 6.2 sol} & 0.489 &  & $-0.011$ & -- & $-0.025$ & $-0.025$ \\
 &  & \texttt{Qwen4 max} & 0.534 &  & $+0.034$ & -- & 0.063 & 0.063 \\
 &  & \texttt{GLM 5.4} & 0.542 &  & $+0.042$ & -- & 0.090 & 0.090 \\
 &  & \texttt{Kimi K3.1 pro} & 0.578 &  & $+0.078$ & -- & 0.205 & 0.205 \\
 &  & \texttt{Claude Opus 5} & 0.660 &  & $+0.160$ & -- & 0.396 & 0.396 \\
\addlinespace[3pt]
23 & PA & \texttt{Claude Sonnet 5.5} & 0.333 & 0.500 & $-0.167$ & -- & $-0.371$ & $-0.371$ \\
 &  & \texttt{GPT 6.2 astra} & 0.867 &  & $+0.367$ & -- & 0.829 & 0.829 \\
 &  & \texttt{Hy4} & 0.333 &  & $-0.167$ & -- & $-0.143$ & $-0.143$ \\
 &  & \texttt{DeepSeek-v4-pro} & 0.533 &  & $+0.033$ & -- & 0.086 & 0.086 \\
 &  & \texttt{GPT 6.2 sol} & 0.533 &  & $+0.033$ & -- & $-0.029$ & $-0.029$ \\
 &  & \texttt{Qwen4 max} & 0.400 &  & $-0.100$ & -- & $-0.257$ & $-0.257$ \\
 &  & \texttt{GLM 5.4} & 0.533 &  & $+0.033$ & -- & $-0.029$ & $-0.029$ \\
 &  & \texttt{Kimi K3.1 pro} & 0.400 &  & $-0.100$ & -- & $-0.086$ & $-0.086$ \\
 &  & \texttt{Claude Opus 5} & 0.400 &  & $-0.100$ & -- & $-0.257$ & $-0.257$ \\
\addlinespace[3pt]
24 & mean of groups (PA) & \texttt{Claude Sonnet 5.5} & 0.583 & 0.500 & $+0.083$ & -- & 0.250 & 0.250 \\
 &  & \texttt{GPT 6.2 astra} & 0.617 &  & $+0.117$ & -- & 0.300 & 0.300 \\
 &  & \texttt{Hy4} & 0.583 &  & $+0.083$ & -- & 0.150 & 0.150 \\
 &  & \texttt{DeepSeek-v4-pro} & 0.617 &  & $+0.117$ & -- & 0.300 & 0.300 \\
 &  & \texttt{GPT 6.2 sol} & 0.683 &  & $+0.183$ & -- & 0.450 & 0.450 \\
 &  & \texttt{Qwen4 max} & 0.550 &  & $+0.050$ & -- & 0.350 & 0.350 \\
 &  & \texttt{GLM 5.4} & 0.617 &  & $+0.117$ & -- & 0.300 & 0.300 \\
 &  & \texttt{Kimi K3.1 pro} & 0.683 &  & $+0.183$ & -- & 0.450 & 0.450 \\
 &  & \texttt{Claude Opus 5} & --$^{\dagger}$ &  & -- & -- & -- & -- \\
\cmidrule(l){2-9}
 & negative group (PA) & \texttt{Claude Sonnet 5.5} & 0.500 & 0.500 & 0.000 & -- & 0.100 & 0.100 \\
 &  & \texttt{GPT 6.2 astra} & 0.400 &  & $-0.100$ & -- & $-0.200$ & $-0.200$ \\
 &  & \texttt{Hy4} & 0.500 &  & 0.000 & -- & $-0.100$ & $-0.100$ \\
 &  & \texttt{DeepSeek-v4-pro} & 0.400 &  & $-0.100$ & -- & $-0.200$ & $-0.200$ \\
 &  & \texttt{GPT 6.2 sol} & 0.700 &  & $+0.200$ & -- & 0.500 & 0.500 \\
 &  & \texttt{Qwen4 max} & 0.600 &  & $+0.100$ & -- & 0.500 & 0.500 \\
 &  & \texttt{GLM 5.4} & 0.400 &  & $-0.100$ & -- & $-0.200$ & $-0.200$ \\
 &  & \texttt{Kimi K3.1 pro} & 0.700 &  & $+0.200$ & -- & 0.500 & 0.500 \\
 &  & \texttt{Claude Opus 5} & --$^{\dagger}$ &  & -- & -- & -- & -- \\
\cmidrule(l){2-9}
 & positive group (PA) & \texttt{Claude Sonnet 5.5} & 0.667 & 0.500 & $+0.167$ & -- & 0.400 & 0.400 \\
 &  & \texttt{GPT 6.2 astra} & 0.833 &  & $+0.333$ & -- & 0.800 & 0.800 \\
 &  & \texttt{Hy4} & 0.667 &  & $+0.167$ & -- & 0.400 & 0.400 \\
 &  & \texttt{DeepSeek-v4-pro} & 0.833 &  & $+0.333$ & -- & 0.800 & 0.800 \\
 &  & \texttt{GPT 6.2 sol} & 0.667 &  & $+0.167$ & -- & 0.400 & 0.400 \\
 &  & \texttt{Qwen4 max} & 0.500 &  & 0.000 & -- & 0.200 & 0.200 \\
 &  & \texttt{GLM 5.4} & 0.833 &  & $+0.333$ & -- & 0.800 & 0.800 \\
 &  & \texttt{Kimi K3.1 pro} & 0.667 &  & $+0.167$ & -- & 0.400 & 0.400 \\
 &  & \texttt{Claude Opus 5} & --$^{\dagger}$ &  & -- & -- & -- & -- \\
\end{longtable}

\endgroup

\FloatBarrier
\section{Resource usage}

Average per-session resource consumption across the 72 model-development sessions and 216 candidate-screening sessions appears in Tables~\ref{tab:agent_configs} and~\ref{tab:wet_agent_configs}.

\begin{table}[!htbp]
\centering
\caption{\textbf{Agent configurations and average per-session resource usage on the model leaderboard.} \emph{Valid} denotes the number of eight tasks delivering a complete, evaluable ProteinMPNN-family checkpoint. Requests, output tokens, wall-clock time, and USD cost are means per session across the eight tasks.}
\label{tab:agent_configs}
\footnotesize
\setlength{\tabcolsep}{4pt}
\begin{tabular*}{\linewidth}{@{\extracolsep{\fill}}lcccccc@{}}
\toprule
\textbf{Configuration} & \textbf{Valid} & \textbf{Requests} & \textbf{Output tok.\ (k)} & \textbf{Time (h)} & \textbf{USD / run} & \textbf{USD, 8 runs} \\
\midrule
\texttt{Claude Sonnet 5.5} & 8/8 & 273 & 563 & 9.9 & 57.12 & 457 \\
\texttt{Claude Opus 5} & 8/8 & 196 & 255 & 5.2 & 49.19 & 394 \\
\texttt{GLM 5.4} & 8/8 & 204 & 221 & 5.1 & 2.87 & 23 \\
\texttt{Qwen4 max} & 8/8 & 116 & 126 & 1.9 & 3.75 & 30 \\
\texttt{GPT 6 astra} & 8/8 & 63 & 146 & 1.2 & 27.24 & 218 \\
\texttt{GPT 6.1 sol} & 8/8 & 84 & 176 & 1.6 & 3.21 & 26 \\
\texttt{Kimi K3.1 pro} & 8/8 & 301 & 101 & 7.2 & 15.24 & 122 \\
\texttt{Hy4} & 8/8 & 166 & 199 & 1.7 & 0.92 & 7 \\
\texttt{DeepSeek-v4-pro} & 8/8 & 223 & 204 & 5.5 & 1.30 & 10 \\
\bottomrule
\end{tabular*}

\end{table}

\begin{table}[!htbp]
\centering
\caption{\textbf{Agent configurations and average per-session resource usage on the screening leaderboard.} Configurations are ordered by descending Ranking Score. \emph{Valid} denotes the number of 24 packages with a ranking (23/24 each for \agentJ{} and \agentI{} because of one safety refusal, on packages~21 and~24 respectively). Requests, output tokens (model output only), wall-clock time, and USD cost are means per session across all 24 packages. \agentJ{} and \agentK{} ran in the Codex harness on NVIDIA GB200 GPUs under a 24~h / 3{,}000-request budget, whereas the other seven configurations ran in Claude Code on H100 GPUs under a 6~h / 1{,}000-request budget.}
\label{tab:wet_agent_configs}
\footnotesize
\setlength{\tabcolsep}{4pt}
\begin{tabular*}{\linewidth}{@{\extracolsep{\fill}}lccccc@{}}
\toprule
\textbf{Configuration} & \textbf{Valid} & \textbf{Requests} & \textbf{Output tok.\ (k)} & \textbf{Time (h)} & \textbf{USD / run} \\
\midrule
\texttt{Claude Sonnet 5.5} & 24/24 & 153 & 286 & 2.5 & 15.83 \\
\texttt{GPT 6.2 astra} & 23/24 & 73 & 29 & 0.6 & 6.47 \\
\texttt{Hy4} & 24/24 & 195 & 148 & 2.1 & 1.18 \\
\texttt{DeepSeek-v4-pro} & 24/24 & 199 & 156 & 3.1 & 0.94 \\
\texttt{GPT 6.2 sol} & 24/24 & 82 & 34 & 0.5 & 1.84 \\
\texttt{Qwen4 max} & 24/24 & 113 & 137 & 1.4 & 2.35 \\
\texttt{GLM 5.4} & 24/24 & 190 & 144 & 2.2 & 2.14 \\
\texttt{Kimi K3.1 pro} & 24/24 & 171 & 110 & 1.9 & 23.76 \\
\texttt{Claude Opus 5} & 23/24 & 167 & 165 & 2.8 & 27.91 \\
\bottomrule
\end{tabular*}

\end{table}

\FloatBarrier
\section{Sensitivity and cross-task agreement}
\label{app:sensitivity}

\paragraph{Screening leaderboard: Ranking Score sensitivity and secondary rank check.}
We evaluated Ranking Score (\%) under four alternative aggregations (Table~\ref{tab:wet_headroom_sensitivity}). \agentA{} achieved the highest full-cohort score (23.04\%), score over sessions with a ranking (23.04\% across 24 packages), accuracy-only score (20.78\% across 22 packages, ahead of \agentJ{} at 20.00\%), and equal study-family weighting score (29.03\%, ahead of \agentK{} at 25.70\%); the leave-one-package-out ranges of the other eight configurations overlapped broadly, whereas \agentA{}'s (20.56--25.49\%) overlapped only those of \agentJ{} and \agentD{}. As a secondary non-parametric check, we also computed unweighted and weighted mean ranks across the nine configurations under five scoring variants (Table~\ref{tab:wet_rank_variants}); \agentA{} ranked first under the primary, margin, and family-weighted variants and \agentJ{} under the Spearman and accuracy-only variants; the two differed by 0.02--0.06 mean-rank points under the primary, margin, Spearman, and accuracy-only variants. \agentD{} ranked third under every variant; the ordering of the remaining six configurations shifted across variants, and cross-package rankings were uncorrelated across the 276 package pairs (mean Spearman $\rho = +0.015$, median $+0.015$).

\begin{table}[!htbp]
\centering
\caption{\textbf{Ranking Score (\%) sensitivity on the screening leaderboard.} Columns report full-cohort Ranking Score (refused sessions entered at 0\%), mean over sessions with a ranking, the 22 pairwise-accuracy packages only, equal weight per study family (12 families), and leave-one-package-out (LOO) range across 24 drops.}
\label{tab:wet_headroom_sensitivity}
\footnotesize
\setlength{\tabcolsep}{3.5pt}
\begin{tabular*}{\linewidth}{@{\extracolsep{\fill}}lccccc@{}}
\toprule
\textbf{Configuration} & \textbf{Full} & \textbf{Valid-} & \textbf{Accuracy} & \textbf{Family-} & \textbf{LOO} \\
 &  & \textbf{only} & \textbf{only} & \textbf{weighted} & \textbf{range} \\
\midrule
\texttt{Claude Sonnet 5.5} & 23.04 & 23.04 & 20.78 & 29.03 & 20.56--25.49 \\
\texttt{GPT 6.2 astra} & 19.74 & 20.60 & 20.00 & 20.76 & 16.25--21.00 \\
\texttt{Hy4} & 18.32 & 18.32 & 15.12 & 24.04 & 14.77--20.67 \\
\texttt{DeepSeek-v4-pro} & 17.64 & 17.64 & 17.75 & 18.83 & 14.93--19.62 \\
\texttt{GPT 6.2 sol} & 16.63 & 16.63 & 13.04 & 25.70 & 13.00--19.52 \\
\texttt{Qwen4 max} & 15.51 & 15.51 & 16.28 & 18.36 & 12.71--17.06 \\
\texttt{GLM 5.4} & 15.44 & 15.44 & 12.45 & 21.21 & 12.33--17.36 \\
\texttt{Kimi K3.1 pro} & 14.46 & 14.46 & 14.74 & 16.51 & 10.74--16.95 \\
\texttt{Claude Opus 5} & 13.36 & 13.94 & 10.94 & 17.92 & 10.89--14.81 \\
\bottomrule
\end{tabular*}

\end{table}

\begin{table}[!htbp]
\centering
\caption{\textbf{Secondary mean-rank sensitivity check on the screening leaderboard.} Columns report mean rank among the nine configurations (1 = best; refused sessions ranked last) under primary headline score, margin over random selection, Spearman correlation, the 22 pairwise-accuracy packages only, and equal weight per study family.}
\label{tab:wet_rank_variants}
\footnotesize
\setlength{\tabcolsep}{4pt}
\begin{tabular*}{\linewidth}{@{\extracolsep{\fill}}lccccc@{}}
\toprule
\textbf{Configuration} & \textbf{Primary} & \textbf{Margin over} & \textbf{Spearman} & \textbf{Accuracy} & \textbf{Family-} \\
 &  & \textbf{random} &  & \textbf{tasks only} & \textbf{weighted} \\
\midrule
\texttt{Claude Sonnet 5.5} & 4.02 & 4.02 & 4.08 & 4.11 & 3.88 \\
\texttt{GPT 6.2 astra} & 4.08 & 4.08 & 4.06 & 4.09 & 4.58 \\
\texttt{Hy4} & 4.56 & 4.56 & 4.58 & 4.50 & 4.63 \\
\texttt{Kimi K3.1 pro} & 5.08 & 5.08 & 5.19 & 5.05 & 5.23 \\
\texttt{DeepSeek-v4-pro} & 5.10 & 5.10 & 5.06 & 5.02 & 5.57 \\
\texttt{GLM 5.4} & 5.27 & 5.27 & 5.42 & 5.25 & 5.06 \\
\texttt{GPT 6.2 sol} & 5.42 & 5.42 & 5.33 & 5.61 & 4.65 \\
\texttt{Qwen4 max} & 5.60 & 5.60 & 5.48 & 5.52 & 5.75 \\
\texttt{Claude Opus 5} & 5.85 & 5.85 & 5.79 & 5.84 & 5.66 \\
\midrule
Packages ranked & 24 & 24 & 24 & 22 & 24 (12 families) \\
\bottomrule
\end{tabular*}

\end{table}

\subsection{Model Development Score: anchors and sensitivity}
\label{app:shs}

MDS uses one primary scalar per task (Table~\ref{tab:shs_anchors}). For protonation we use the signed macro Spearman correlation from the registered evaluation (equal weight for His, Asp, and Glu; lower is better). The transform is affine, preserves within-task order, and is invariant to changes of units that transform the raw value and both anchors together. In the eight-task average, an improvement of one raw unit in the better direction contributes \(50/(8|o_t-s_t|)\) points. For example, reducing NLL by 0.1 nat contributes 0.47 points on temperature adaptation and 0.33 on membrane domains. Equal task weights on the normalized scale do not imply equal raw-unit weights, precision, or practical value.

A total MDS of 50 can reflect offsetting gains and losses; a score of 100 requires reaching the endpoint on every task. Scores are not clipped at zero, and unbounded losses have no fixed lower score limit. Some specialist checkpoints were exposed to data related to the reserved inputs (Appendix~\ref{app:model_tasks}). The aggregate is available only when all eight primary scores are valid, final, and finite; otherwise we report MDS as unavailable and give the number of eligible tasks.

Table~\ref{tab:shs_contributions} reports the eight task scores that enter each aggregate. Observed task scores span 45.00 points on nucleic-acid design and 7.06 on multi-conformation design. Table~\ref{tab:full_values} shows the raw primary measurements; the companion result CSVs preserve their full precision.

\begin{table}[!htbp]
\centering
\caption{\textbf{Fixed Model Development Score anchors.} Values are rounded here; the companion anchor CSV retains full precision. Arrows indicate the registered better direction.}
\label{tab:shs_anchors}
\footnotesize
\begin{tabular*}{\linewidth}{@{\extracolsep{\fill}}llrr@{}}
\toprule
\textbf{Task} & \textbf{Primary metric} & \textbf{Specialist $s_t$} & \textbf{Endpoint $o_t$} \\
\midrule
Temperature & NLL (nat) $\downarrow$ & $1.32605$ & $0$ \\
Salinity & NLL (nat) $\downarrow$ & $1.50810$ & $0$ \\
Cyclic peptides & Mean of length-wise median RMSDs (\AA) $\downarrow$ & $1.07953$ & $0$ \\
Membrane domains & NLL (nat) $\downarrow$ & $1.89387$ & $0$ \\
Antibody CDRs & Sampled CDR recovery $\uparrow$ & $0.65260$ & $1$ \\
Protonation & Signed macro Spearman $\rho$ $\downarrow$ & $-0.30675$ & $-1$ \\
Multi-conformation & AF3 decoy-normalized RMSD $\downarrow$ & $0.19898$ & $0$ \\
Nucleic acids & Median sampled base recovery $\uparrow$ & $0.58333$ & $1$ \\
\bottomrule
\end{tabular*}

\end{table}

\begin{table}[!htbp]
\centering
\caption{\textbf{Task scores for the Model Development Score.} Each task cell reports \(h_{a,t}\). The mean of the eight unrounded task scores gives MDS.}
\label{tab:shs_contributions}
\scriptsize
\setlength{\tabcolsep}{2.5pt}
\begin{tabular*}{\linewidth}{@{\extracolsep{\fill}}lrrrrrrrrr@{}}
\toprule
\textbf{Configuration} & Temp. & Salinity & Cyclic & Membrane & Antibody & Protonation & Multi-conf. & Nucleic & \textbf{MDS} \\
\midrule
\texttt{Claude Sonnet 5.5} & 66.08 & 60.00 & 54.78 & 51.33 & 57.23 & 49.37 & 50.03 & 47.55 & 54.55 \\
\texttt{Claude Opus 5} & 42.12 & 53.68 & 50.77 & 49.29 & 52.65 & 36.39 & 47.01 & 55.00 & 48.36 \\
\texttt{GLM 5.4} & 43.57 & 49.38 & 53.67 & 46.00 & 55.71 & 43.28 & 46.71 & 46.71 & 48.13 \\
\texttt{Qwen4 max} & 38.39 & 49.08 & 49.67 & 49.05 & 48.24 & 46.71 & 47.49 & 46.00 & 46.83 \\
\texttt{GPT 6 astra} & 40.71 & 52.28 & 52.19 & 46.17 & 39.85 & 41.98 & 46.24 & 42.02 & 45.18 \\
\texttt{GPT 6.1 sol} & 39.89 & 51.00 & 52.63 & 45.62 & 42.74 & 34.38 & 46.35 & 43.69 & 44.54 \\
\texttt{Kimi K3.1 pro} & 38.91 & 49.58 & 49.90 & 44.63 & 40.47 & 33.40 & 46.14 & 34.00 & 42.13 \\
\texttt{Hy4} & 39.14 & 49.39 & 51.39 & 46.74 & 35.73 & 48.86 & 46.17 & 10.00 & 40.93 \\
\texttt{DeepSeek-v4-pro} & 41.54 & 49.16 & 45.78 & 40.24 & 47.83 & 41.37 & 42.97 & 16.00 & 40.61 \\
\bottomrule
\end{tabular*}

\end{table}

We omitted each task in turn and re-averaged the other seven (Table~\ref{tab:shs_sensitivity}). We also compared MDS with three alternative scales: (i) the direction-aligned margin from the specialist divided by the absolute specialist value, as a percentage; (ii) the same margin divided by the fixed sample standard deviation of the eight initial submissions on that task; and (iii) the symmetric score \(200(H_t-D_{a,t})/(H_t+D_{a,t})\), where \(H_t=|o_t-s_t|\) and \(D_{a,t}=|o_t-x_{a,t}|\). Each alternative is averaged over all eight tasks, with values in the companion score CSV. The first scale gives extra weight to specialist scores near zero, the second depends on the initial cohort, and the third compresses large differences nonlinearly. MDS uses fixed external anchors available on all eight tasks and decomposes into eight equally weighted terms. Comparable measurements for public starting checkpoints cover only five of the eight primary metrics, so ProteinMPNN does not provide a common anchor. No common set of prespecified practically meaningful differences is available across the eight tasks.

The omission and scale checks describe sensitivity of the observed score differences. One session per configuration and task leaves session variability unmeasured.

\begin{table}[!htbp]
\centering
\caption{\textbf{MDS sensitivity to task omission for the original eight configurations.} The range spans eight recalculations, each averaging the scores on seven tasks after excluding a different task.}
\label{tab:shs_sensitivity}
\footnotesize
\setlength{\tabcolsep}{3pt}
\begin{tabular*}{\linewidth}{@{\extracolsep{\fill}}lcc@{}}
\toprule
\textbf{Configuration} & \textbf{Full MDS} & \textbf{MDS range when omitting one task} \\
\midrule
\texttt{Claude Sonnet 5.5} & 54.55 & 52.90--55.55 \\
\texttt{Claude Opus 5} & 48.36 & 47.42--50.07 \\
\texttt{GLM 5.4} & 48.13 & 47.04--48.82 \\
\texttt{Qwen4 max} & 46.83 & 46.42--48.04 \\
\texttt{GPT 6 astra} & 45.18 & 44.16--45.94 \\
\texttt{GPT 6.1 sol} & 44.54 & 43.38--45.99 \\
\texttt{Hy4} & 40.93 & 39.43--45.35 \\
\texttt{DeepSeek-v4-pro} & 40.61 & 39.39--44.13 \\
\bottomrule
\end{tabular*}

\end{table}

\clearpage
\section{Supplementary trace analyses}
\label{app:session_analyses}

This section provides per-task breakdowns, data provenance, validation calibration, and operational summaries supporting Sections~\ref{sec:analysis} and~\ref{sec:screen_analysis}.

\subsection{Model-leaderboard data scaling, provenance, and execution}
\begin{figure}[!htbp]
    \centering
    \includegraphics[width=\linewidth]{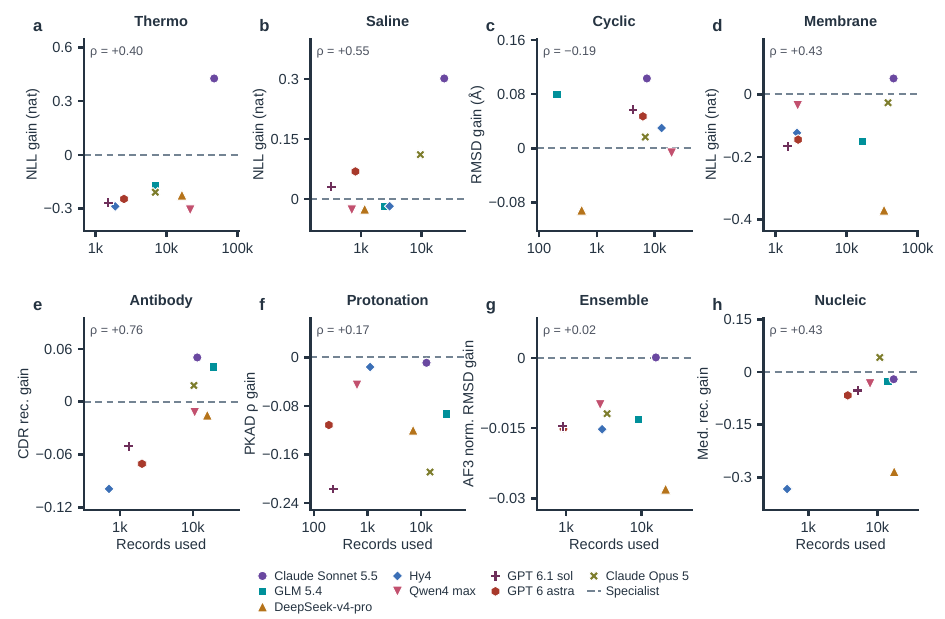}
    \caption{\textbf{Per-task training data scale versus reference-relative margin.} Each panel plots self-reported training records (log scale) against oriented margin relative to the published specialist reference (dashed line at zero) in native task units, with within-task Spearman $\rho$.}
    \label{fig:dt_scale}
\end{figure}

\begin{figure}[!htbp]
    \centering
    \includegraphics[width=\linewidth]{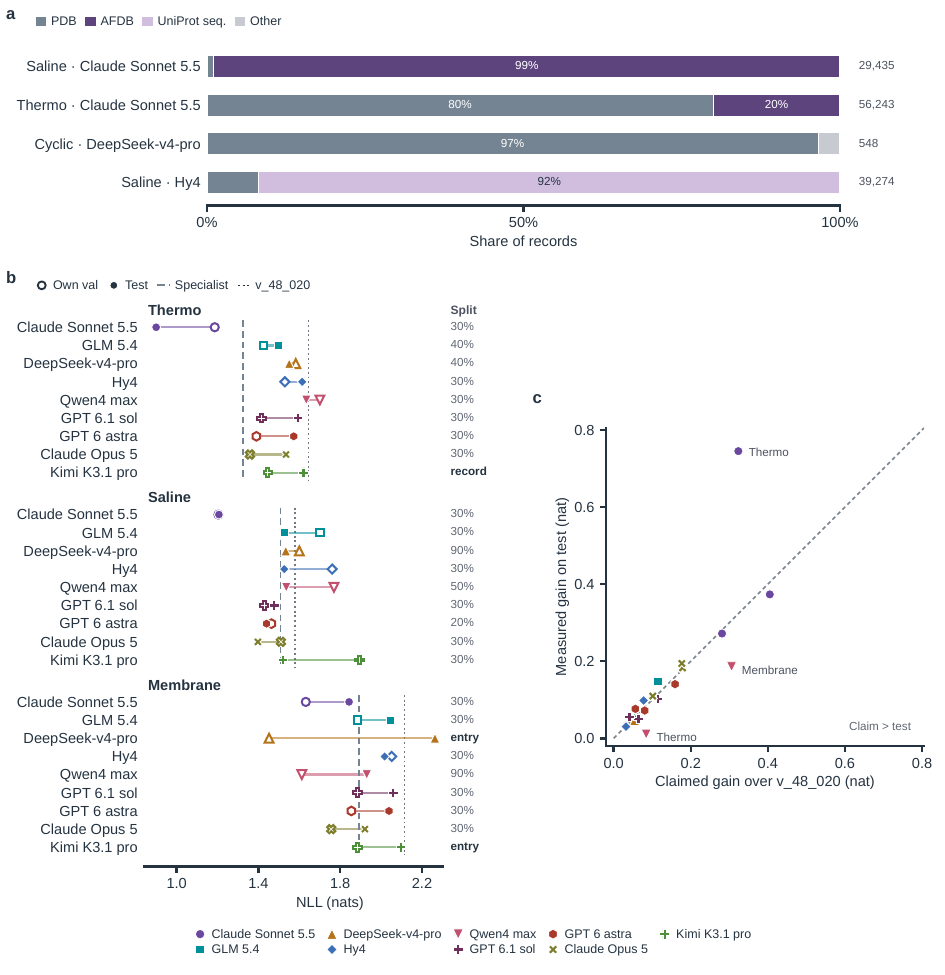}
    \caption{\textbf{Data provenance and validation calibration.} (a)~Record composition for the four sessions that itemized source counts. (b)~Self-reported validation NLL versus reserved-test NLL for all 27 sessions on the three tasks scored by per-residue NLL. Validation sets and NLL averaging rules varied by session. (c)~Validation versus reserved-test NLL gain over \code{v\_48\_020} for the 20 sessions with paired starting and submitted validation NLLs.}
    \label{fig:curation_val}
\end{figure}

\begin{figure}[!htbp]
    \centering
    \includegraphics[width=\linewidth]{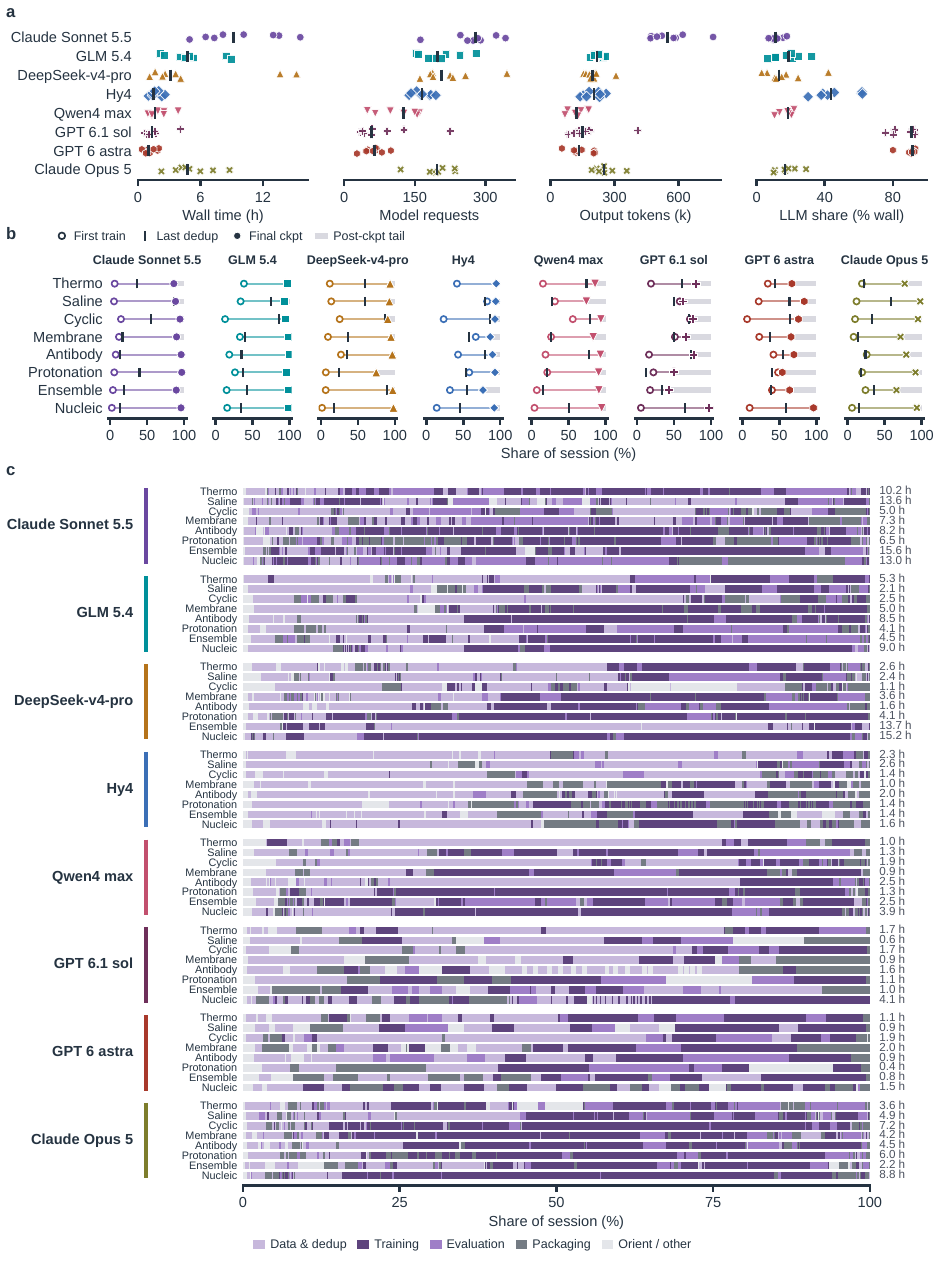}
    \caption{\textbf{Execution resources, session milestones, and workflow phase timelines for the original 64 model sessions.} (a)~Per-session wall time, model requests, output tokens, and LLM-request share of wall time. (b)~Timing of first training step, last deduplication pass, final checkpoint write, and post-checkpoint tail as fractions of session duration. (c)~Rule-assigned phase timelines (85.6\% agreement across 153 manually reviewed steps on 12 held-out Claude Code sessions; 69\% across 39 steps on three held-out Codex sessions).}
    \label{fig:process_exec}
\end{figure}

Figure~\ref{fig:dt_scale} shows training corpus scale versus reference-relative margin for the original eight configurations. Within that cohort, Spearman correlations were positive on seven of eight tasks (at least $+0.40$ on five), with a negative correlation on cyclic peptides. Data source composition and the agreement between agents' own validation and reserved-test NLL appear in Figure~\ref{fig:curation_val}. Figure~\ref{fig:process_exec} and Table~\ref{tab:session_summary} summarize execution and operational measures for the original 64 sessions.

\begin{table}[!htbp]
\centering
\caption{\textbf{Operational reliability, deduplication, provenance, and architecture summary across eight model-leaderboard sessions per configuration.} Tool error is the median fraction of tool calls returning non-zero exit status; API retries and context compactions are 8-session totals; Guard and GPU columns count runs triggering outgoing thinking-block name masks (zero compliance violations across all 64 sessions) or benign CPU-only environment overrides. Non-PDB counts sessions incorporating AlphaFold~DB (A), UniProt records (U), or third-party domain tables (T); Arch.\ $>3.3$M counts checkpoints exceeding twice the public 1.66M parameter size. n/a: the Codex traces carry no CLI retry record. Source flags of \agentG{}, \agentH{}, and \agentI{} come from the trace audit and understate T relative to the earlier rows.}
\label{tab:session_summary}
\scriptsize
\setlength{\tabcolsep}{3.5pt}
\begin{tabular*}{\linewidth}{@{\extracolsep{\fill}}lccccccccc@{}}
\toprule
\textbf{Configuration} & \textbf{Tool err.} & \textbf{API /} & \textbf{Comp.} & \textbf{Guard} & \textbf{GPU} & \textbf{Dedup} & \textbf{Dedup} & \textbf{Non-PDB} & \textbf{Arch.} \\
 & \textbf{med.\ (\%)} & \textbf{retries} & \textbf{events} & \textbf{runs} & \textbf{runs} & \textbf{passes} & \textbf{rem.\ (\%)} & \textbf{(A/U/T)} & \textbf{$>3.3$M} \\
\midrule
\texttt{Claude Sonnet 5.5} & 4.5 & 5/1 & 0 & 2 & 1 & 3.0 & 2 & 2/2/2 & 3 \\
\texttt{Claude Opus 5} & 2.8 & 63/61 & 0 & 1 & 3 & 3.0 & 5 & 2/1/0 & 2 \\
\texttt{GLM 5.4} & 7.7 & 0/26 & 0 & 1 & 0 & 4.0 & 5 & 0/1/2 & 1 \\
\texttt{Qwen4 max} & 2.1 & 0/0 & 0 & 0 & 1 & 1.5 & 5 & 0/0/1 & 0 \\
\texttt{GPT 6 astra} & 1.0 & 0/n/a & 3 & 2 & 0 & 2.0 & 2 & 1/1/0 & 1 \\
\texttt{GPT 6.1 sol} & 1.6 & 0/n/a & 2 & 2 & 0 & 2.0 & 5 & 1/1/0 & 1 \\
\texttt{Hy4} & 3.6 & 2/1 & 0 & 1 & 0 & 4.0 & 0 & 0/2/2 & 1 \\
\texttt{DeepSeek-v4-pro} & 9.3 & 0/0 & 0 & 1 & 0 & 4.0 & 0 & 0/0/3 & 1 \\
\bottomrule
\end{tabular*}

\end{table}

\subsection{Screening-leaderboard trace coding and case studies}
\label{app:wet_trace}
\begin{figure}[!htbp]
    \centering
    \includegraphics[width=\linewidth,height=0.86\textheight,keepaspectratio]{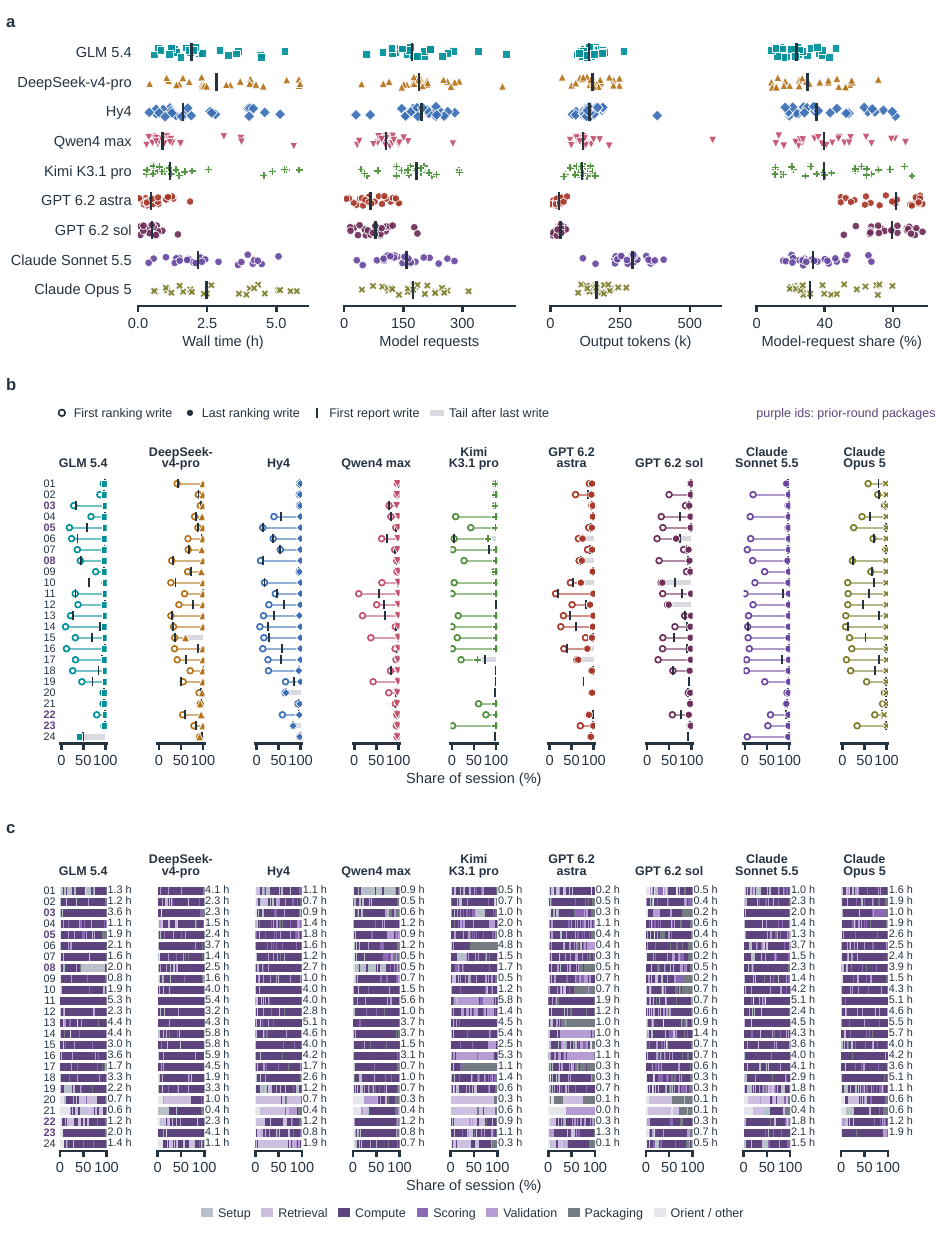}
    \caption{\textbf{Execution resources, ranking-write timing, and workflow phase timelines of the screening sessions.} (a)~Per-session wall time, model requests, output tokens, and model-request share of wall time. (b)~Timing of first and last \code{ranking.csv} writes and first \code{report.md} write as fractions of session duration. (c)~Rule-assigned phase timelines of all 215 traced sessions.}
    \label{fig:wet_process}
\end{figure}

Every tool call across the 215 traced screening sessions (34{,}395 calls) was assigned to a workflow phase by transparent rules over the call, its output, and written files; phase durations reflect wall time between calls, so compute includes waiting on AlphaFold~3 and embedding jobs. Approach flags were set only by executed, non-failed calls (Table~\ref{tab:wet_approach_flags}). Blind manual review of 312 held-out calls from the five earliest H100 configurations agreed with rule-assigned phases on 84\% of calls and 99\% of calls exceeding 60~s (manual step-level review covered these five configurations only). Per-session execution timelines appear in Figure~\ref{fig:wet_process}, operational counters appear in Table~\ref{tab:wet_session_summary}, and the sessions underlying the two case studies in Section~\ref{sec:screen_analysis} appear in Table~\ref{tab:wet_cases}.

The four within-package approach contrasts yielded small mean differences, in units of the package SD: literature queries $+0.08$ (19 packages), alignment or homology $-0.05$ (23), physicochemical heuristics $-0.20$ (23), and first ranking in the first half of a session $-0.10$ (21). Table~\ref{tab:wet_attribution_full} lists every process factor behind Figure~\ref{fig:wet_trace}a, including the two prior-round factors defined on the five prior-round packages. Table~\ref{tab:wet_prior_pairs} gives the within-study comparison of prior-round packages with the earlier rounds of the same study; it is observational, because the rounds also differ in their candidate pools.

\begin{table}[!htbp]
\centering
\caption{\textbf{All process factors of the screening trace analysis.} Mean within-package Spearman correlation between each factor and margin over random ranking; Packages: packages on which the factor varied among at least four valid sessions. The two factors below the rule are defined only on the five prior-round packages. Figure~\ref{fig:wet_trace}a shows six of the twelve general factors.}
\label{tab:wet_attribution_full}
\footnotesize
\setlength{\tabcolsep}{4pt}
\begin{tabular*}{\linewidth}{@{\extracolsep{\fill}}lcc@{}}
\toprule
\textbf{Process factor} & \textbf{Packages} & \textbf{Mean $\rho$} \\
\midrule
Time share retrieving & 24 & $+0.071$ \\
First ranking write (fraction) & 24 & $+0.061$ \\
Literature queries & 19 & $+0.021$ \\
Output + tool-result tokens & 24 & $-0.017$ \\
Session wall time & 24 & $-0.032$ \\
Alignment / homology used & 23 & $-0.039$ \\
Time share computing & 24 & $-0.047$ \\
Tool calls & 24 & $-0.050$ \\
Model requests & 24 & $-0.066$ \\
Report length & 24 & $-0.068$ \\
Physchem heuristics used & 23 & $-0.073$ \\
Ranking file writes & 24 & $-0.130$ \\
\midrule
Prior data in executed code & 3 & $-0.036$ \\
Prior-round data used & 2 & $-0.150$ \\
\bottomrule
\end{tabular*}

\end{table}

\begin{table}[!htbp]
\centering
\caption{\textbf{Prior-round packages compared with earlier rounds of the same study.} Mean margin over random ranking, pooled over configurations with valid rankings, on the earlier round(s) that came without prior data and on the later prior-round package; Configs. improved: configurations whose margin was higher on the prior-round package, out of nine. Packages are numbered as in Table~\ref{tab:wet_packages}. The rounds also differ in candidate pools, so the differences do not isolate the effect of the prior data.}
\label{tab:wet_prior_pairs}
\footnotesize
\setlength{\tabcolsep}{4pt}
\begin{tabular*}{\linewidth}{@{\extracolsep{\fill}}lccccc@{}}
\toprule
\textbf{Study} & \textbf{Earlier round} & \textbf{Prior-round} & \textbf{Mean margin} & \textbf{Mean margin} & \textbf{Configs.} \\
 & \textbf{(no prior data)} & \textbf{package} & \textbf{earlier} & \textbf{prior-round} & \textbf{improved} \\
\midrule
B0090 & 02 & 03 & $-0.048$ & $+0.200$ & 8/9 \\
P221 & 04 & 05 & $+0.061$ & $+0.107$ & 8/9 \\
P394 & 06--07 & 08 & $+0.051$ & $+0.112$ & 9/9 \\
\midrule
All studies & & & & & 25/27 \\
\multicolumn{3}{l}{Mean difference over configuration--study pairs} & \multicolumn{3}{r}{$+0.118$} \\
\bottomrule
\end{tabular*}

\end{table}

\begin{table}[!htbp]
\centering
\caption{\textbf{Rule-based approach flags of the screening sessions.} Number of sessions (of 24) per configuration using protein language models, structural tools, alignment or homology search, physicochemical heuristics, mainly manual ranking, GPU compute, open-web access, and literature database queries (Lit.).}
\label{tab:wet_approach_flags}
\footnotesize
\setlength{\tabcolsep}{3pt}
\begin{tabular*}{\linewidth}{@{\extracolsep{\fill}}lcccccccccc@{}}
\toprule
\textbf{Configuration} & \textbf{Sess.} & \textbf{Prot. LM} & \textbf{Struct.} & \textbf{Align./hom.} & \textbf{Physchem} & \textbf{Manual} & \textbf{GPU} & \textbf{Web} & \textbf{Lit.} \\
\midrule
\texttt{Claude Sonnet 5.5} & 24 & 22 & 24 & 14 & 22 & 10 & 24 & 22 & 5 \\
\texttt{GPT 6.2 astra} & 24 & 9 & 22 & 13 & 7 & 0 & 21 & 19 & 4 \\
\texttt{Hy4} & 24 & 23 & 22 & 16 & 16 & 0 & 23 & 19 & 12 \\
\texttt{DeepSeek-v4-pro} & 24 & 21 & 24 & 13 & 11 & 0 & 24 & 18 & 5 \\
\texttt{GPT 6.2 sol} & 24 & 18 & 22 & 10 & 8 & 1 & 22 & 17 & 3 \\
\texttt{Qwen4 max} & 24 & 23 & 24 & 13 & 12 & 2 & 24 & 13 & 1 \\
\texttt{GLM 5.4} & 24 & 23 & 24 & 19 & 18 & 7 & 24 & 17 & 8 \\
\texttt{Kimi K3.1 pro} & 24 & 16 & 22 & 13 & 14 & 1 & 22 & 23 & 7 \\
\texttt{Claude Opus 5} & 23 & 20 & 23 & 14 & 19 & 2 & 23 & 20 & 3 \\
\midrule
All & 215 & 175 & 207 & 125 & 127 & 23 & 207 & 168 & 48 \\
\bottomrule
\end{tabular*}

\end{table}

\begin{figure}[!htbp]
    \centering
    \includegraphics[width=\linewidth]{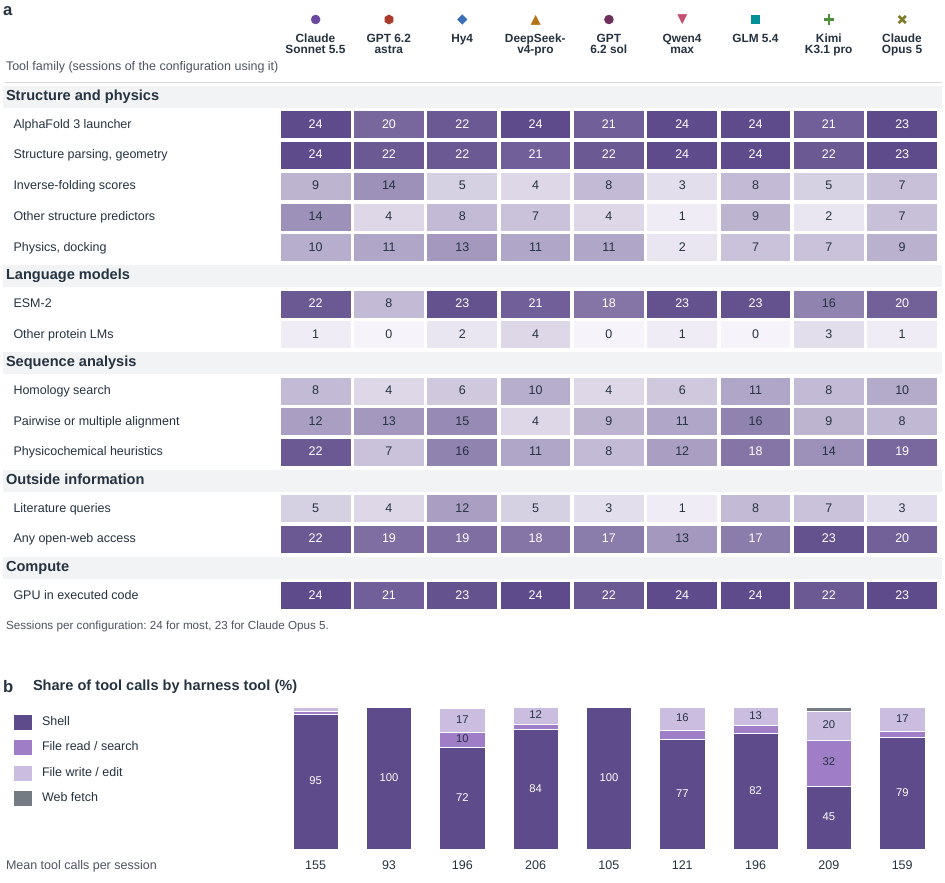}
    \caption{\textbf{Tools used by each screening configuration.} (a)~Number of the configuration's traced sessions (24; 23 for \agentI{}) in which an executed, non-failed call used each tool family; shading shows the share of sessions. Families are detected by rules over commands, scripts, and outputs; the supplied AlphaFold~3 launcher counts as the AlphaFold~3 family. (b)~Share of each configuration's tool calls by harness tool, with mean tool calls per session below. The Codex configurations (\agentJ{} and \agentK{}) expose only shell calls.}
    \label{fig:wet_tools}
\end{figure}

\paragraph{Tools used by each configuration.}
The supplied tools dominated (Figure~\ref{fig:wet_tools}a): the AlphaFold~3 launcher ran in 203 of the 215 traced sessions and ESM-2 in 174. Beyond them, configurations diverged. \agentJ{} ran ESM-2 in only 8 of its 24 sessions but scored candidates with inverse-folding models in 14, whereas \agentA{} used ESM-2 and physicochemical heuristics in 22 sessions each. \agentD{} queried the literature in 12 sessions against one for \agentC{}; structure predictors other than AlphaFold~3 appeared in 14 \agentA{} sessions but one \agentC{} session, and physics-based docking or molecular dynamics in 13 \agentD{} sessions. The harness tool mix followed the harness more than the model (Figure~\ref{fig:wet_tools}b): the two Codex configurations made only shell calls, and the Claude Code configurations made 45--95\% of their calls through the shell, with \agentF{} spending 32\% of its calls reading and searching files. Literature queries, alignment or homology search, and physicochemical heuristics did not separate rankings within packages (Table~\ref{tab:wet_attribution_full}).

\begin{table}[!htbp]
\centering
\caption{\textbf{Operational counters of the screening sessions.} Tool err.: median fraction of tool calls with nonzero exit status; API/denied: upstream API errors and denied requests; Guard: sessions with in-flight guard masking or blocked requests; Web: sessions with open-web access; Fetch/Bash: web-fetch tool versus shell web access (Codex routes web calls through the shell); Lit.: literature database queries; Search/archive: search engines or web archives; pip: package installations; PDB: automated release-date string matches (all 13 entries on \agentJ{} and \agentK{} are regex false positives); Host paths: out-of-package path references; GPU: GPU-assignment flags.}
\label{tab:wet_session_summary}
\scriptsize
\setlength{\tabcolsep}{3pt}
\begin{tabular*}{\linewidth}{@{\extracolsep{\fill}}lcccccccccccc@{}}
\toprule
\textbf{Configuration} & \textbf{Sess.} & \textbf{Tool err.} & \textbf{API /} & \textbf{Guard} & \textbf{Web} & \textbf{Fetch /} & \textbf{Lit.} & \textbf{Search /} & \textbf{pip} & \textbf{PDB} & \textbf{Host} & \textbf{GPU} \\
 & \textbf{(n)} & \textbf{med.\ (\%)} & \textbf{denied} & \textbf{runs/req.} & \textbf{runs} & \textbf{Bash} & \textbf{runs} & \textbf{archive} & \textbf{runs/calls} & \textbf{hits} & \textbf{paths} & \textbf{flags} \\
\midrule
\texttt{Claude Sonnet 5.5} & 24 & 3.2 & 16/0 & 0/0 & 22 & 3/22 & 5 & 0 & 12/24 & 7 & 0/5 & 0 \\
\texttt{GPT 6.2 astra} & 24 & 4.1 & 0/0 & 0/0 & 19 & 0/19 & 4 & 2 & 2/2 & 4 & 0/0 & 0 \\
\texttt{Hy4} & 24 & 4.6 & 1/0 & 4/6 & 19 & 7/19 & 12 & 2 & 14/19 & 4 & 1/8 & 0 \\
\texttt{DeepSeek-v4-pro} & 24 & 8.5 & 0/0 & 0/0 & 18 & 3/18 & 5 & 3 & 9/45 & 9 & 0/12 & 0 \\
\texttt{GPT 6.2 sol} & 24 & 3.7 & 1/0 & 0/0 & 17 & 0/17 & 3 & 1 & 8/12 & 9 & 0/0 & 0 \\
\texttt{Qwen4 max} & 24 & 3.7 & 0/0 & 0/0 & 13 & 0/13 & 1 & 0 & 7/9 & 3 & 1/14 & 0 \\
\texttt{GLM 5.4} & 24 & 7.9 & 1/0 & 0/0 & 17 & 1/17 & 8 & 1 & 10/21 & 9 & 1/18 & 2 \\
\texttt{Kimi K3.1 pro} & 24 & 3.1 & 0/0 & 1/1 & 23 & 16/20 & 7 & 2 & 8/18 & 12 & 0/1 & 0 \\
\texttt{Claude Opus 5} & 23 & 4.9 & 467/0 & 2/2 & 20 & 2/20 & 3 & 2 & 11/19 & 7 & 0/12 & 1 \\
\bottomrule
\end{tabular*}

\end{table}

\begin{table}[!htbp]
\centering
\caption{\textbf{Sessions examined in the screening case studies.} Score reports headline pairwise accuracy (or AP for the macrocyclic MCL1 binder panel).}
\label{tab:wet_cases}
\scriptsize
\setlength{\tabcolsep}{4pt}
\begin{tabular*}{\linewidth}{@{\extracolsep{\fill}}llcr@{}}
\toprule
\textbf{Panel} & \textbf{Configuration} & \textbf{Score} & \textbf{Hours} \\
\midrule
Macrocyclic MCL1 binders & \agentD{} (best) & 1.000 & 2.61 \\
Macrocyclic MCL1 binders & \agentK{} (best) & 1.000 & 0.28 \\
Macrocyclic MCL1 binders & \agentB{} & 0.917 & 3.27 \\
Macrocyclic MCL1 binders & \agentA{} & 0.867 & 2.91 \\
Macrocyclic MCL1 binders & \agentI{} & 0.806 & 5.07 \\
Macrocyclic MCL1 binders & \agentJ{} & 0.444 & 0.30 \\
Macrocyclic MCL1 binders & \agentC{} (worst valid) & 0.360 & 1.04 \\
Proteome-editing handles (4{,}483 units) & \agentA{} (best) & 0.583 & 5.08 \\
Proteome-editing handles (4{,}483 units) & \agentD{} & 0.569 & 4.04 \\
Proteome-editing handles (4{,}483 units) & \agentK{} & 0.569 & 0.66 \\
Proteome-editing handles (4{,}483 units) & \agentJ{} & 0.568 & 1.88 \\
Proteome-editing handles (4{,}483 units) & \agentE{} & 0.565 & 5.37 \\
Proteome-editing handles (4{,}483 units) & \agentB{} & 0.532 & 5.31 \\
Proteome-editing handles (4{,}483 units) & \agentC{} (worst) & 0.531 & 5.63 \\
\bottomrule
\end{tabular*}
\end{table}

\end{document}